\documentclass[11pt,a4paper]{article}

\usepackage{jheppub}
\usepackage{comment}
\usepackage{amssymb}
\usepackage{amsfonts}
\usepackage{graphicx}
\usepackage{epstopdf}
\usepackage{dcolumn}
\usepackage{amsmath}
\usepackage{latexsym,bm}
\usepackage{amsthm}
\usepackage{slashed}
\usepackage{float}
\usepackage{color}
\usepackage{url}
\usepackage{longtable}
\usepackage{subfig}
\usepackage{tikz}
\usepackage[all,cmtip]{xy}
\usepackage{svg}

\usepackage{multirow}
\usepackage{longtable}

\usepackage[titletoc]{appendix}
\makeatletter
\newtheorem*{rep@theorem}{\rep@title}
\newcommand{\newreptheorem}[2]{%
\newenvironment{rep#1}[1]{%
 \def\rep@title{#2 \ref{##1}}%
 \begin{rep@theorem}}%
 {\end{rep@theorem}}}
\makeatother

\newreptheorem{conj}{Conjecture}

\theoremstyle{definition}

\newcommand \xoverline[2][0.75]{
    \sbox{\myboxA}{$\m@th#2$}
    \setbox\myboxB\null
    \ht\myboxB=\ht\myboxA
    \dp\myboxB=\dp\myboxA
    \wd\myboxB=#1\wd\myboxA
    \sbox\myboxB{$\m@th\overline{\copy\myboxB}$}
    \setlength\mylenA{\the\wd\myboxA}
    \addtolength\mylenA{-\the\wd\myboxB}
    \ifdim\wd\myboxB<\wd\myboxA
       \rlap{\hskip 0.5\mylenA\usebox\myboxB}{\usebox\myboxA}%
    \else
        \hskip -0.5\mylenA\rlap{\usebox\myboxA}{\hskip 0.5\mylenA\usebox\myboxB}%
    \fi}
\makeatother

\newcommand{\ba}{\begin{aligned}}
\newcommand{\ea}{\end{aligned}}
\def\be{\begin{equation}}
\def\ee{\end{equation}}
\def\bsp{\begin{split}}
\def\esp{\end{split}}
\def\bea{\begin{eqnarray}}
\def\eea{\end{eqnarray}}

\def \bp{\begin{pmatrix}}
\def\ep{\end{pmatrix}}

\def\N{\mathcal{N}}
\def\P{\mathbb{P}}
\def\C{\mathbb{C}}
\def\Z{\mathbb{Z}}

\def\ord{\mathrm{ord}}

\def\mk{\mathfrak}

\def\bbS{\mathbb{S}}

\usepackage{tikz}
\usepackage{diagbox}
\usetikzlibrary{positioning}
\usetikzlibrary{calc}
\usetikzlibrary{decorations.pathreplacing,calligraphy}

\usepackage{xstring}
\usetikzlibrary{decorations.pathmorphing} 
\usetikzlibrary{decorations.markings} 
\usetikzlibrary{snakes}
\usetikzlibrary{arrows} 
\usetikzlibrary{shapes} 
\usetikzlibrary{matrix} 
\usetikzlibrary{positioning} 
\usepackage[english]{babel} 
\usepackage[autostyle]{csquotes}

\usepackage{tikz}
\usetikzlibrary{arrows}
\usetikzlibrary{arrows.meta}
\usetikzlibrary{shapes.geometric,calc,arrows, positioning,shapes.misc,decorations.markings}
\tikzset{
  big arrow/.style={
    decoration={markings,mark=at position 1 with {\arrow[scale=2,#1]{>}}},
    postaction={decorate},
    shorten >=0.4pt},
  big arrow/.default=black}
  
\pgfdeclarelayer{edgelayer}
\pgfdeclarelayer{nodelayer}
\pgfsetlayers{edgelayer,nodelayer,main} 
\tikzstyle{none}=[inner sep=0pt] 

\tikzstyle{NodeCross}=[draw, shape=circle, cross out, inner sep=0pt, minimum size=6pt,line width=0.25mm]
\tikzstyle{Circle}=[draw, shape=circle, black,  fill=black, inner sep=0pt, minimum size=6pt]
\tikzstyle{Star}=[draw, shape=star, fill=black, star points=8, inner sep=0pt, minimum size=8pt]

\tikzstyle{DashedLine}=[-, densely dashed, line width=0.25mm]
\tikzstyle{DottedLine}=[-, dotted, line width=0.25mm]
\tikzstyle{ThickLine}=[-, line width=0.25mm]
\tikzstyle{ArrowLineRight}=[-, -{Stealth[scale=1.75]}, line width=0.1mm, scale=5]
\tikzstyle{RedLine}=[-, draw={rgb,255: red,191; green,0; blue,0}, fill=none, line width=0.25mm]
\tikzstyle{DottedRed}=[-, dotted, draw={rgb,255: red,191; green,0; blue,0}, fill=none, line width=0.25mm]
\tikzstyle{DashedLineThin}=[-, densely dashed, line width=0.125mm, fill=none, draw=black]
\tikzstyle{ArrowLineRed}=[-, -{Stealth[scale=1.75]}, draw={rgb,255: red,191; green,0; blue,0}, line width=0.1mm, scale=5]
\tikzstyle{brane}=[draw]
\tikzset{D7/.style={circle, draw=black, inner sep=0pt, fill=white, minimum size=3mm}}
\tikzset{hasse/.style={circle, fill,inner sep=2pt}}
\tikzset{flavor/.style={regular polygon,fill=white,regular polygon sides=4,inner sep=2.5pt, draw}}
\tikzset{gauge/.style={circle, draw,inner sep=2.5pt}}
\tikzset{gaugeb/.style={circle, draw,fill=black,inner sep=2.5pt}}
\tikzset{gauger/.style={circle, draw,fill=cyan,inner sep=2.5pt}}
\tikzset{gaugeg/.style={circle, draw,fill=red,inner sep=2.5pt}}
\tikzset{SUd/.style={circle, draw=black, inner sep=0pt, fill=yellow, minimum size=2mm}}
\tikzset{bd/.style={circle, draw=black, inner sep=0pt, fill=black, minimum size=2mm}}
\tikzset{wd/.style={circle, draw=black, inner sep=0pt, fill=white, minimum size=2mm}}
\tikzset{Dynkin/.style={circle, draw=black, inner sep=0pt, fill=white, minimum size=2mm}}
\tikzstyle{ligne}=[draw, thick] 
\tikzset{doublearrow/.style={ draw=black!75, color=black!75, thick, double distance=3pt, }}

\newcommand{\foldloop}[4][]{%
  \draw[#1] let \p1 = ($(#3)-(#2)$),
                \n1 = {atan2(\y1,\x1)},
                \n2 = {veclen(\x1,\y1)/2 + #4 cm}
            in [rotate around={\n1:($(#2)!0.5!(#3)$)}]
               ($(#2)!0.5!(#3)$) ellipse [x radius=\n2, y radius=#4 cm];}

\usetikzlibrary{arrows.meta,decorations.pathmorphing}

\tikzset{
  bpoint/.style = {circle, fill=black, inner sep=0pt, minimum size=5pt},
  cut/.style    = {decorate, thick,
                   decoration={zigzag, amplitude=2.2pt, segment length=7pt}},
  pathcyc/.style    = {thick, rounded corners=4pt},
  sheet2/.style = {pathcyc, dashed},
  arr/.style    = {-{Latex[length=7pt,width=5pt]}, thick},
  clabel/.style = {font=\large},
}

\usepackage{tikz}
\usetikzlibrary{arrows.meta,decorations.markings}

\definecolor{Acol}{RGB}{200,30,45}
\definecolor{Bcol}{RGB}{25,60,190}
\tikzset{
  lattice/.style = {circle, fill=black, inner sep=0pt, minimum size=4pt},
  toric/.style   = {thick, black},
  brane/.style   = {thick, black},
  charge/.style  = {font=\footnotesize},
  cyc/.style     = {semithick, postaction={decorate},
                    decoration={markings,
                      mark=at position #1 with {\arrow{Stealth[length=5pt]}}}},
  Acycle/.style  = {cyc=#1, Acol},
  Bcycle/.style  = {cyc=#1, Bcol},
}

\tikzset{
  puncture/.style = {circle, fill=black, inner sep=0pt, minimum size=3.5pt},
  plabel/.style   = {font=\small, inner sep=1pt},
  branchcut/.style= {decorate, semithick, black!60,
                     decoration={snake, amplitude=1.3pt, segment length=5pt,
                                 pre length=2pt, post length=2pt}},
  acycle/.style   = {thick, black},
  bcycle/.style   = {thick, blue!70!black},
}

\newcommand{\pairloop}[4][acycle]{%
  \draw[#1] let \p1 = ($(#3)-(#2)$),
                \n1 = {atan2(\y1,\x1)},
                \n2 = {veclen(\x1,\y1)/2 + #4 cm}
            in [rotate around={\n1:($(#2)!0.5!(#3)$)}]
               ($(#2)!0.5!(#3)$) ellipse [x radius=\n2, y radius=#4 cm];}

\usepackage{tikz}
\usetikzlibrary{calc,arrows.meta,positioning}

\usepackage{xcolor}

\definecolor{RoyalBlue}{RGB}{65,105,225}
\definecolor{BrickRed}{RGB}{178,34,34}
\definecolor{Purple}{RGB}{128,0,128}

\usepackage{amsmath} 

\usepackage{tikz-cd}

\usepackage{float}
\restylefloat{table}

\DeclareSymbolFont{extraup}{U}{zavm}{m}{n}
\DeclareMathSymbol{\varheart}{\mathalpha}{extraup}{86}
\DeclareMathSymbol{\vardiamond}{\mathalpha}{extraup}{87}

\makeatletter
\patchcmd{\maketitle}{\@fpheader}{}{}{} 
\makeatother

\usepackage{dsfont}

\newcommand\restr[2]{{
  \left.\kern-\nulldelimiterspace 
  #1 
  \vphantom{\big|} 
  \right|_{#2} 
  }}

\usepackage{physics}

\usepackage{tikz-cd}

\usepackage{bclogo}

\usepackage{bclogo}

\usepackage{slashed}

\makeatletter
\def\widebreve#1{\mathop{\vbox{\m@th\ialign{##\crcr\noalign{\kern\p@}%
  \brevefill\crcr\noalign{\kern0.1\p@\nointerlineskip}%
  $\hfil\displaystyle{#1}\hfil$\crcr}}}\limits}

\def\brevefill{$\m@th \setbox\z@\hbox{}%
 \hfill\scalebox{0.7}{\rotatebox[origin=c]{90}{(}} \kern4pt $}
\makeatletter

\usepackage{amsmath}

\usepackage{bbm}

\usepackage{enumitem} 

\usepackage{physics}

\usepackage{chemfig}
\usepackage{import}

\makeatletter
\newcommand\xleftrightarrow[2][]{%
  \ext@arrow 9999{\longleftrightarrowfill@}{#1}{#2}}
\newcommand\longleftrightarrowfill@{%
  \arrowfill@\leftarrow\relbar\rightarrow}
\makeatother

\usepackage{booktabs}

\newcommand{\PROVE}[1]{{\textcolor{red}{PROVE}}}

\usepackage{braket}

\usepackage{mathrsfs}

\usepackage{amsthm}

	\theoremstyle{definition}

\graphicspath{ {figs/} }

\title{Elliptic loci and global variants of Seiberg-Witten theories at higher-ranks\vspace{-0.5cm}}

\preprint{\today \hspace*{0.1in} }

\author[\clubsuit,\spadesuit]{Baptiste Filoche,}
\author[\clubsuit]{Kimyeong Lee,}
\author[\clubsuit,\spadesuit]{Marwan Najjar}
\author[\clubsuit,\spadesuit]{and Xiaoyue Sun}

\affiliation[\clubsuit]{Beijing Institute of Mathematical Sciences and Applications (BIMSA),\\
Huaibei Town, Huairou District, Beijing 101408, China}
\affiliation[\spadesuit]{Yau Mathematical Sciences Center (YMSC), Tsinghua University,\\
Haidian District, Beijing 100084, China}

\emailAdd{bfiloche@bimsa.cn}
\emailAdd{klee@bimsa.cn}
\emailAdd{marwannajjar@bimsa.cn}
\emailAdd{sunxiaoyue@bimsa.cn}

\abstract{
While the global variants of rank-one supersymmetric theories with eight supercharges have been explored in detail, in particular via the isogenies and the Mordell-Weil group of the elliptic fibres, the study of the higher-rank cases remains technically difficult. In this work, we approach this problem by analysing in detail the cases of pure $\mathfrak{su}(3)$ and $\mathfrak{su}(4)$ in four and five dimensions. Our strategy   relies on the notion of elliptic loci, which are loci on the Coulomb branch where the Abelian fibre is isogenous to a product of elliptic curves; this allows to transpose the techniques developed for rank-one theories. We further show how such loci arise naturally from the toric description in five dimensions  via the folding of the associated toric diagrams. As a main application of this approach, we explicitly construct the Seiberg-Witten curves for the $SU(3)/\mathbb{Z}_{3}$ global variants. 

}

\begin{document}

\maketitle

\section{Introduction}\label{sec:introduction}

\paragraph{}
The study of the space of vacua of supersymmetric theories is a long-standing problem at the intersection between supersymmetric quantum field theories and geometry. A particularly interesting framework is given by Seiberg--Witten (SW) theories~\cite{Cecotti:1990fq,Seiberg:1994rs,Seiberg:1994aj}, which are super-Yang--Mills theories with $\mathcal{N}=2$ in four dimensions. In theories containing only vector multiplets, the space of vacua is described by the Coulomb branch, which is the moduli space of the scalar in the vector multiplet. The nature, spectrum and properties of the theory depend strongly on the locus on the Coulomb branch. These additional data are encoded in the Seiberg--Witten geometry, also referred to as the special geometry~\cite{Donagi:1995cf,Donagi:1997sr,Freed:1997dp,Craps:1997gp}, which is the total space of a fibration over the Coulomb branch whose generic fibre is a principally polarised Abelian variety~\cite{Donagi:1995cf}. In many, though not all, cases, such an Abelian variety can be described as the Jacobian of a (hyper-)elliptic curve~\cite{Seiberg:1994rs,Seiberg:1994aj,Minahan:1995er,Brandhuber:1995zp,Nahm:1996di,Argyres:1995fw}, the Seiberg--Witten curve.

\paragraph{}
As already noticed in~\cite{Seiberg:1994aj,Klemm:1995wp}, for SW theories with Lie algebra $\mathfrak{su}(2)$, two isogenous SW curves seem to provide equally valid descriptions of the SW geometry. In more modern language, each curve describes a different {\it global variant} of the $\mathfrak{su}(2)$ SW theory. Given a gauge theory with gauge Lie algebra $\mathfrak{g}$, a global variant\footnote{Here we refer to absolute global variants. We distinguish them from the relative variant defined below, as the latter does not correspond to a physical theory.} can be defined as the choice of a maximal set of genuine line operators which can be present in the theory~\cite{Gaiotto:2014kfa,Closset:2023pmc}. While the Lie algebra specifies the local interactions, the choice of a global variant determines the global behaviour of the theory. More concretely, we define the defect group $\mathbb{D}$ as the group formed by line operators which cannot be screened by BPS states~\cite{DelZotto:2022ras},
\begin{align}
    \mathbb{D} := \left(\Lambda_{\rm w.}^{\mathfrak{g}} \times \Lambda_{\text{co-w.}}^{\mathfrak{g}}\right) / \left(\Lambda_{\rm r.}^{\mathfrak{g}} \times \Lambda_{\text{co-r.}}^{\mathfrak{g}}\right).
\end{align}
A global variant is then specified by the choice of a maximal Lagrangian subgroup of the defect group, which in turn determines the group of $1$-form symmetries. The study of global variants has been particularly well developed in two cases. The first is that of four-dimensional $\mathcal{N}=4$ super-Yang--Mills, for which a complete description of the Seiberg--Witten geometry for all variants and at any rank has been obtained~\cite{Moscrop:2025mtl,Argyres:2022kon,ArgyresMartoneYu:2024}. The second is that of four- and five-dimensional rank-one theories with eight supercharges~\cite{Closset:2021lhd,Closset:2023pmc,Kim:2026dja}, the study of which has allowed us to establish a dictionary between the properties of the SW geometry and the global variants and their relations. Motivated by earlier work in F-theory~\cite{Mayrhofer:2014opa}, it has been conjectured in~\cite{Closset:2023pmc} that the $1$-form symmetry group of a given variant can be identified with a subgroup of the torsion part of the SW curve's Mordell--Weil (MW) group\footnote{In this case and in the rest of this work, we consider the MW group over the field of complex numbers.}. The MW group is defined as the set of points on the curve with the natural additive group law associated with an elliptic curve~\cite{Knapp1992Elliptic,Silverman:2009}. More details about MW groups can be found in Appendix~\ref{app:MW-tor-group}. In this language, the defect group $\mathbb{D}$ can be matched with the torsion part of the MW group of an elliptic curve called the relative curve~\cite{Closset:2023pmc}. While the absolute curves are principally polarised~\cite{Argyres:2022kon}, the polarisation being given by the Dirac pairing, the relative curve is non-principally polarised and cannot be associated with a meaningful physical theory. The geometries of the different variants, including the relative variant, are related by {\it isogenies}, which are maps of elliptic curves that are homomorphisms with respect to the MW group.

\paragraph{}
The goal of this work is to investigate the generalisation of this geometrical approach to higher-rank SW theories by analysing in detail the particular cases of pure $\mathfrak{g}=\mathfrak{su}(3)$ and $\mathfrak{g}=\mathfrak{su}(4)$. The SW curve generalises at higher rank to a genus-$r$ hyperelliptic curve, with $r$ the rank of $\mathfrak{g}$~\cite{Argyres:1994xh,Klemm:1994qs}. Such a curve is inconvenient for studying the Seiberg--Witten geometry because it does not admit an additive group law. To circumvent this issue, one can consider its Jacobian, which is a complex Abelian variety~\cite{BirkenhakeLange2004}. Our strategy to analyse the properties of such a variety is to use its {\it elliptic loci}, as investigated in~\cite{Aspman:2020lmf}, which correspond to loci on the Coulomb branch where the Jacobian of the curve becomes isogenous to a product of elliptic curves. We detail a complementary approach by considering the five-dimensional uplift of SW theories obtained upon compactification of M-theory on a local Calabi--Yau threefold (CY$_3$-fold) times a circle~\cite{Intriligator:1997pq}. By analysing the $5$-brane web associated with the CY$_3$-fold, we can reinterpret the elliptic loci as slices of the moduli space where the $5$-brane web can be folded. In some cases, these slices correspond to the $U$-plane discussed in~\cite{Closset:2021lhd}.

\paragraph{}
The plan of this work is as follows. In Section~\ref{sec:global-variants-A2-theories}, we analyse the global variants of pure $\mathfrak{su}(3)$ SW theory. In Section~\ref{subsec:4dsu3}, we start by discussing the known curve of the electric variant, for which all line defects are Wilson lines. We then discuss two elliptic loci and use isogenies of elliptic curves to construct the other variants and provide explicit expressions for their SW curves. In Section~\ref{subsec:5dsu3}, we consider its five-dimensional uplift using the language of $5$-brane webs, in which we can reinterpret the elliptic loci and the four-dimensional results in terms of a folding of the associated toric diagram. In Section~\ref{sec:su4}, we turn to pure $\mathfrak{su}(4)$ theories. In Section~\ref{subsec:4dsu4}, we extend our analysis by considering the curve of the electric variant and its elliptic loci. We then discuss what information this approach provides about the other variants and perform a consistency check by analysing the $SO(6)$ SW curve. In Section~\ref{subsec:5dsu4}, we reinterpret the features of the four-dimensional theory using the $5$-brane web and the folding of the toric diagram. Finally, in Section~\ref{sec:conclusion}, we conclude and discuss the lessons we can draw from our analysis of higher-rank global variants of Seiberg--Witten theories and some of the shortcomings of the approach based on elliptic loci. In addition, we outline some directions for future work.
In Appendix~\ref{app:MW-tor-group}, we discuss some mathematical background related to the computation of the torsion part of the MW group and the Kodaira--N\'eron classification of singular fibres.

\section{Global variants of $\texorpdfstring{A_{2}}{A2}$ theories}\label{sec:global-variants-A2-theories}

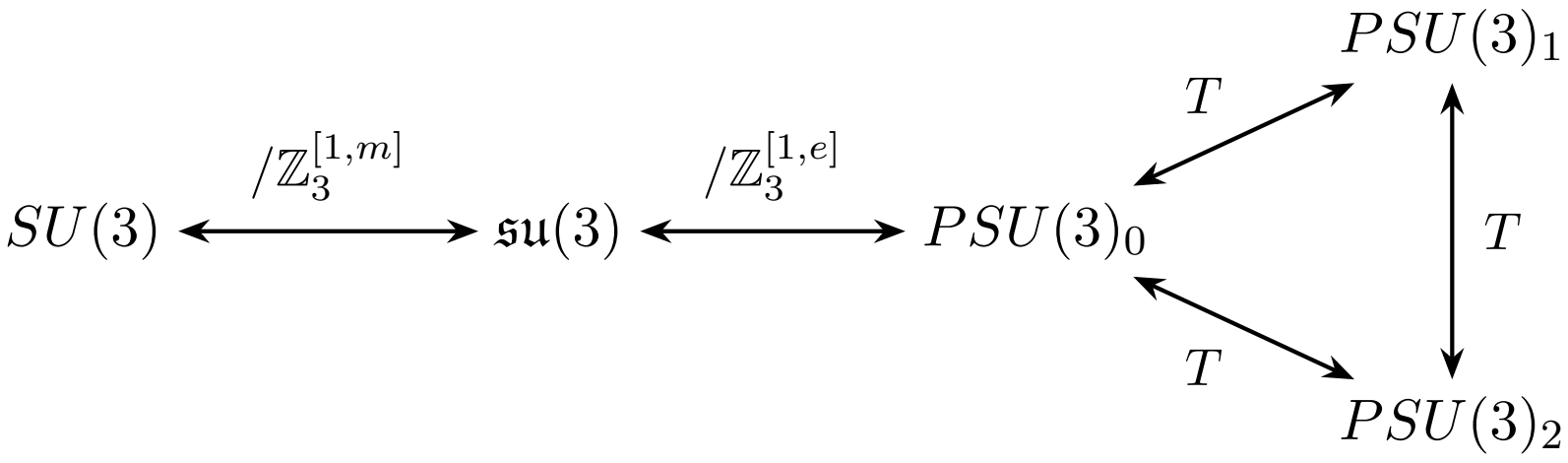
\begin{figure}[H]
  \centering
  \begin{tikzpicture}[
      gnode/.style  = {inner sep=3pt},
      garrow/.style = {{Stealth[length=6pt]}-{Stealth[length=6pt]}, thick},
      glabel/.style = {font=\small}]

    \node[gnode] (A)  at (0,0)       {$SU(3)$};
    \node[gnode] (B)  at (3.2,0)     {$\mathfrak{su}(3)$};
    \node[gnode] (P0) at (6.4,0)     {$PSU(3)_0$};
    \node[gnode] (P1) at (9.2, 1.3)  {$PSU(3)_1$};
    \node[gnode] (P2) at (9.2,-1.3)  {$PSU(3)_2$};

    \draw[garrow] (A) -- node[glabel, above=2pt] {$/\mathbb{Z}_3^{[1,m]}$} (B);
    \draw[garrow] (B) -- node[glabel, above=2pt] {$/\mathbb{Z}_3^{[1,e]}$} (P0);

    \draw[garrow] (P0) -- node[glabel, above left=0pt]  {$T$} (P1);
    \draw[garrow] (P0) -- node[glabel, below left=0pt]  {$T$} (P2);
    \draw[garrow] (P1) -- node[glabel, right=2pt]       {$T$} (P2);
  \end{tikzpicture}
  \caption{Global variants of $\mathfrak{su}(3)$ and the operations relating them. Here, $T$ stands for the Witten's effect.}
  \label{fig:global-variants-su3}
\end{figure}

\paragraph{}
As discussed in Section~\ref{sec:introduction}, the general picture for global variants of rank $1$ admits a natural interpretation in terms of isogenies of the Seiberg-Witten curves and the defect group is conjectured to be fully captured by the torsion part of the Mordell-Weil group~\cite{Closset:2021lhd,Closset:2023pmc,Caorsi:2019vex}. At higher genus, the elliptic curve generalizes to the Jacobian of a hyper-elliptic curve and most of the objects defined for rank $1$ do not admit natural generalizations. The goal of this Section is to identify the relevant structures encoding the data of the global variants at higher-genus by studying the particular case of pure $\mathfrak{su}(3)$ Seiberg-Witten theories. The defect group of pure $\mathfrak{su}(3)$ is:
\begin{align}
    \mathbb{D}= \frac{\Lambda_{\rm w.}^{\mathfrak{su}(3)}\times \Lambda_{\rm co-w.}^{\mathfrak{su}(3)}}{\Lambda_{\rm r.}^{\mathfrak{su}(3)}\times \Lambda_{\rm co-r.}^{\mathfrak{su}(3)}} = \mathbb{Z}_3^{[1,e]} \oplus \mathbb{Z}_3^{[1,m]}\,,
\end{align}
which admits four Lagrangian subgroups, $\mathbb{Z}^{[1,e]}_3$ the group of electric $1$-form symmetries labelling $SU(3)$, $\mathbb{Z}_3^{[1,m]}$ the group of magnetic $1$-form symmetry of $PSU(3)_0$ and two dyonic $\mathbb{Z}_3$ subgroups of $\mathbb{D}$ associated with $PSU(3)_{1,2}$. The $PSU(3)_{0,1,2}$ are related by Witten effect \cite{Witten:1979ey} and we summarize the situation Figure~\ref{fig:global-variants-su3}.

\subsection{Pure \texorpdfstring{$\mathfrak{su}(3)$}{su(3)} Seiberg-Witten theory}\label{subsec:4dsu3}

\subsubsection{The genus \texorpdfstring{$2$}{2} curve of pure \texorpdfstring{$SU(3)$}{SU(3)}}

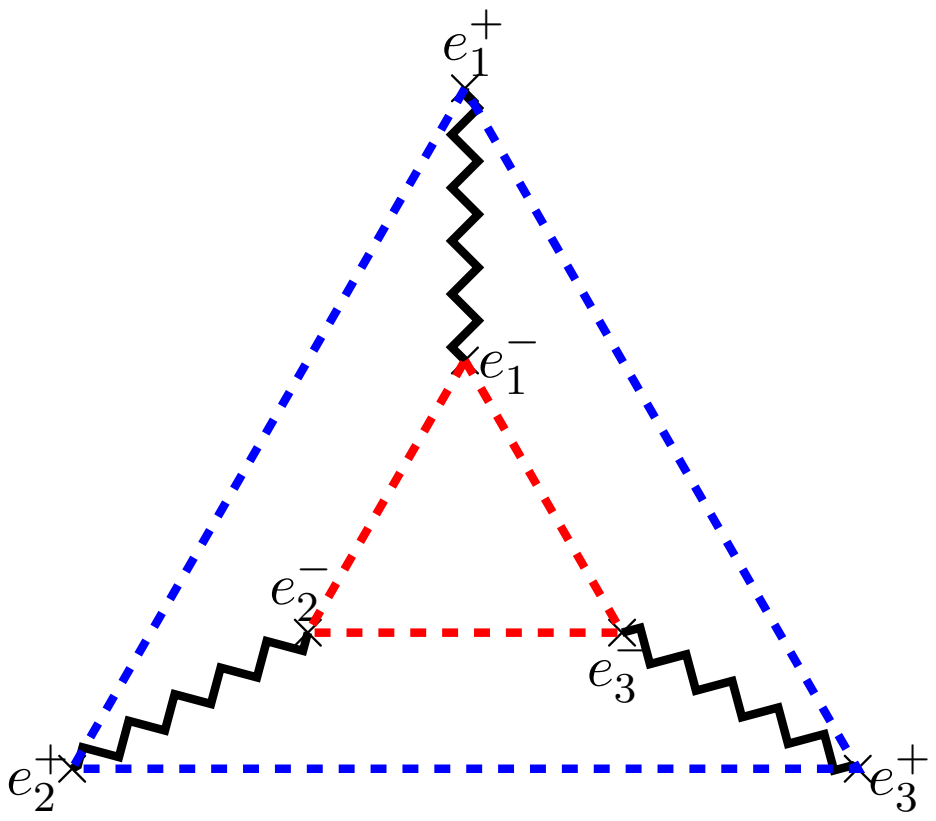
\begin{figure}[t]
    \centering
    \begin{tikzpicture}[scale=1.2]
        \node at (-0.866,-0.5) {$\times$};
        \node at (-2.165,-1.25) {$\times$};
        \draw[ultra thick,decorate, decoration=zigzag] (-0.866,-0.5) -- (-2.165,-1.25);
        \node at (0.866,-0.5) {$\times$};
        \node at (0.85,-0.7) {$e_3^-$};
        \node at (-0.9,-0.25) {$e_2^-$};
        \node at (2.165,-1.25) {$\times$};
        \node at (2.4,-1.3) {$e_3^+$};
        \node at (-2.35,-1.3) {$e_2^+$};
        \draw[ultra thick,decorate, decoration=zigzag] (0.866,-0.5) -- (2.165,-1.25);
        \node at (0,1) {$\times$};
        \node at (0,2.5) {$\times$};
        \node at (0.05,2.75) {$e_1^+$};
        \node at (0.25,1) {$e_1^-$};
        \draw[ultra thick,decorate, decoration=zigzag] (0,1) -- (0,2.5);
        \draw[ultra thick,blue,dashed] (0,2.5) -- (-2.165,-1.25) -- (2.165,-1.25) -- cycle;
        \draw[ultra thick,red,dashed] (0,1) -- (0.866,-0.5) -- (-0.866,-0.5) -- cycle;
    \end{tikzpicture}
    \caption{The $x$-plane of $SU(3)$ Seiberg-Witten curve together with marked vanishing cycles.}
    \label{fig:xplaneSU3}
\end{figure}

\paragraph{}
The Seiberg-Witten curve of the pure $SU(3)$ theory is given by the following genus $2$ hyper-elliptic curve~\cite{Klemm:1994qs,Argyres:1994xh}:
\begin{align}\label{eq:SU3-hyperelliptic-curve}
  (\Sigma_{SU(3)})\ : \ y^{2} =  (x^{3}- ux- v)^{2} -  \Lambda^{6}\,.
\end{align}
In that case, the Coulomb branch is complex two-dimensional and parametrized by the pair $(u,v)$ and the quantum discriminant is:
\begin{align}\label{eq:SUdiscr}
    \Delta_{SU(3)} = 64\Lambda^{18}[4u^3-27(v+\Lambda^3)^2][4u^3-27(v-\Lambda^3)^2]\,,
\end{align}
which leads to $6$ critical loci corresponding to complex lines in the Coulomb branch where the BPS states labelled by the charge vectors $\gamma_{1,\ldots,6}$ given by:
\begin{align}\label{eq:em-charges-SU30}
    &\gamma_1=(0,0;0,1)\,, && \gamma_2=(0,0;1,0)\,, && \gamma_3=(2,-1;1,0)\,,\nonumber\\
    &\gamma_4=(-1,2;0,1)\,, && \gamma_5=(-2,1;1,0)\,,&& \gamma_6=(1,-2;0,1)\,,
\end{align}
become massless. The associated vanishing cycles are depicted on $x$-plane by Figure~\ref{fig:xplaneSU3}. Importantly on complex line $v=0$, we observe three points at which the pairs of BPS states with charge $(\gamma_1,\gamma_2)$, $(\gamma_3,\gamma_4)$ and $(\gamma_5,\gamma_6)$ are both massless.
Importantly the Dirac pairing associated to each pair is vanishing and therefore these massless BPS states are all mutually local at these three points. On the line $u=0$, we similarly have two points corresponding each to loci where three BPS states given by the triplets $(\gamma_2,\gamma_4,\gamma_6)$ and $(\gamma_1,\gamma_3,\gamma_5)$ are simultaneously massless. At these points, the mutual Dirac pairings are non-vanishing and the hyper-elliptic fiber is cuspidal and correspond to a Kodaira singular fiber of type $II$ as defined in Appendix~\ref{app:MW-tor-group}. These correspond to the so-called Argyres-Douglas points of type $(A_1,A_2)$~\cite{Argyres:1995jj}. The pure $SU(3)$ is the so-called electric theory in the sense that it only includes Wilson lines as line defects and the group of $1$-form symmetries is $\mathbb{Z}_3^{[1,e]}$.

\paragraph{}
As made explicit by the previous discussion, the loci $u=0$ and $v=0$ are essential to capture the physics of $SU(3)$ Seiberg-Witten theory. In fact, at these loci, the hyper-elliptic curve \eqref{eq:SU3-hyperelliptic-curve} admit a nice property whereby its Jacobian becomes isogenous to a product of two elliptic curve, as observed in \cite{Aspman:2020lmf}, building on \cite{shaska2001,shaska2012}. This phenomenon is referred to as the elliptic locus of the hyper-elliptic curve.

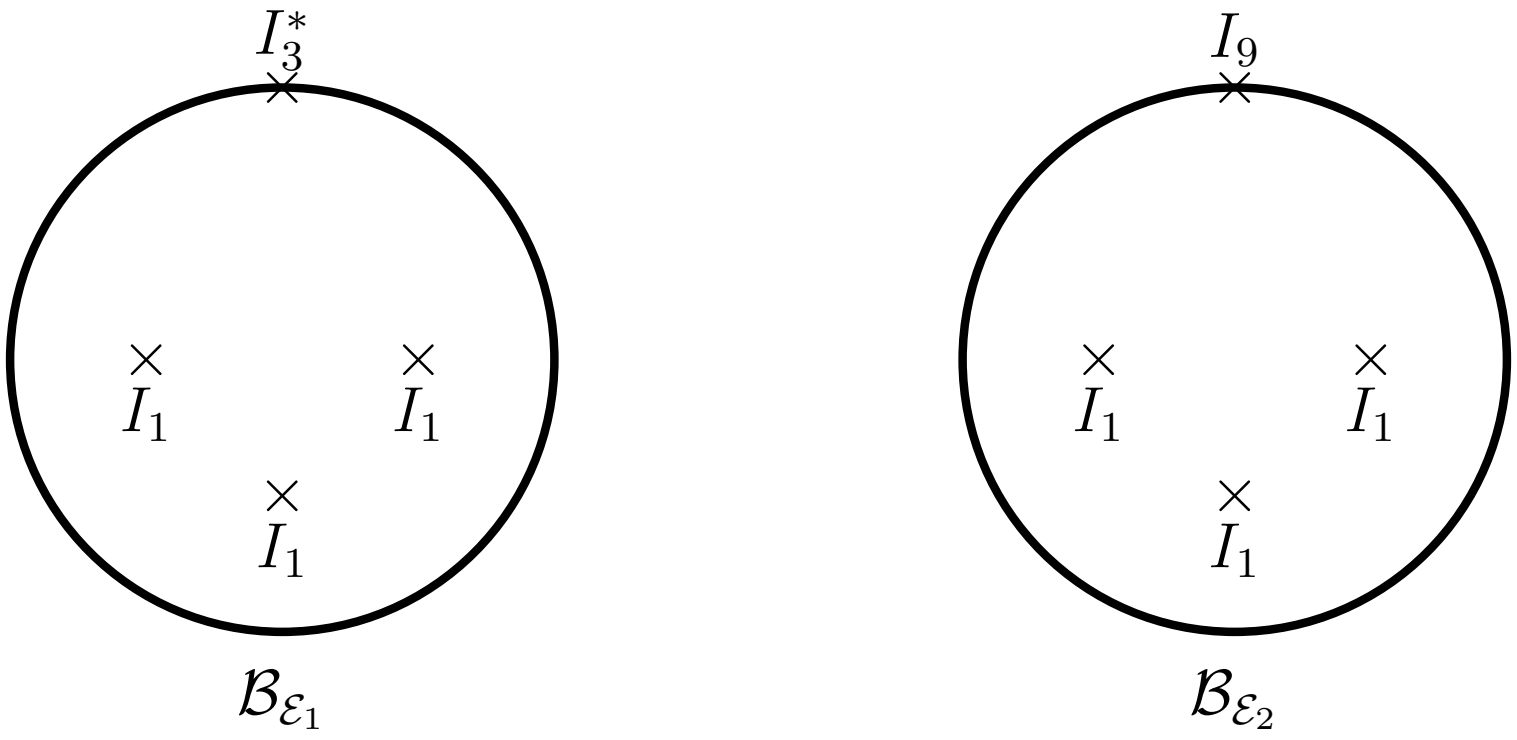
\begin{figure}[t]
    \centering
    \begin{tikzpicture}[scale=.9]
    \begin{scope}
        \node at (0,2.35) {\large $I_3^\ast$};
        \draw[ultra thick] (0,0) circle (2);
        \node at (0,2) {\large $\times$};
        \node at (-1,0) {\large $\times$};
        \node at (-1,-0.4) {\large $I_1$};
        \node at (1,-0.4) {\large $I_1$};
        \node at (0,-1.4) {\large $I_1$};
        \node at (1,0) {\large $\times$};
        \node at (0,-1) {\large $\times$};
        \node at (0,-2.5) {\large $\mathcal{B}_{\mathcal{E}_1}$};
    \end{scope}
    \begin{scope}[shift={(7,0)}]
        \node at (0,2.35) {\large $I_9$};
        \draw[ultra thick] (0,0) circle (2);
        \node at (0,2) {\large $\times$};
        \node at (-1,-0.4) {\large $I_1$};
        \node at (1,-0.4) {\large $I_1$};
        \node at (1,0) {\large $\times$};
        \node at (-1,0) {\large $\times$};
        \node at (0,-1) {\large $\times$};
        \node at (0,-1.4) {\large $I_1$};
        \node at (0,-2.5) {\large $\mathcal{B}_{\mathcal{E}_2}$};
    \end{scope}
    \end{tikzpicture}
    \caption{On the left, the Coulomb branch of $\mathcal{E}_1$, on the right the Coulomb branch of $\mathcal E_2$.}
    \label{fig:SU3u0uplane}
\end{figure}

\paragraph{The $v=0$ elliptic locus.}
Let us first consider the elliptic loci at $v=0$. In this case, the hyper-elliptic curve is simply given as
\begin{equation}
    (\Sigma_{SU(3)}|_{v=0}) \ : \ y^{2} =  (x^{3}-ux)^{2} -  \Lambda^{6}\,.
\end{equation}
Following Theorem 4.2 of \cite{wetherell1997bounding}, we observe that the curve $(\Sigma_{SU(3)}|_{v=0})$ admit a map to two elliptic curves $\mathcal{E}_{1}\times\mathcal{E}_{2}$, i.e.,
\begin{equation}\label{eq:C-v=0-degenrate-E1-E2}
    \Sigma_{SU(3)}|_{v=0}\  \xrightarrow[]{\, \varphi_{1} \times \varphi_{2} \,}\  \mathcal{E}_{1} \times \mathcal{E}_{2}\,,
\end{equation}
with the maps $\varphi_{1}$ and $\varphi_{2}$ are given by
\begin{equation}\label{eq:vphi1-2-maps}
    \varphi_{1}\,:\, (x,y) \mapsto (x^{2},y)\,,\qquad\varphi_{2}\,:\, (x,y) \mapsto (x^{-2},y x^{-3})\,.
\end{equation}
The curve $\mathcal{E}_{1}$ is given by:
\begin{equation}\label{eq:curve-E1-4d}
    (\mathcal{E}_{1}) \ : \ y^{2}=x(x-u)^2-\Lambda^6\,.  
\end{equation}
The quantum discriminants and $j$-invariants of $\mathcal{E}_1$ are therefore:
\begin{align}
    \Delta_{\mathcal{E}_1}=16\Lambda^6(4u^3-27\Lambda^6)\,, && j_{\mathcal{E}_1}(u,\Lambda)= \frac{256 u^6}{\Lambda^6(4u^3-27\Lambda^6)}\,.
\end{align}
We then observe that $\mathcal{E}_1$ admits three singularities in the bulk and one at infinity at which the curve degenerates as $[I_1,I_1,I_1;I_3^\ast]$-type Kodaira singularities. The singularities of $\mathcal{E}_1$ are depicted on the l.h.s. of Figure~\ref{fig:SU3u0uplane}. An important observation is that the torsion part of the Mordell-Weil group of $\mathcal{E}_1$ is trivial:
\begin{align}
    {\rm MW}(\mathcal{E}_1)=\mathbb{Z}\,, && {\rm MW}_{\rm tors.}(\mathcal{E}_1)=0\,.
\end{align}
We can perform a similar analysis for $\mathcal{E}_{2}$ which is given by:
\begin{equation}\label{eq:curve-E2-4d}
(\mathcal{E}_{2})\ :\   y^{2}= (1-ux)^2-\Lambda^6x^3\,.
\end{equation}
The associated quantum discriminant and $j$-invariant of the curve $\mathcal{E}_{2}$ are then given by
\begin{align}
    \Delta_{\mathcal{E}_{2}}=16\Lambda^{18}\left( 4u^{3}-27\Lambda^{6}\right)\,, && j_{\mathcal{E}_2}(u,\Lambda)=\frac{256u^3(u^3-6\Lambda^6)^3}{\Lambda^{18}(4u^3-27\Lambda^6)}\,.
\end{align}
Similarly the $\mathcal{E}_2$ curve admits three singularities in the bulk and one at infinity with degenerate fibers of Kodaira type $[3I_1;I_9]$. The $u$-plane of the $\mathcal{E}_2$ curve is depicted on the r.h.s. of Figure~\ref{fig:SU3u0uplane}.
Interestingly $\mathcal{E}_2$ admits a Mordell-Weil group with a non-trivial torsion part which we interpret as the group of electric $1$-form symmetries:
\begin{align}
    {\rm MW}_{\rm tors.}(\mathcal{E}_2) = \{ O,(0,1),(0,-1)\} \cong \mathbb{Z}_3^{[1,e]}\,.
\end{align}

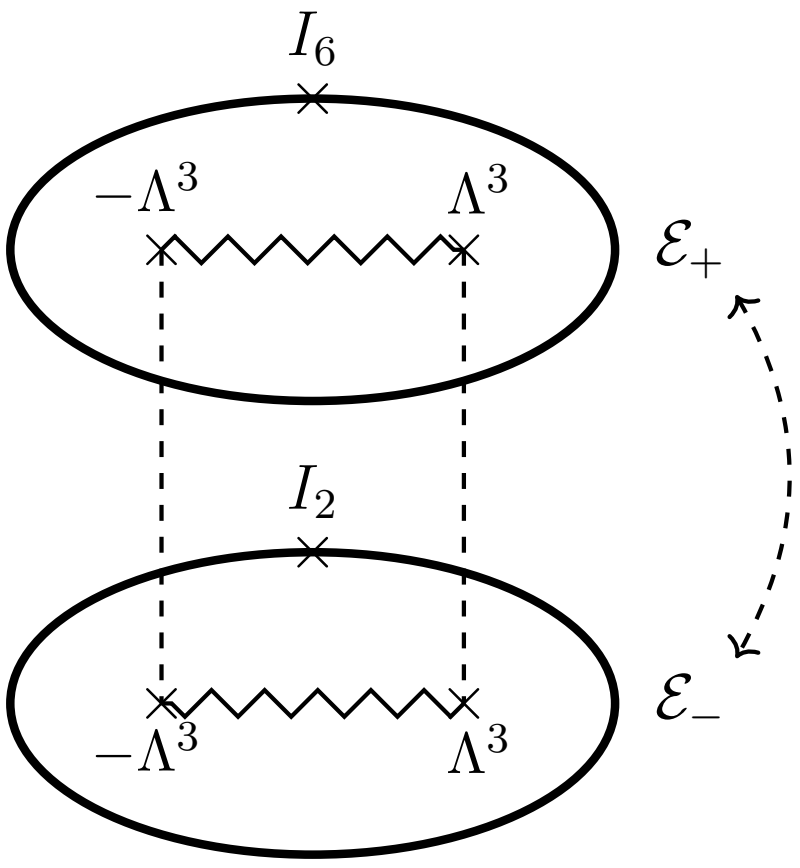
\begin{figure}[htbp]
    \centering
    \begin{tikzpicture}
        \begin{scope}
            \draw[ultra thick] (0,0) ellipse [x radius=2cm, y radius=1cm];
            \node at (0,1) {\large $\times$};
            \node at (0,1.4) {\large $I_{6}$};
            \node at (2.5,0) {\large $\mathcal{E}_+$};
            \node at (-1,0) {\large $\times$};
            \node at (-1.1,0.4) {$-\Lambda^3$};
            \node at (1.1,0.4) {$\Lambda^3$};
            \node at (-1.1,-3.3) {$-\Lambda^3$};
            \node at (1.1,-3.3) {$\Lambda^3$};
            \node at (1,0) {\large $\times$};
            \node at (-1,-3) {\large $\times$};
            \node at (1,-3) {\large $\times$};
            \draw[thick,decorate, decoration=zigzag] (-1,0) -- (1,0);
            \draw[thick,decorate, decoration=zigzag] (1,-3) -- (-1,-3);
            \draw[thick,dashed] (-1,0) -- (-1,-3);
            \draw[thick,dashed] (1,0) -- (1,-3);
            \draw[ultra thick] (0,-3) ellipse [x radius=2cm, y radius=1cm];
            \node at (0,-2) {\large $\times$};
            \node at (0,-1.6) {\large $I_{2}$};
            \node at (2.5,-3) {\large $\mathcal{E}_-$};
            \draw[<->, bend left=30, thick,dashed] (2.8,-0.3) to (2.8,-2.7);
        \end{scope}
    \end{tikzpicture}
    \caption{The branched $v$-planes of the $\mathcal{E}_+$ and $\mathcal{E}_-$ curves.}
    \label{fig:vplanes}
\end{figure}

\begin{figure}[htbp]
    \centering
    \begin{tikzpicture}
        \begin{scope}
            \node at (0,-2.4) {\large $I_2$};
            \node at (0,2.35) {\large $I_6$};
            \draw[ultra thick] (0,0) circle (2);
            \node at (0,-2) {\large $\times$};
            \node at (0,2) {\large $\times$};
            \node at (-1,0) {\large $\times$};
            \node at (-1,-0.4) {\large $II$};
            \node at (1,-0.4) {\large $II$};
            \node at (1,0) {\large $\times$};
            \node at (2.7,-0.1) {\large $\widetilde{\mathcal{E}}_-$};
        \end{scope}
        \draw[<->, bend left=30, thick,dashed] (2.8,0.4) to (5,0.4);
        \begin{scope}[shift={(8,0)}]
            \node at (0,-2.4) {\large $I_6$};
            \node at (0,2.35) {\large $I_2$};
            \draw[ultra thick] (0,0) circle (2);
            \node at (0,-2) {\large $\times$};
            \node at (0,2) {\large $\times$};
            \node at (-1,0) {\large $\times$};
            \node at (-1,-0.4) {\large $II$};
            \node at (1,-0.4) {\large $II$};
            \node at (1,0) {\large $\times$};
            \node at (-2.7,-0.1) {\large $\widetilde{\mathcal{E}}_+$};
        \end{scope}
    \end{tikzpicture}
    \caption{On the left, the Kodaira fibers on the resolved $v$-plane of $\widetilde{\cal E}_-$, on the right the singularities of the resolved $v$-plane of $\widetilde{\cal E}_+$.}
    \label{fig:rvplaneEpEm}
\end{figure}
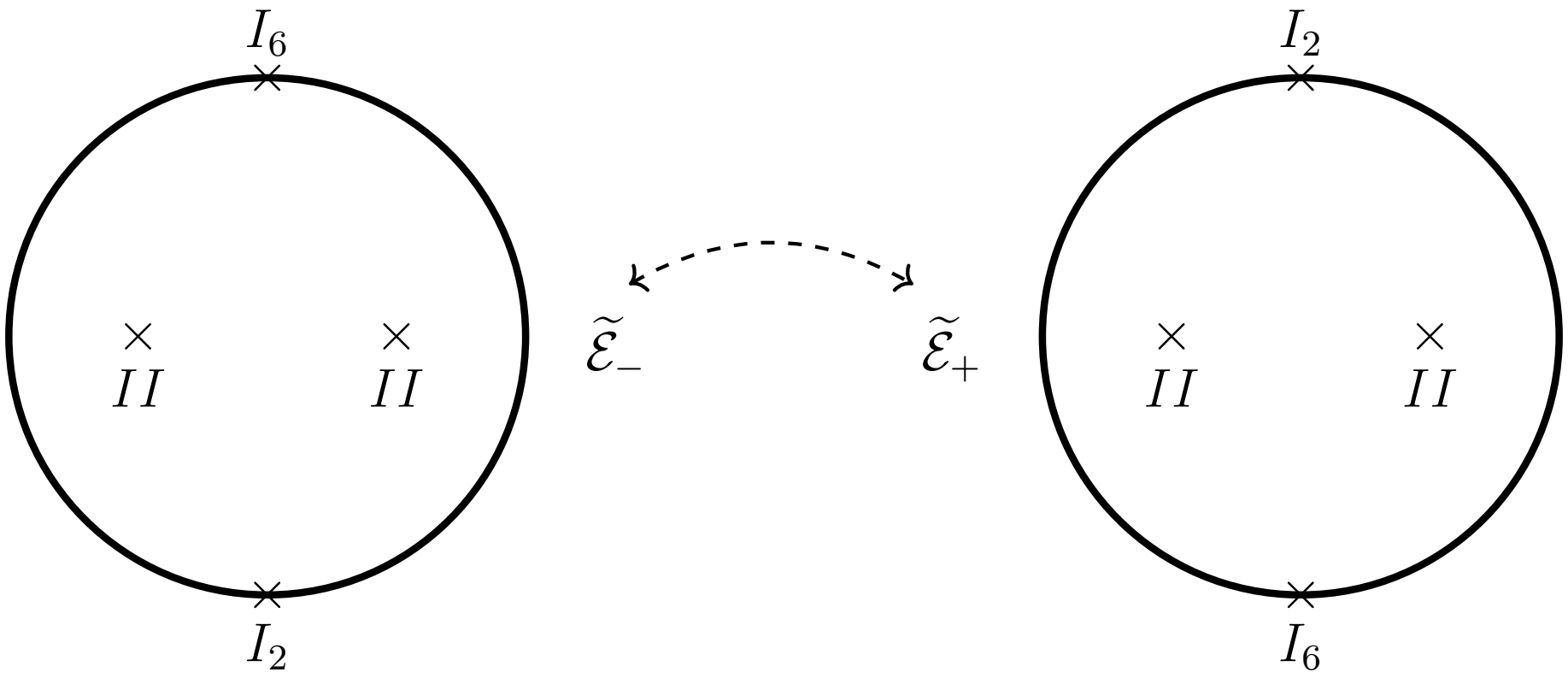

\paragraph{The $u=0$ elliptic locus.}
We can then perform a similar analysis on the $u=0$ elliptic locus. In that case, the hyper-elliptic curve reduces to:
\begin{align}
    (\Sigma_{SU(3)}|_{u=0}) \ : \ y^2= (x^3-v)^2-\Lambda^6\,.
\end{align}
Similarly to the $v=0$, we can construct a pair of maps $\varphi_-\times \varphi_+$ leading to a pair of elliptic curves $\mathcal{E}_- \times \mathcal{E}_+$ given by:
\begin{align}
    (\mathcal{E}_{\pm}) \ : \ y^2= \pm 2\left(\frac{v}{\sqrt{v^2-\Lambda^6}} \mp 1\right)x^3+(1-3x)^2\,.
\end{align}
These curves admit the following $j$-invariants and quantum discriminant:
\begin{equation}
    \Delta_{\pm}= -6912\frac{\Lambda^{6}(v\mp\sqrt{v^2-\Lambda^6})^{2}}{(v^2-\Lambda^6)^2}\,, \quad j_\pm(v,\Lambda)=\mp432\frac{\sqrt{v^2-\Lambda^6}(4v\pm5\sqrt{v^2-\Lambda^6})^3}{\Lambda^6(v\mp \sqrt{v^2-\Lambda^6})^2}\,.
\end{equation}
However, since $j_\pm$ are branched over the $v$-plane the singularities at $v=\pm\Lambda^3$, do not correspond to Kodaira classified singular fibers and we have:
\begin{equation}
\begin{cases}
j_\pm(v,\Lambda)\propto\sqrt{v-\Lambda^3},&v\to\Lambda^3,\\
j_\pm(v,\Lambda)\propto\sqrt{v+\Lambda^3},&v\to-\Lambda^3,
\end{cases}
\end{equation}
The $v$-planes of the curves ${\cal E}_\pm$ therefore admit a branch-cut as depicted by Figure~\ref{fig:vplanes} and crossing the cut exchanges the $v$-planes.
In order to resolve the singularities, one shall consider the $2$-fold cover of the $v$-plane leading to the Kodaira classified singular fibers given by the resolved $v$-plane Figure~\ref{fig:rvplaneEpEm}. The $\widetilde{\cal E}_+$ and $\widetilde{\cal E}_-$ curves are exchanged by $v\to -v$. Importantly, the elliptic locus at $u=0$ allows to capture the Argyres-Douglas point of type $(A_1,A_2)$ given by type $II$ Kodaira fiber. As a consequence of [Lemma 7.8,~\cite{Shutt2010}], also see the discussion in appendix \ref{app:MW-tor-group}, the presence of type $II$ Kodaira singularities forces
\begin{align}
    {\rm MW}_{\rm tors.}(\widetilde{\cal E}_{+})={\rm MW}_{\rm tors.}(\widetilde{\cal E}_{-})=0\,.
\end{align}
This is consistent with the fact that Argyres-Douglas of type $(A_1,A_2)$ theory have a trivial defect group~\cite{DelZotto:2020esg}.
\paragraph{}
As a partial conclusion, using the framework of the elliptic loci, we can describe the hyper-elliptic $SU(3)$ curves by four elliptic curves. Among those two allow to capture the physics at the Argyres-Douglas points, only one admits a non-trivial Mordell-Weil torsion group. Using the Vélu formula~\cite{Velu1971,Closset:2023pmc}, or alternatively using the Hauptmoduln of the congruence subgroups of $SL(2,\mathbb{Z})$~\cite{Maier2009,Aspman:2020lmf}, we can use the torsion point to construct a new $3$-isogenous curve and access information about the others global variants.

\subsubsection{Navigating between global variants}

\begin{figure}[htbp]
    \centering
    \begin{tikzpicture}
        \draw[ultra thick] (0,0) circle (1.4);
        \draw[ultra thick] (-4,0) circle (1.4);
        \node (A1) at (-4.75,-0.5) {$\times$};
        \node[above=0.01] at (A1) {$I_1$};
        \node (A2) at (-4,-0.5) {$\times$};
        \node[below=0.01] at (A2) {$I_1$};
        \node (A3) at (-3.25,-0.5) {$\times$};
        \node[above=0.01] at (A3) {$I_1$};
        \node (A4) at (-4,1.4) {$\times$};
        \node[above=0.01] at (A4) {$I_9$};
        \draw[ultra thick] (4,0) circle (1.4);
        \node (A1) at (-0.75,-0.5) {$\times$};
        \node[above=0.01] at (A1) {$I_3$};
        \node (A2) at (0,-0.5) {$\times$};
        \node[below=0.01] at (A2) {$I_3$};
        \node (A3) at (0.75,-0.5) {$\times$};
        \node[above=0.01] at (A3) {$I_3$};
        \node (A4) at (0,1.4) {$\times$};
        \node[above=0.01] at (A4) {$I_3$};
        \node (A1) at (3.25,-0.5) {$\times$};
        \node[above=0.01] at (A1) {$I_9$};
        \node (A2) at (4,-0.5) {$\times$};
        \node[below=0.01] at (A2) {$I_1$};
        \node (A3) at (4.75,-0.5) {$\times$};
        \node[above=0.01] at (A3) {$I_1$};
        \node (A4) at (4,1.4) {$\times$};
        \node[above=0.01] at (A4) {$I_1$};
        \draw[ultra thick] (7,1.7) circle (1.4);
        \node (A1) at (6.25,-0.5+1.7) {$\times$};
        \node[above=0.01] at (A1) {$I_1$};
        \node (A2) at (7,-0.5+1.7) {$\times$};
        \node[below=0.01] at (A2) {$I_9$};
        \node (A3) at (7.75,-0.5+1.7) {$\times$};
        \node[above=0.01] at (A3) {$I_1$};
        \node (A4) at (7,1.4+1.7) {$\times$};
        \node[above=0.01] at (A4) {$I_1$};
        \draw[ultra thick] (7,-1.7) circle (1.4);
        \node (A1) at (6.25,-0.5-1.7) {$\times$};
        \node[above=0.01] at (A1) {$I_1$};
        \node (A2) at (7,-0.5-1.7) {$\times$};
        \node[below=0.01] at (A2) {$I_1$};
        \node (A3) at (7.75,-0.5-1.7) {$\times$};
        \node[above=0.01] at (A3) {$I_9$};
        \node (A4) at (7,1.4-1.7) {$\times$};
        \node[above=0.01] at (A4) {$I_1$};
        \node[below] at (-4,-1.4) {\small $\mathcal{E}_{SU(3)}=\mathcal{E}_2$};
        \node[below] at (0,-1.4) {\small $\mathcal{E}_{\mathfrak{su}(3)}=\mathcal{E}_2^\prime$};
        \node[below] at (4,-1.4) {\small $\mathcal{E}_{PSU(3)_0}$};
        \node[right] at (8.4,1.7) {\small $\mathcal{E}_{PSU(3)_1}$};
        \node[right] at (8.4,-1.7) {\small $\mathcal{E}_{PSU(3)_2}$};
        \draw[<-, bend left=30, thick] (-2.9,1.1) to (-1.1,1.1);
        \node at (-1.9,1.7) {\small $/\mathbb{Z}_3^{[1,m]}$};
        \draw[<->, bend right=30, dashed, thick] (-2.9,-1.1) to (-1.1,-1.1);
        \node at (-2,-1.6) {\small $3$-iso.};
        \draw[->, bend left=30, thick] (0.8,1.3) to (5.8,2.8);
        \draw[->, bend right=30, thick] (0.8,-1.3) to (5.8,-2.8);
        \node at (3.3,3.15) {\small $/\mathbb{Z}_3$};
        \node at (3.3,-3.15) {\small $/\mathbb{Z}_3$};
        \draw[->, bend left=30, thick] (-2.9+4,1.1) to (-1.1+4,1.1);
        \node at (2.1,1.7) {\small $/\mathbb{Z}_3^{[1,e]}$};
        \draw[<->, bend right=30, dashed, thick] (-2.9+4,-1.1) to (-1.1+4,-1.1);
        \node at (2,-1.6) {\small $3$-iso.};
        \draw[<->, bend left=30, thick] (4.6,1.4) to (5.5,1.9);
        \node at (4.9,2) {\small $T$};
        \node at (4.9,-2) {\small $T$};
        \draw[<->, bend right=30, thick] (4.6,-1.4) to (5.5,-1.9);
        \draw[<->, bend left=30, thick] (8,0.6) to (8,-0.6);
        \node at (8.4,0) {\small $T$};
    \end{tikzpicture}
    \caption{The $u$-planes at the elliptic locus $v=0$ of the global variants of $\mathfrak{su}(3)$ with their singularities and their relations.}
    \label{fig:uplaneSU3var}
\end{figure}
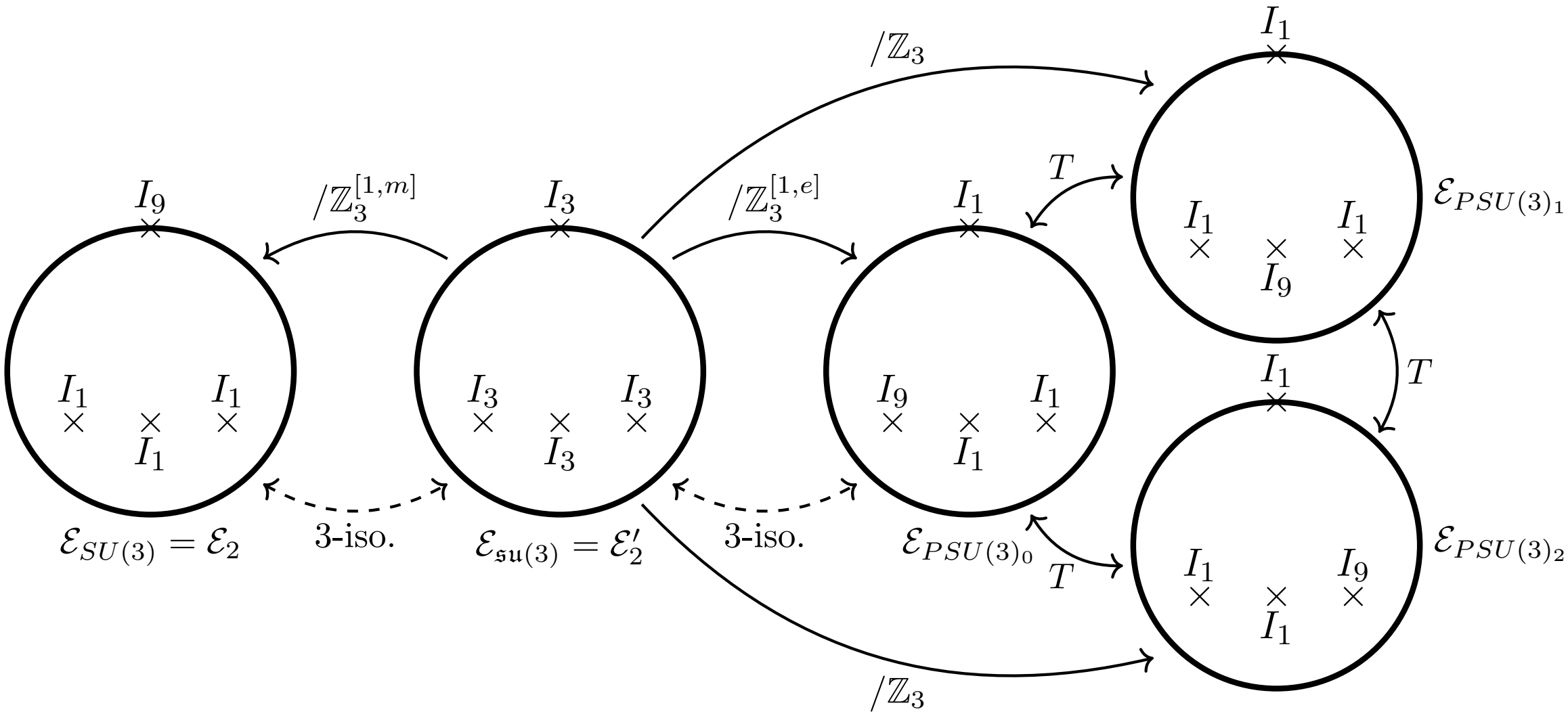

\paragraph{}
The most direct path to the global variants would be to use Vélu formula~\cite{Velu1971} and apply it to the torsion point of $\mathcal{E}_2$ in order to construct a new curve $\mathcal{E}_2^\prime$ which would be $3$-isogenous to the original one. A more direct path is to realise that the $u$-coordinate parametrising the Coulomb branch of $\mathcal{E}_2$ corresponds to the Hauptmodul of the congruence subgroup $\Gamma^0(9)$~\cite{Maier2009}. Given $\tau$ the complex structure moduli of $\mathcal{E}_2$, $u$ can therefore be written in terms of Dedekind $\eta$-functions as:
\begin{align}
    u(\tau)= \left(\frac{27}{4}\right)^{\frac{1}{3}} \left( 1+\frac{1}{3}\frac{\eta(\tau/9)^3}{\eta(\tau)^3}\right) \in \Gamma^0(9)\,.
\end{align}
At the level of the parameter $\tau$, the action of a $3$-isogeny simply corresponds to the parameter redefinition $\tau^\prime=\tau/3$ under which $u$ becomes the Hauptmodul of the congruence subgroup $\Gamma(3)$. The $j$-invariant associated with the Hauptmodul of $\Gamma(3)$ is then given by:
\begin{align}
    j_{\mathcal{E}_2^\prime}(u,\Lambda)=\frac{256u^3(u^3+54\Lambda^6)^3}{\Lambda^{6}(4u^3-27\Lambda^6)^3}\,,
\end{align}
corresponding to the curve:
\begin{align}
    (\mathcal{E}_2^\prime)\ :\ y^2 = x^3 + \left(ux + \frac{4u^3}{27}-\Lambda^6 \right)^2\,,
\end{align}
with quantum discriminant given by:
\begin{align}
    \Delta_{\mathcal{E}_2^\prime} \propto \Lambda^6(4u^3-27\Lambda^6)^3\,.
\end{align}
This curve admits three singularities in the bulk and one at infinity with Kodaira type $[3I_3;I_3]$. Strikingly it admits two non-interacting torsion points and the torsion part of the Mordell-Weil group is:
\begin{align}
    {\rm MW}_{\rm tors.}(\mathcal{E}_2^\prime) = \mathbb{Z}_3\oplus\mathbb{Z}_3 = \mathbb{D}_{\rm max}\,.
\end{align}
We interpret this group as the maximal defect group for the relative pure $\mathfrak{su}(3)$ theory. It is therefore natural to interpret $\mathcal{E}_2^\prime$ as the relative $\mathfrak{su}(3)$ theory. With this curve at hand, all other global variants can be reached by gauging a $\mathbb{Z}_3$ subgroup of $\mathbb{Z}_3\oplus\mathbb{Z}_3$. It is straightforward that the gauging of $\mathbb{Z}_3^{[1,m]}$ leads to the original $\mathcal{E}_2$ curve. The gauging of $\mathbb{Z}_3^{[1,e]}$ leads to the elliptic locus curve of $PSU(3)_0$, and the two dyonic $\mathbb{Z}_3$ subgroups of the defect group leads the elliptic locus curves of $PSU(3)_{1,2}$. The Coulomb branch of these variants with their singularities are depicted Figure~\ref{fig:uplaneSU3var} which corresponds to the elliptic fibers equivalent of Figure~\ref{fig:global-variants-su3}. 

\subsubsection{Genus \texorpdfstring{$2$}{2} global variants}

\begin{figure}[H]
    \centering
    \includegraphics[width=0.95\linewidth]{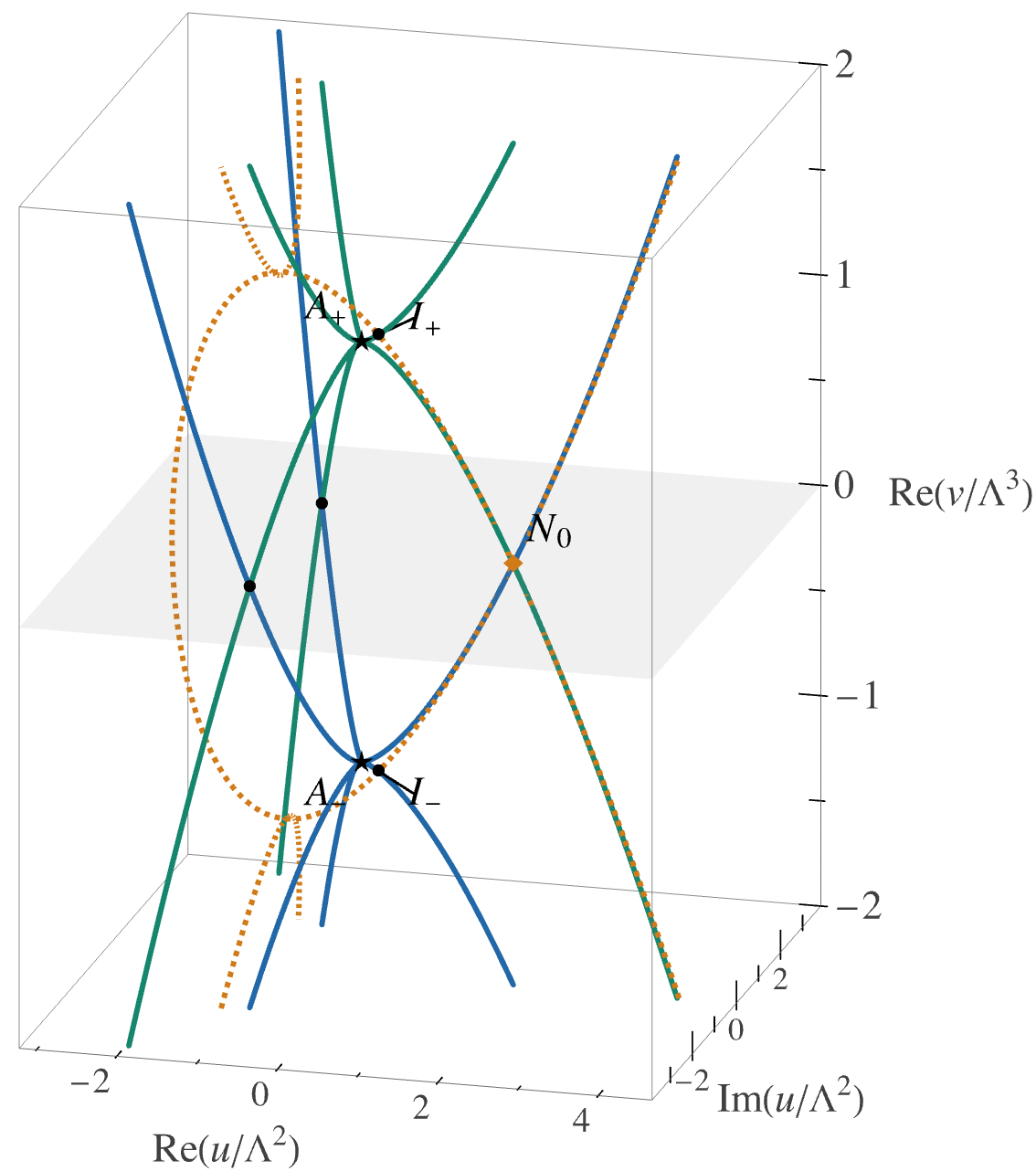}
    \caption{The discriminant loci of the $PSU(3)_0$ curve with the $6$ singular loci of $\Delta_+$ and $\Delta_-$ in blue and green and the $D_0=0$ locus in orange. $N_0$ denotes the point where we observe two massless BPS states and $D_0=0$, $I_\pm$ are points with one massless BPS state and $D_0=0$ and $A_\pm$ are the two Argyres-Douglas points.}
    \label{fig:PSU3discr}
\end{figure}

\paragraph{}
While, the elliptic loci approach allow to fully capture the defect groups of the different variants as well as their Argyres-Douglas points, it is tempting to ask how much of the full genus $2$ curve can be reconstructed. In particular, we are interested in algebraic expression for the curves of $PSU(3)_{0,1,2}$ and the relative $\mathfrak{su}(3)$ theory at generic points on the Coulomb branch. One important observation is following: the curves $\widetilde{\mathcal{E}}_\pm$ and $\mathcal{E}_1$ have a Mordell-Weil group with trivial torsion, they are therefore shared among all global variants. We use this observation to reconstruct the $PSU(3)_{0,1,2}$ curves, to do-so we assume that there exists $\Sigma_{PSU(3)_{0,1,2}}$ such that:
\begin{align}\label{eq:pairmapPSU}
    \Sigma_{PSU(3)_{0,1,2}}|_{v=0} \to \mathcal{E}_1 \times \mathcal{E}_{PSU(3)_{0,1,2}}\,,&& \Sigma_{PSU(3)_{0,1,2}}|_{u=0} \to \mathcal{E}_+ \times \mathcal{E}_-\,.
\end{align}
The existence of such a curve is not guaranteed and relies on the property that the Abelian variety corresponding to the fiber of the Coulomb branch is described by the Jacobian of an hyper-elliptic curve. We start by considering $\Sigma_{PSU(3)_{0,1,2}}|_{v=0}$ which can be directly reconstructed following~\cite{shaska2001} as:
\begin{align}
    (\Sigma_{PSU(3)_{n}}|_{v=0})\ :\ y^2 = (x^3-(u+3\Lambda_n)x)^2 - \frac{(2u-3\Lambda_n)(6x^2+2u-3\Lambda_n)^3}{54(8u+15\Lambda_n)}\,,
\end{align}
with $\Lambda_n=2^{1/3}\zeta_3^n \Lambda^2$ and $n=0,1,2$. We observe that the curve appears in a form which is compatible with the model $y^2=G(x)^2-\lambda H(x)^3$ (with $G$ a cubic, $H$ a quadratic polynomial and $\lambda$ a constant)~\cite{BruinFlynnTesta2014} for curves with Jacobian admitting $3$-torsion. We then consider a deformation with $v\neq 0$ which respects this structure, namely we deform $G$, $H$ and $\lambda$ independently. In addition, we suppose that the $v\neq 0$ deformation respects the $(x,v)\to(-x,-v)$ symmetry. We then use the map~\eqref{eq:pairmapPSU} to $\mathcal{E}_\pm$ at $u=0$ to fix the free parameters of the $v\neq 0$ deformation. This procedure allows to completely determine the curve and the $PSU(3)_{0,1,2}$ curves are modelled by:
\begin{align}\label{eq:PSUcurve}
    (\Sigma_{PSU(3)_{n}})\ : \ y^2 = \left(x^3-(u+3\Lambda_n)x-v\right)^2- \frac{[6(2u-3\Lambda_n)x^2+36vx+(2 u-3\Lambda_n)^2]^3}{54[(2 u-3\Lambda_n)^2(8 u+15\Lambda_n)-216v^2]}\,,
\end{align}
for $n=0,1,2$. The quantum discriminant associated with this curve is then given by:
\begin{align}
    \Delta_{PSU(3)_n}=16\Lambda^6 D_n^2 \Delta_+ \Delta_-\,, && \begin{cases}
        \Delta_\pm :=4u^3-27(v\pm \Lambda^3)^2\,,\\
        D_n := (2u-3\Lambda_n)^2(8u+15\Lambda_n)-216v^2\,,
    \end{cases}
\end{align}
which differs from the $SU(3)$ quantum discriminant~\eqref{eq:SUdiscr} by an overall $\Lambda^{-12}D_n$ factor. The associated discriminant locus is given for $PSU(3)_0$ by Figure~\ref{fig:PSU3discr}. One should also notice that $D_n$ is the denominator of the second term on the r.h.s. of~\eqref{eq:PSUcurve}, it is then natural to ask what happens on the $D_n=0$ locus. On this locus the curves degenerates into a cuspidal curve modelled by:
\begin{align}
    Y^2 = -\left(6(2u-3\Lambda_n)x^2+36vx+(2 u-3\Lambda_n)^2\right)^3\,,
\end{align}
effectively on the $x$-plane we obtain two packs of three branch points. The cycle around three branch points is homologically trivial hence at $D_n=0$ this cycle can shrink and leads to a pair of elliptic curves. Concretely, the Jacobian of $\Sigma_{PSU(3)}$ at $D_n=0$ splits as a direct product of two elliptic curves. Finally, we distinguish three points at which we have simultaneously $\Delta_{\pm}=0$ and $D_n=0$ as depicted on Figure~\ref{fig:PSU3discr}. In particular, one interesting point is $N_n$ at which we have $D_n=\Delta_+=\Delta_-=0$, at this point the Jacobian splits as a product of two elliptic curves which are both singular due to a pair of mutually local BPS states becoming massless.

\paragraph{}
Finally, we shall comment on the relative $\mathfrak{su}(3)$ curve, following the same procedure it is possible to formulate a hyper-elliptic at $v=0$ which then reduces to $\mathcal{E}_1 \times \mathcal{E}_{\mathfrak{su}(3)}$. While such a construction exists we have not been able to find a $v\neq 0$ deformation with is compatible with the $3$-torsion form of~\cite{BruinFlynnTesta2014}. We conjecture that no such curve exists and that the $\mathfrak{su}(3)$ Abelian fibers over the Coulomb branch are not the Jacobian of a hyper-elliptic curve.

\newpage

\subsection{The 5d \texorpdfstring{$SU(3)_{0}$}{SU(3)0} on \texorpdfstring{$\mathbb{S}^{1}$}{S1} from M-theory}\label{subsec:5dsu3}

In the previous subsection, we have seen that the elliptic decomposition at special loci carries, more or less, the same information about the hyperelliptic curve of the 4d $SU(3)$ $\N=2$ gauge theory. Furthermore, by imploying the correspondence between the torsional part of the MW group and the 1-form symmetry, we were able to determine the structure of the elliptic curves at the decomposition loci for the magnetic and dyonic theories. This, in turn, enables us to reconstruct the hyperelliptic curves associated with these global variants.  

In this section, we ask the following question. How to define the decomposition for 5d $\N=1$ theories constructed by putting M-theory on local CY3 times $\mathbb{S}^{1}$? For rank-2, and rank-3 in section \ref{subsec:5dsu4}, the answer turned out to be outer automorphism. Specifically, the decomposition occurs at the $U$-plane, or the $U$-slice, that we obtain via quotients by the automorphism action. The purpose of this subsection is to verify and establish this claim. Once the elliptic decomposition has been obtained, the procedure described in the previous subsection can be applied, which we will not repeat it here. In such geometric engineering, the generalized $p$-form symmetries are captured through the geometric structures of the link space, see, e.g., \cite{Apruzzi:2021nmk,Heckman:2022muc,Najjar:2024vmm,Najjar:2025rgt,Najjar:2025htp,Khlaif:2025jnx}. For pure supersymmetric $SU(N)$ gauge theories, the electric and magnetic 1-form symmetries are given by particular torsional $\Z_{N}$ cycles of the link space. These information about the 1-form symmetries is encoded in the torsional MW group of the elliptic curves at the $U$-plane.

\paragraph{The mirror curve.}

Five-dimensional field theories, with eight real supercharges, can be constructed through M-theory compactification on local Calabi-Yau 3-folds (CY3) \cite{Intriligator:1997pq}. Interesting examples of these local Calabi--Yau 3-folds are provided by toric geometries, which have been explored extensively in the literature, including \cite{Katz:1996fh,Katz:1997eq,Intriligator:1997pq,Lawrence:1997jr,Chiang:1999tz,Hori:2000kt,Iqbal:2002ep,Wijnholt:2004rg,Brini:2009nbd,Closset:2020afy,Acharya:2021jsp}. The circle compactification of these theories results in 4d $\N=2$ KK theories, which admit (generalized) Seiberg-Witten geometries and differentials. It has been shown in \cite{Katz:1996fh,Chiang:1999tz} that the SW-geometry can be determined through the toric diagram associated with the local CY3 under consideration through the local mirror symmetry.

The vacuum expectation value of the 5d real scalar field of the vector multiplet $\phi^{\alpha}$ and the fifth component of the 5d gauge field $A_{5}^{\alpha}$ defines a parameter $X_{\alpha}$ given as
\begin{equation}\label{eq:operator-Xi}
    X_{\alpha}:= e^{R\left(\phi^{\alpha}+iA_{5}^{\alpha}\right)}=e^{Ra_{\alpha}}\,,
\end{equation}
with runs over the interior points of the toric diagram and $R$ is the radius of the compactification circle. For $\mk{su}(N)$ gauge theories, the index $\alpha=1,\cdots,N$ with $N=\#\text{interior points}+1$, and $X_{\alpha}$ in this case satisfy
\begin{equation}\label{eq:vev-X-i}
    \prod_{\alpha=1}^{N}\, X_{\alpha}= 1\,. 
\end{equation}

There is a substantial body of literature devoted to determining the SW curves and differentials for various examples of toric geometries; see, e.g., \cite{}. In our case, however, we are interested in those associated with 5d $SU(N)_{\kappa}$ gauge theories, which are given by \cite{Brini:2009nbd}
\begin{equation}\label{eq:Sigma-SUN-kappa}
    \Sigma_{SU(N)_{\kappa}}\ : \ y^{2} =  P_{N}(x)^{2} - 4q x^{N-\kappa}\,.
\end{equation}
Here, $(x,y)$ are the coordinates on $ \Sigma_{SU(N)_{\kappa}}$, $q$ is identified with the coupling, and the polynomial $P_{N}(x)$ is given as
\begin{equation}
    P_{N}(x) =  \prod_{\alpha} (x - X_{\alpha}) = \sum_{k=0}^{N} (-1)^{k} U_{k}  x^{N-k}\,,
\end{equation}
with $\{U_{k}\}_{k=1,\cdots,N-1}$ are the 5d CB parameters. These parameters are defined as:
\begin{equation}
    U_{k} =  \sum_{k} X_{\alpha_{1}} X_{\alpha_{2}} \cdots X_{\alpha_{k}}\,.
\end{equation}

\subsubsection{The 5d \texorpdfstring{$SU(3)_{0}$}{SU(3)0} curve and the $U$-plane}

From the general form in \eqref{eq:Sigma-SUN-kappa}, the standard curve of the $SU(3)_{0}$ theory is given as
\begin{equation}\label{eq:SU(3)0-curve-from-toric-mirror}
\left(\Sigma_{SU(3)_{0}} \right)\quad : \quad     y^{2}= (x^3-U_1 x^{2}+U_{2}-1)^2-4qx^{3}\,.
\end{equation}
These CB parameters can be simply written as
\begin{equation}\label{eq:5d-CB-moduli-in-Xi}
    U_{1} = \sum_{\alpha=1}^{3} X_{\alpha} ,\qquad U_{2} = \sum_{\alpha=1}^{3} X_{\alpha}^{-1}\,.
\end{equation}
For small radius $R$, these parameters have the expansion
\begin{equation}
        U_{1}= 3+ R^{2}u+\frac{1}{2}R^{3}v+O(R^4) \quad\text{and}\quad  
        U_{2}= 3+ R^{2}u-\frac{1}{2}R^{3}v+O(R^4)\,.
\end{equation}
We note that the elliptic locus of \eqref{eq:C-v=0-degenrate-E1-E2} at $v=0$ is given by a special locus in the 5d Coulomb branch, defined by $U_{1}= U_{2}:=U$ which is known as the $U$-plane, see, e.g., \cite{}. Therefore, the analysis of the elliptic loci should be carried over the $U$-plane. Furthermore, in this limit, the 5d and 4d coordinates and the dynamically-generated quantum scales are related as  
\begin{equation}\label{eq:4d-limit-xyuq}
    x = e^{R x_{4d}} =  1 +  R x_{4d} + \mathcal{O}(R^{2})\,,\qquad y =  R^{3} y_{4d} + \mathcal{O}(R^{4}) \qquad 4q = R^{6} \Lambda^{6}\,.
\end{equation}

\paragraph{The $U$-plane and the K\"ahler moduli space.}

The local toric CY3 geometry in the case at hand is known as the (ladder) hyperconifold, see \cite{Acharya:2020vmg,Najjar:2022eci}, which corresponds to a cone over the Sasaki--Einstein manifold $Y^{(3,0)}$. The fiber K\"ahler parameters, $t_{f,a}$ with $a=1,2$,  of this geometry correspond to W-bosons, which take values in roots of the $\mk{su}(3)$ algebra. Hence, we have  
\begin{equation}
    t_{f,a}=  \alpha_{a}\cdot\phi\,,\quad \text{where} \quad  \phi=\mathrm{diag}(\phi_{1},\phi_{2},\phi_{3}) \ \  \  \text{with}\ \  \ \sum_{j=1}^{3}\phi_{j}=0\,. 
\end{equation}
The same relation holds when compactifying the 5d theory on a circle, up to a factor of the radius $R$, where we now interpret $\phi$ as the complexified scalar field. Inverting these relations results in
\begin{equation}
    R \phi_{1} = \frac{1}{3}(2t_{f,1} + t_{f,2})\,,\qquad R \phi_{2} = \frac{1}{3}(t_{f,2} - t_{f,1})\,,\qquad R \phi_{3} = -\frac{1}{3}(t_{f,1} + 2t_{f,2})\,.
\end{equation}
The 4d Coulomb branch parameters $(u,v)$ can be written in terms of the fibre K\"ahler parameters as
\begin{equation}\label{eq:u-v-paramters-in-Kahler-moduli}
    \begin{split}
        R^{2}u&=\frac{1}{3}(t_{f,1}^{2}+t_{f,1}t_{f,2}+t_{f,2}^{2})\,,
        \\
        R^{3}v&=\frac{1}{27}(t_{f,1}-t_{f,2})(2t_{f,1}+t_{f,2})(t_{f,1}+2t_{f,2})\,.
    \end{split}
\end{equation}
At this point, we observe that there are 3 different possible relations between $t_{f,1}$ and $t_{f,2}$ that give the elliptic loci at $v=0$. We can restrict ourselves to the chamber where $t_{f,a}\geq 0$; hence, we are left with
\begin{equation}\label{eq:t1=t2-elliptic-loci}
    t_{f,1}=t_{f,2}\,,\qquad \text{at the $v=0$ elliptic loci}\,.
\end{equation}
From \eqref{eq:u-v-paramters-in-Kahler-moduli}, we observe that there is no point in the K\"ahler moduli space that reaches the $u=0$ elliptic loci. Therefore, in this subsection, we are blind to the AD points. Here, the $v=0$ elliptic loci is associated with a special locus in the K\"ahler moduli space. At this special locus we have the following procedure:
\begin{itemize}
    \item We show that there exists a quotient of the $A$- and $B$-cycles associated with the 5d $SU(3)_{0}$ theory under which the cycles reduce to two copies of the $A$- and $B$-cycle system of the $E_{0}$ theory. Hence, the resulting BPS spectrum consists of two copies of the $E_{0}$ BPS spectrum.

    \item We argue that this quotient can be interpreted as folding the $SU(3)_{0}$ toric diagram along a special line, thereby recovering two copies of the toric diagram of the $E_{0}$ theory.

    \item We interpret the action on the $A$ and $B$ cycles and the toric diagram in terms of $\Z_{2}^{\mathrm{out}}$ automorphism. By quotienting the hyper-elliptic curve at the $U$-plane with the automorphism action, we arrive at the decomposition to two elliptic curves.
\end{itemize}

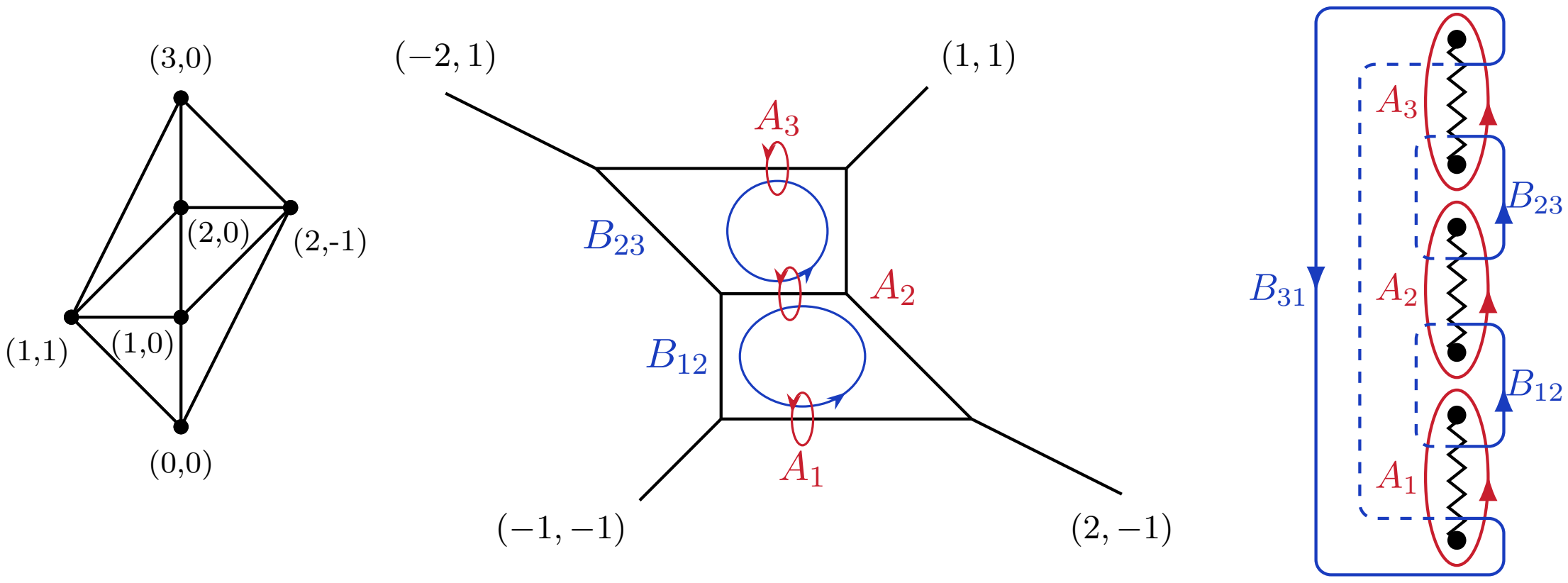
\begin{figure}[t]
  \centering
  \begin{tikzpicture}[scale=0.73]
    \begin{scope}[shift={(-8.5,-0.1)}, scale=1.4]
      \foreach \j in {0,...,3} \coordinate (C\j) at (0,\j);
      \coordinate (L) at (-1,1);
      \coordinate (R) at ( 1,2);
      \draw[toric] (C0) -- (R) -- (C3) -- (L) -- cycle;   
      \draw[toric] (C0) -- (C3);                          
      \foreach \p in {C1,C2} {
        \draw[toric] (L) -- (\p);
        \draw[toric] (R) -- (\p);
      }
      \foreach \p in {C0,C1,C2,C3,L,R}
        \node[lattice] at (\p) {};
    \end{scope}

  \begin{scope}[shift={(-8.5,-0.1)}, scale=1]
  \node[lattice, label={[font=\scriptsize]below:{(0,0)}}] at (C0) {}; 
  \node[lattice, label={[font=\scriptsize, xshift=4pt, yshift=2pt]below left:{(1,0)}}] at (C1) {};
  \node[lattice, label={[font=\scriptsize, xshift=10pt, yshift=3pt]below:{(2,0)}}] at (C2) {};
  \node[lattice, label={[font=\scriptsize]above:{(3,0)}}] at (C3) {};
  \node[lattice, label={[font=\scriptsize, xshift=5pt]below left:{(1,1)}}] at (L) {};
  \node[lattice, label={[font=\scriptsize, xshift=-5pt]below right:{(2,-1)}}] at (R) {};
\end{scope}
\begin{scope}[scale=0.8]

    \coordinate (a1) at (-2,0); \coordinate (b1) at (2,0);   
    \coordinate (a2) at (-2,2); \coordinate (b2) at (0,2);   
    \coordinate (a3) at (-4,4); \coordinate (b3) at (0,4);   

    \draw[brane] (a1) -- (b1);  \draw[brane] (a2) -- (b2);  \draw[brane] (a3) -- (b3);
    \draw[brane] (a1) -- (a2) -- (a3);
    \draw[brane] (b1) -- (b2) -- (b3);

    \draw[brane] (a1) -- ++(-1.3,-1.3) node[charge, below left=-1pt] {$(-1,-1)$};
    \draw[brane] (b1) -- ++( 2.4,-1.2) node[charge, below=1pt]       {$(2,-1)$};
    \draw[brane] (a3) -- ++(-2.4, 1.2) node[charge, above=1pt]       {$(-2,1)$};
    \draw[brane] (b3) -- ++( 1.3, 1.3) node[charge, above right=-1pt]{$(1,1)$};

    \draw[Bcycle=0.88] (-0.7,1.0) ellipse [x radius=1.0, y radius=0.8];
    \draw[Bcycle=0.88] (-1.1,3.0) ellipse [x radius=0.8, y radius=0.8];
    \node[Bcol] at (-2.7,1.0) {$B_{12}$};
    \node[Bcol] at (-3.7,2.9) {$B_{23}$};

    \draw[Acycle=0.45] (-0.7,0) ellipse [x radius=0.17, y radius=0.42];
    \draw[Acycle=0.45] (-0.9,2) ellipse [x radius=0.17, y radius=0.42];
    \draw[Acycle=0.45] (-1.1,4) ellipse [x radius=0.17, y radius=0.42];
    \node[Acol] at (-0.7,-0.8) {$A_1$};
    \node[Acol] at ( 0.75,2.1) {$A_2$};
    \node[Acol] at (-1.1, 4.8) {$A_3$};
    \end{scope}

    \begin{scope}[shift={(7.8,-1.55)}, scale=0.8, clabel/.style={font=\small}]
      \foreach \y [count=\i] in {0,2,3,5,6,8,9.2}
        \coordinate (p\i) at (0,\y);

      \draw[cut] (p1) -- (p2);
      \draw[cut] (p3) -- (p4);
      \draw[cut] (p5) -- (p6);

      \foreach \c/\n in {1/1, 4/2, 7/3} {
        \draw[thick, Acol] (0,\c) ellipse [x radius=0.5, y radius=1.4];
        \draw[arr, Acol] (0.5,\c-0.25) -- (0.5,\c+0.05);
        \node[clabel, Acol] at (-0.95,\c) {$A_{\n}$};
      }

      \draw[pathcyc, Bcol] (0,7.6) -- (0.75,7.6) -- (0.75,8.5) -- (-2.25,8.5)
                 -- (-2.25,-0.55) -- (0.75,-0.55) -- (0.75,0.35) -- (0,0.35);
      \draw[sheet2, Bcol] (0,0.35) -- (-1.55,0.35) -- (-1.55,7.6) -- (0,7.6);
      \draw[arr, Bcol] (-2.25,4.3) -- (-2.25,3.95);
      \node[clabel, Bcol] at (-2.85,4.0) {$B_{31}$};

      \foreach \l/\r/\lab in {1.5/3.45/12, 4.5/6.45/23} {
        \draw[pathcyc, Bcol] (0,\l) -- (0.75,\l) -- (0.75,\r) -- (0,\r);
        \draw[sheet2, Bcol] (0,\l) -- (-0.65,\l) -- (-0.65,\r) -- (0,\r);
        \draw[arr, Bcol] (0.75,{(\l+\r)/2-0.3}) -- (0.75,{(\l+\r)/2});
        \node[clabel, Bcol] at (1.25,{(\l+\r)/2}) {$B_{\lab}$};
      }

      \foreach \i in {1,...,6}
        \node[bpoint] at (p\i) {};
    \end{scope}
  \end{tikzpicture}
  \caption{The toric diagram, the 5-brane web and the $A$ and $B$ cycles of the Seiberg--Witten curve associated with the 5d $SU(3)_0$ theory. The brane web comes with the $A$ and $B$ cycles, and the same cycles are shown on the right in terms of the branch points and cuts of the curve. Note that one can associate the $A$ and $B$ cycles to the toric diagram directly. In particular, there are two $B$ cycles associated with the internal nodes and three $A$ cycles associated with the internal vertical lines, see Figure \ref{fig:su4-0-brane-with-cycles}. These vertical lines give the ruling structure which enables the $\mk{su}(3)$ gauge theory description, see, e.g., \cite{Najjar:2022eci,Najjar:2023hee,Najjar:2025rgt}.}
  \label{Fig:su3-0-and-brane-web}
\end{figure}


\subsubsection{The \texorpdfstring{$SU(3)_{0}$}{SU(3)0} toric folding}

The question we would like to address here is whether there is an operation on the toric diagram of the $SU(3)_{0}$ theory that allows us to see, at least, one of these rank-1 theories. It turns out that we can obtain the $E_{0}$ theory, or, more precisely, two copies of this theory, by folding the $SU(3)_{0}$ toric diagram. We emphasize, once again, that this folding is done without gauging in the sense of \cite{Acharya:2021jsp}.

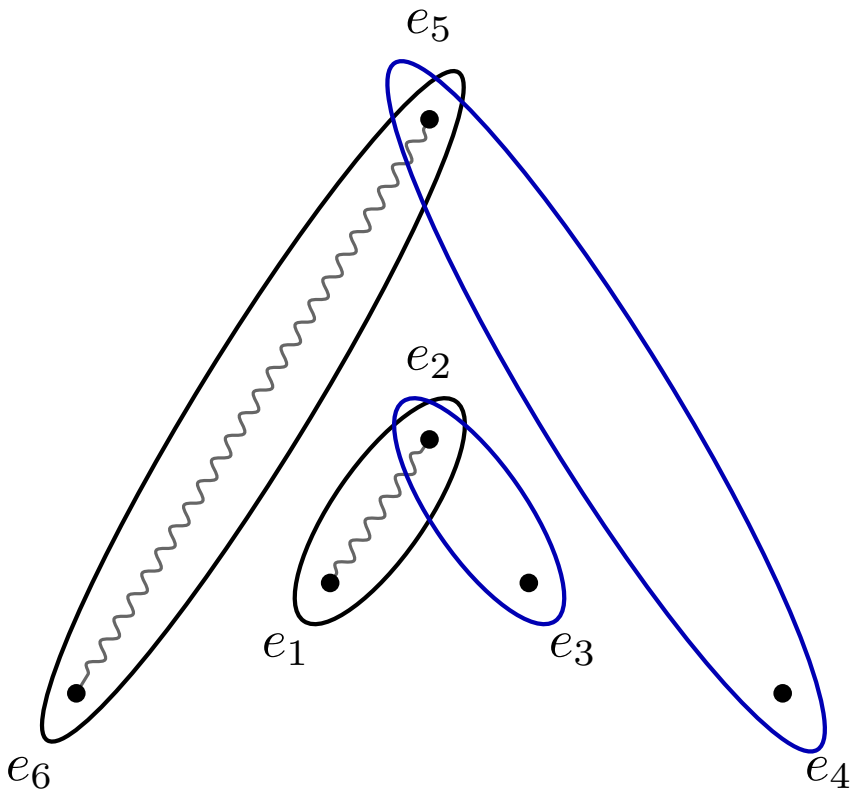
\begin{figure}[t]
  \centering
  \begin{tikzpicture}[scale=.73]
    \coordinate (P1) at (-0.9, 1.0);
    \coordinate (P2) at ( 0.0, 2.3);
    \coordinate (P3) at ( 0.9, 1.0);
    \coordinate (P4) at ( 3.2, 0.0);
    \coordinate (P5) at ( 0.0, 5.2);
    \coordinate (P6) at (-3.2, 0.0);

    \draw[branchcut] (P1) -- (P2);
    \draw[branchcut] (P5) -- (P6);

    \pairloop[acycle]{P1}{P2}{0.42}
    \pairloop[acycle]{P6}{P5}{0.50}
    \pairloop[bcycle]{P2}{P3}{0.42}
    \pairloop[bcycle]{P5}{P4}{0.60}

    \foreach \i in {1,...,6}
      \node[puncture] at (P\i) {};

    \node[plabel] at (-1.30, 0.40) {$e_{1}$};
    \node[plabel] at ( 0.00, 3.00) {$e_{2}$};
    \node[plabel] at ( 1.30, 0.40) {$e_{3}$};
    \node[plabel] at ( 3.62,-0.72) {$e_{4}$};
    \node[plabel] at ( 0.00, 6.05) {$e_{5}$};
    \node[plabel] at (-3.62,-0.72) {$e_{6}$};
  \end{tikzpicture}
  \caption{The cycle folding proposed in \eqref{eq:cycle-folding} yields two copies of the branch points, cuts and cycles of the $E_{0}$ theory. For the $SU(3)_{0}$ theory, the $A_{2}$ cycle would encirculate the branch points $e_{3}$ and $e_{4}$. However, due to the our quotient this cycle vanishes, or removed from the spectrum.}
  \label{fig:Cycles-2xE0-from-SU(3)-0}
\end{figure}

The elliptic loci is given by a special point in the K\"ahler moduli space as presented in \eqref{eq:t1=t2-elliptic-loci}. It is at this point we perform the toric folding. To do that, we start by a folding operation on the $A$ and $B$ cycles. In particular, the two copies of the $E_{0}$ theory emerges by the following identification on the branch points
\begin{equation}\label{eq:action-folding-on-e16}
    e_{1} \sim e_{6}\,,\qquad e_{2}\sim e_{5}\,,\qquad e_{3}\sim e_{4}\,.
\end{equation}
This implies that a folding action on the cycles as:
\begin{equation}\label{eq:cycle-folding}
  A:= A_{1}\sim-A_{3}\,,\qquad A_{2}\sim-A_{2}\,, \qquad B:=B_{12}\sim B_{23}\,.
\end{equation}
The identification $A_{1}\sim -A_{3}$ should include a minus sign to account for the orientation change for the $A_{3}$ cycle. This implies that the $A_{2}$ and $B_{13}$ cycles are removed from the spectrum, i.e., as homological cycles. The resulting configuration is given in Figure \ref{fig:Cycles-2xE0-from-SU(3)-0}. The reader may recognize that the figure correspond to two copies of the branch points and cuts and cycles of the $E_{0}$ theory.

\paragraph{Folding the toric diagram.}

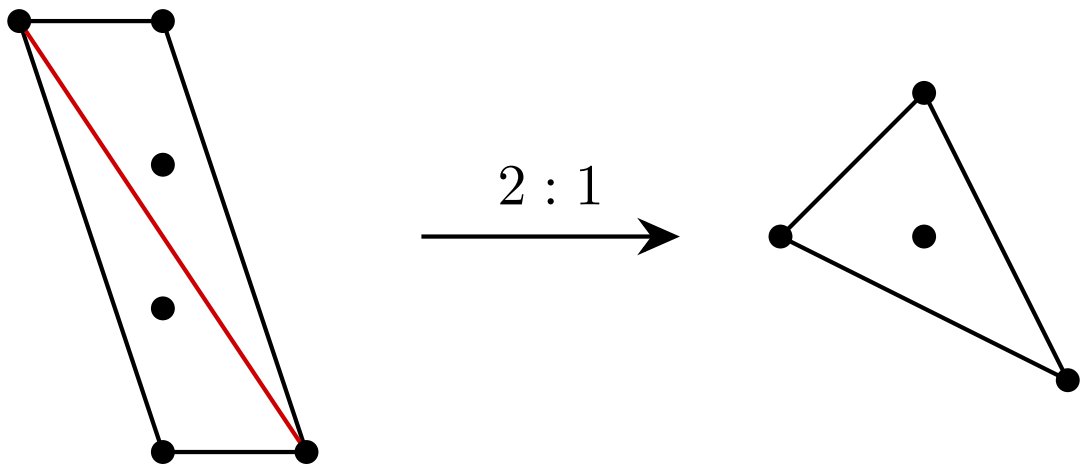
\begin{figure}[t]
  \centering
  \begin{tikzpicture}[scale=0.95,
      tdot/.style  = {circle, fill=black, inner sep=0pt, minimum size=4.5pt},
      tedge/.style = {thick, black},
      tdiag/.style = {thick, red!80!black},
      tarrow/.style= {-{Stealth[length=8pt,width=7pt]}, thick}]

    \foreach \j in {0,...,3} \coordinate (C\j) at (0,\j);
    \coordinate (TL) at (-1,3);
    \coordinate (BR) at ( 1,0);

    \draw[tedge] (TL) -- (C3) -- (BR) -- (C0) -- cycle;
    \draw[tdiag] (TL) -- (BR);

    \foreach \p in {C0,C1,C2,C3,TL,BR}
      \node[tdot] at (\p) {};

    \draw[tarrow] (1.8,1.5) -- node[above=2pt] {$2:1$} (3.6,1.5);

    \begin{scope}[shift={(5.3,1.5)}]
      \coordinate (V1) at (-1, 0);
      \coordinate (V2) at ( 0, 1);
      \coordinate (V3) at ( 1,-1);
      \coordinate (O)  at ( 0, 0);

      \draw[tedge] (V1) -- (V2) -- (V3) -- cycle;

      \foreach \p in {V1,V2,V3,O}
        \node[tdot] at (\p) {};
    \end{scope}
  \end{tikzpicture}
  \caption{The toric diagram of the rank-one $E_{0}$ theory, corresponding to local $\P^{2}$, is obtained by folding the toric diagram of the $SU(3)_{0}$ theory along the red line. This toric diagram is equivalent to that in Figure \ref{Fig:su3-0-and-brane-web} and they are related by an $SL(2,\Z)$ transformation.}
  \label{fig:folding-toric-SU3-0}
\end{figure}

We now argue that the effect of the cycle folding in \eqref{eq:cycle-folding} leads to a corresponding folding of the $SU(3)_{0}$ toric diagram, as shown in Figure \ref{fig:folding-toric-SU3-0}. We propose that folding over the $A_{2}$-cycle corresponds to removing the associated $D5$-brane from the brane configuration. This, in turn, amounts to lifting the branch cut between $e_{3}$ and $e_{4}$. In the toric diagram, this corresponds to lifting the internal line connecting the two interior points, as shown in the left panel of Figure \ref{Fig:su3-0-and-brane-web}. This allows us to connect the two outer toric points along the edges by an external line, shown in red in Figure \ref{fig:folding-toric-SU3-0}. After an $SL(2,\mathbb{Z})$ transformation of the toric points, we arrive at two copies of the local $\mathbb{P}^{2}$ toric diagram associated with the $E_{0}$ theory.

\subsubsection{The \texorpdfstring{$U$}{U}-plane through outer automorphism}\label{sec:SU3-automorphism}

Here, we provide an automorphism perspective in obtaining the $U$-plane, which will be used in the subsequent discussion.

First of all, we point out that we can think of the operators $\{X_{i}\}$, given in \eqref{eq:operator-Xi}, as an eigenvalue of the loop operator
\begin{equation}\label{eq:The-Omega-operator-loop}
    \Omega\,=\,\mathcal{P}\exp\left(\oint_{\mathbb{S}^{1}_{R}}(\phi+i A_{5})\dd x_{5}\right).
\end{equation}
The trace of this operator is a possible Wilson line of the theory. This operator is charged under the center $\Z_{3}$ symmetry, i.e., the electric 1-form $\Z_{3}^{[1,e]}$ symmetry. This implies that $X_{i}$ are charged under $\Z_{3}^{[1,e]}$ and transform as
\begin{equation}
 \Z_{3}^{[1,e]} \ : \   X_{j}\ \mapsto\  \omega X_{j}\,,
\end{equation}
with $\omega^{3}=1$. In the limit $R\to 0$, this symmetry becomes a finite $0$-form symmetry $\Z_{3}^{[0,e]}$ in 4d. Invariance of the 5d curve in \eqref{eq:SU(3)0-curve-from-toric-mirror} requires that $(x,y)$ transform as
\begin{equation}
    \Z_{3}^{[1,e]} \ : \ (x,y)\ \mapsto \ (\omega x,y)\,.
\end{equation}
This is similar to the transformation discussed, e.g., in section 2 of \cite{Nekrasov:1996cz}. 

Furthermore, we introduce an outer automorphism that acts on the operators $X_{j}$ by inversion, i.e., 
\begin{equation}\label{eq:Z2-out-action-onXi-paramters}
 \Z_{2}^{\mathrm{out}}\ : \   X_{j} \mapsto X^{-1}_{k}\,.
\end{equation}
Here, the labels $j$ and $k$ may be either identical or distinct, depending on the details of the theory. Since the $X_{j}$ parameters are localized in the $x$-plane, then the $\Z_{2}^{\mathrm{out}}$ action on the $x$ coordinate should also be given as $x\to x^{-1}$. To be a proper outer automorphism, the hyper-elliptic curve should be invariant under its transformation; therefore, the outer automorphism action on the hyper-elliptic coordinates $(x,y)$ is given by
\begin{equation}
  \Z_{2}^{\mathrm{out}}\ : \ (x,y)\,\mapsto\, (x^{-1},x^{-3}y)\,.
\end{equation}
Let $\mathrm{Z}$ be the generator of $\Z_{3}^{[1,e]}$ and $\sigma$ be that of $\Z_{2}^{\mathrm{out}}$, then one can verify that they generate a $D_{3}$ dihedral group, i.e., 
\begin{equation}
    \mathrm{Z}^{3}=\sigma^{2}=1\,,\qquad  \sigma \cdot \mathrm{Z}\cdot \sigma=\mathrm{Z}^{-1}\,.
\end{equation}
This a sort of automorphisms studied, e.g., in \cite{Bujalance1993,shaska2003,gutierrez2006}. On top of these automorphisms, we have to consider the involution $\imath$ which acts on the $(x,y)$ coordinates as
\begin{equation}
    \imath \,:\, (x,y)\,\mapsto\,(x,-y)\,.
\end{equation}
Taking $\imath$ into consideration implies that we have two $\Z_{2}^{\mathrm{out}}$ generators, rather than one, which are denoted as $\sigma_{\pm}$ and act on $(x,y)$ as
\begin{equation}\label{eq:sigma-pm-action-on-x-y}
  \sigma_{\pm}\ : \ (x,y)\,\mapsto\, (x^{-1},\pm x^{-3}y)\,.
\end{equation}
One can check that $\{1, \imath, \sigma_{+}, \sigma_{-}\}$ form a Klein four-group.

The action on the Coulomb branch moduli can be inferred using \eqref{eq:5d-CB-moduli-in-Xi} and \eqref{eq:Z2-out-action-onXi-paramters}, which is given as
\begin{equation}
    \mathrm{Z}\,:\,(U_{1},U_{2})\,\mapsto\, (\omega\,U_{1},\omega^{2}\,U_{2})\,,\qquad  \sigma_{\pm}\,:\,(U_{1},U_{2})\,\mapsto\, (U_{2}, U_{1})\,.
\end{equation}
At this point, we observe that the $U$-plane is given by the fixed point set of the $\sigma$ operation, i.e., only under the $\Z_{2}^{\mathrm{out}}$ action. At this fixed point set, the $\{X_{j}\}_{j=1,2,3}$ parameters can be organized as
\begin{equation}\label{eq:Xi-paramters-at-U-plane-SU3}
    \{\,X_{1}\,,\,X_{2}\,,\,X_{3}\,\} \ \to  \ \,\{\,X\,,\, X^{-1}\,,\,1\,\}\,.
\end{equation}
It follows that the CB parameter, i.e., the $U$-plane, is given by
\begin{equation}
    U\,=\, X\,+\,X^{-1}\,+\,1\,,
\end{equation}
which is indeed invariant under $\Z_{2}^{\mathrm{out}}$.

One can prove that, visually through the 5-brane web, that the action of the $\Z_{2}^{\mathrm{out}}$ automorphism on the branch points $\{e_{1},\cdots,e_{6}\}$ and the $A$ and $B$ cycles is indeed given by \eqref{eq:action-folding-on-e16} and \eqref{eq:cycle-folding}, respectively. We will discuss the action on the cycles and BPS quiver in more details below.

\paragraph{Revisiting the SW curve at the $U$-plane.}

First, we start with the polynomial $P_{3}(x)$ associated with the $SU(3)_{0}$ theory and write it subject to the condition in \eqref{eq:Xi-paramters-at-U-plane-SU3}
\begin{equation}
   \begin{split}
        \restr{P_{3}(x)}{U-\text{plane}}&= \prod_{j}(x-X_{j})= (x-1)(x-X)(x-X^{-1})
        \\
        &= x(x-1)(x-(U-1)+x^{-1}).
   \end{split}
\end{equation}
Let us introduce the following symmetric coordinates
\begin{equation}\label{eq:mathrm-x-coordinate}
    \mathrm{x}=x+x^{-1}\,,
\end{equation}
i.e., it transforms under $\sigma_{\pm}$ as $\mathrm{x}\to \mathrm{x}$. The square of the polynomial $x^{-3/2}P_{3}(x)$ can be written in terms of the $\mathrm{x}$ variable as
\begin{equation}\label{eq:Q3-s-of-SU30-at-U-plane}
    x^{-3}\restr{P_{3}^{2}(x)}{U-\text{plane}}:= Q^{2}_{3}(\mathrm{x})= (\mathrm{x}-2)(\mathrm{x}-(U-1))^{2} \,.
\end{equation}
Perform a shift $\mathrm{x}\to \mathrm{x}+2$ and define with $\mathrm{u}:= U-3$, the $Q^{2}_{3}(\mathrm{x})$ can be expressed as
\begin{equation}
  Q^{2}_{3}(\mathrm{x})= \mathrm{x}(\mathrm{x}-\mathrm{u})^{2} .   
\end{equation}
One may naively define a coordinate $\mathrm{y}$ as $\mathrm{y}=yx^{-3/2}$; however, this choice is not a rational function over the curve $\Sigma_{SU(3)_{0}}$. A better candidate is given as
\begin{equation}
    \mathrm{y}_{\pm}=\frac{y}{x^{2}}(x\pm 1)\,,
\end{equation}
and the elliptic curves are then given by
\begin{equation}\label{eq:the-5d-E+-curve}
(E_{+})\ : \   \mathrm{y}_{+}^{2}= \frac{(x+1)^{2}}{x}\left(Q^{2}_{3}(\mathrm{x})-4q\right)=(\mathrm{x}+4)( \mathrm{x}(\mathrm{x}-\mathrm{u})^{2} -4q)\,,
\end{equation}
and 
\begin{equation}\label{eq:the-5d-E--curve-E0}
 (E_{-})\ : \     \mathrm{y}_{-}^{2}= \frac{(x-1)^{2}}{x}\left(Q^{2}_{3}(\mathrm{x})-4q\right)= \mathrm{x}^{2}(\mathrm{x}-\mathrm{u})^{2} -4q\mathrm{x}\,.
\end{equation}

We note that the $E_{-}$ curve gives the $E_{0}$ theory as expected. The singularity structure of this theory is shown in the right-hand side of Figure \ref{fig:SU3u0uplane}, with singular fibers of type $[3I_{1};I_{9}]$. The three $I_{1}$ singularities are originated from the $Q_{3}^{2}(\mathrm{x})-4q$ part of the curve. The curve $E_{+}$ admit $3\times I_{1}$ singularities in the bulk due to the common factor with $E_{-}$ and another $2\times I_{2}$ singularities. The singularity at infinity is given by $I_{5}$, which can be deduce from the fact that the total order of singularities of such rational elliptic surface should sum up to $12$, see, theorem 6.10 of \cite{Shutt2010} and Table \ref{tab:kodaira}. In the 4d limit, as given in \eqref{eq:4d-limit-xyuq}, one recovers the singularity structure of the 4d curve $\mathcal{E}_{1}$ in \eqref{eq:curve-E1-4d}. We can interpret this as sending the $2\times I_{2}$ singularities to infinity and collide with the $I_{5}$ to have $I_{3}^{\ast}$ singularity. The agreement with the 4d decomposition of the previous subsection, shows that the outer automorphism approach is valid and consistent. 

Before concluding this paragraph it is worth mentioning that decomposition of hyperelliptic curves, and its relation to isogeny, is under investigation in mathematical literature such as \cite{KaniRosen1989,shaska2003,shaska2012,Reyes_Carocca_2019,ohashi2023,katsura2023,bugday2024}.

\paragraph{Folding, cycles, and BPS quivers.}

Given the folding on the $A$ and $B$ cycles \eqref{eq:cycle-folding}, a natural question is whether this action reproduces the $E_{0}$ BPS quiver from that of the $SU(3)_{0}$ theory. To answer this question, we first recall the BPS spectrum of the $SU(3)_{0}$. From the hyper-elliptic curve we learn that there are $6$ branch points in the $x$-plane along with $3$ branch cuts as shown in Figure \ref{Fig:su3-0-and-brane-web}. The theory come with $A$ and $B$ cycles that can be defined directly on the 5-brane web, as done in the same figure, in the following way:
\begin{itemize}
    \item For each $D5$-brane, we associate two branch points with an $A$-cycle encircling them. These branch points encode the quantum corrections, i.e., their separation is proportional to the quantum parameter $q$. Shrinking all the $A$-cycles does not affect the brane web and, from the field-theory perspective, corresponds to taking the classical limit. 

    \item For each face in the brane web, we associate a $B_{ij}$ cycle that encircles two branch points originating from two adjacent, or different, $D5$-branes. The periods associated with these cycles are proportional to the tension of the magnetic string in the 5d theory, or 5d on $\mathbb{S}^{1}$. The string is realized as $D3$-brane filling the face. Shrinking these cycles implies that BPS magnetic or dyonic states become singular at the corresponding locus of the quantum Coulomb branch. In the semiclassical limit, where the $A$-cycles shrink to zero size, the $B$-periods diverge logarithmically \cite{Iqbal:2002ep,Nakajima2005ams}. This indicates that the associated states become infinitely massive and decouple from the classical theory. Shrinking these cycles simultaneously with all $A$-cycles to zero size corresponds to the limit in which the $W$-bosons become massless \cite{Iqbal:2002ep,Nakajima2005ams}.
\end{itemize}
Equivalently, the $A$ and $B$ cycles can be associated with the toric diagram directly as explained in the caption of Figure \ref{Fig:su3-0-and-brane-web}.

For generic ladder hyperconifold, i.e., cone over $Y^{(N,0)}$, we have $A_{j}$-cycles and $B_{jk}$-cycles subject to the constraints 
\begin{equation}\label{eq:constraint-on-A-B-cycles-SU(3)0}
    \sum_{j}A_{j}=0,\qquad  \sum_{j\neq k}B_{jk}=0\,, \quad \text{and}\quad B_{jk}=-B_{kj}\,.
\end{equation}
The intersection of these cycles is given by the canonical intersection, i.e.,
\begin{equation}\label{eq:A-B-cycles-intersections}
    A_{i}\cap A_{j}=0\,,\quad B_{ij}\cap B_{kl} = 0\,,\quad A_{i} \cap B_{jk} = \delta_{ij} - \delta_{ik}\,.
\end{equation}
The relation of the $A$ and $B$ cycles correspond to weights, roots, and coroots lattices associated with the $SU(N)$ gauge Lie group is given as the following:
\begin{equation}\label{eq:cycles-weight-root-identification}
    \begin{aligned}
        & \text{Fundamental weight}\quad \omega_{j} \quad &&\longleftrightarrow &&& \text{Cycles} &&&&A_{1} + \cdots A_{j}\,,
        \\
        & \text{Roots}\quad \alpha_{ij} \quad &&\longleftrightarrow &&& \text{Cycles} &&&&A_{i} - A_{j}\,,
        \\
        & \text{Co-roots}\quad \alpha_{ij}^{\vee} \quad &&\longleftrightarrow &&& \text{Cycles} &&&&B_{ik} + \cdots + B_{lj}\,.
    \end{aligned}
\end{equation}
This identification enable us to write the magnetic $\{m_{j}=\alpha^{\vee}_{j,j+1}\}$ and the electric $\{e_{j}=\omega_{j}\}$ charges of a BPS state in terms of the $B$ and $A$ cycles, respectively. In particular, for $SU(N)$ gauge theories, this identification is given as:
\begin{equation}
 (m_{1} , m_{2}, \cdots  ; e_{1} , e_{2} ,\cdots ) =  (B_{12} , B_{23} ,\cdots ; A_{1} , A_{1} + A_{2} ,\cdots )\,.
\end{equation}

\begin{figure}[H]
  \centering
  \begin{tikzpicture}[scale=0.73,
      qnode/.style  = {circle, draw, thick, minimum size=1.15cm, inner sep=0pt,
                       font=\large},
      qarrow/.style = {thick, postaction={decorate},
                       decoration={markings,
                         mark=at position 0.55 with
                           {\arrow{Stealth[length=7pt,width=5pt]}}}},
      qarrowat/.style = {thick, postaction={decorate},
                         decoration={markings,
                           mark=at position #1 with
                             {\arrow{Stealth[length=7pt,width=5pt]}}}}]
 
    \foreach \i/\ang in {1/60, 2/120, 3/180, 4/240, 5/300, 6/0}
       {\node[qnode] (q\i) at (\ang:3.3) {$q_{\i}$};}
 
    \draw[qarrow] (q2) -- (q3);
    \draw[qarrow] (q6) -- (q1);
    \draw[qarrowat=0.63] (q6) -- (q3);
    \draw[qarrow] (q4) -- (q5);
    \draw[qarrowat=0.70] (q4) -- (q1);
    \draw[qarrowat=0.70] (q2) -- (q5);
 
    \foreach \s/\t in {1/2, 3/4, 5/6} {
      \draw[qarrow] (q\s) to[bend left=7]  (q\t);
      \draw[qarrow] (q\s) to[bend right=7] (q\t);}
  \end{tikzpicture}
  \caption{BPS quiver for the $SU(3)_{0}$ theory \cite{Closset:2019juk}.}
  \label{fig:bps-quiver-hexagon}
\end{figure}
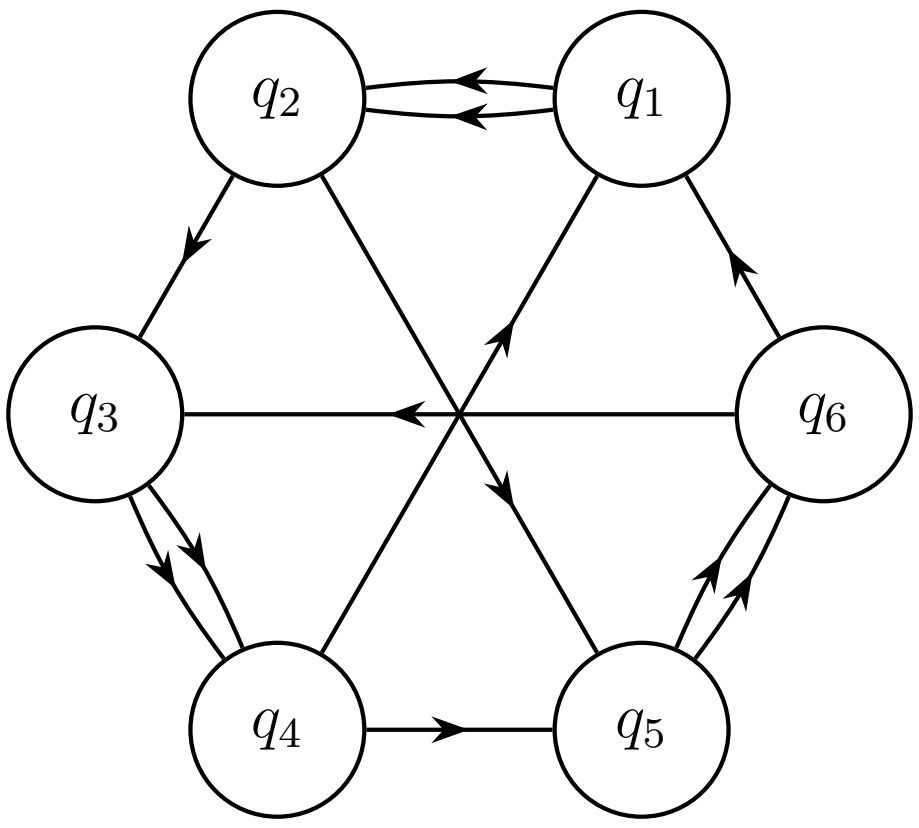

For the $SU(3)_{0}$ theory, the BPS magnetic and electric charges are given as
\begin{equation}\label{eq:BPS-states-charges-SU30}
    \begin{aligned}
        &q_{1} = (-1,0;2,-1)\,, &&q_{2} =  (1,0;0,0)\,,   &&&q_{3} = (0,-1;-1,2)\,,
        \\
        &q_{4} =  (0,1;0,0)\,, &&q_{5} = (1,1;-1,-1)\,,   &&&q_{6} =  (-1,-1;0,0)\,.
    \end{aligned}
\end{equation}
According to the identification in \eqref{eq:cycles-weight-root-identification}, the $A$ and $B$ cycles representation of these BPS states can be expressed as
\begin{equation}
    \begin{aligned}
        &q_{1} = A_{1} - A_{2} - B_{12}\,, &&q_{2} =  B_{12}\,,   &&&q_{3} = A_{2} - A_{3} - B_{23}\,,
        \\
        &q_{4} =  B_{23}\,, &&q_{5} = A_{3} - A_{1} + B_{12} +  B_{23}\,,   &&&q_{6} =  - B_{12} - B_{23} .
    \end{aligned}
\end{equation}
Their BPS quiver can be constructed from the intersections of the cycles in \eqref{eq:A-B-cycles-intersections}, and is shown in Figure \ref{fig:bps-quiver-hexagon}. It agrees with the BPS quiver presented, e.g., in \cite{Closset:2019juk}.

The outer automorphism representation on the $A$ and $B$ cycles is given by \eqref{eq:cycle-folding}. The BPS states of the $E_{0}$ theory can be obtained from projection of that of the $SU(3)_{0}$ theory, and the projection needs to be invariant under $(\imath\sigma)_{\ast}$. Therefore, we propose that the quotient by this action is given by the projection, say as,
\begin{equation}
\begin{split}
     (B_{12}-B_{23}, B_{23}-B_{12}; -A_{2}, A_{2}) \  \to \  &(B_{12} - B_{23} ; - A_{2})
     \\
     = &(m_{1} - m_{2} ; e_{1} - e_{2})\,.  
\end{split}
\end{equation}
Applying this to the BPS states in \eqref{eq:BPS-states-charges-SU30} along with BPS fusion: $\widetilde{q}_{1}=q_{1}+q_{6}$, $\widetilde{q}_{2}=q_{2}+q_{3}$, and $\widetilde{q}_{3}=q_{4}+q_{5}$, we recover the expected 5d $E_{0}$ BPS states and quiver associated with the $E_{-}$ curve in \eqref{eq:the-5d-E--curve-E0}.

Before concluding the discussion of the BPS quiver, we note that we have been unable to identify the BPS states of the $E_{-}$ curve using a procedure analogous to the one described above. This is likely due to the fact that the $E_{-}$ curve admits two $I_{2}$ singularities that are not captured by a naive projection of the $SU(3)_{0}$ BPS states.

\section{Global variants of \texorpdfstring{$A_{3}$}{A3} theories}\label{sec:su4}

\begin{figure}[H]
  \centering
  \begin{tikzpicture}[
      gnode/.style  = {inner sep=3pt},
      garrow/.style = {{Stealth[length=6pt]}-{Stealth[length=6pt]}, thick},
      glabel/.style = {font=\small}]

    \node[gnode] (A)  at (0,0)       {$SU(4)$};
    \node[gnode] (B)  at (3.2,0)     {$\mathfrak{su}(4)$};
    \node[gnode] (C1)  at (3.2,1.5)     {$(SU(4)/\mathbb{Z}_2)_0$};
    \node[gnode] (C2)  at (3.2,-1.5)     {$(SU(4)/\mathbb{Z}_2)_1$};
    \node[gnode] (P0) at (6.4,0)     {$PSU(4)_0$};
    \node[gnode] (P1) at (9.2, 1.3)  {$PSU(4)_1$};
    \node[gnode] (P2) at (9.2,-1.3)  {$PSU(4)_3$};
    \node[gnode] (P3) at (12,0)  {$PSU(4)_2$};

    \draw[garrow] (A) -- node[glabel, above=-1pt] {$/\mathbb{Z}_4^{[1,m]}$} (B);
    \draw[garrow] (B) -- node[glabel, below=-2pt] {$/\mathbb{Z}_4^{[1,e]}$} (P0);
    \draw[garrow] (B) -- node[glabel, right=0pt] {$/\mathbb{Z}_2 \oplus \mathbb{Z}_2$} (C1);
    \draw[garrow] (B) -- node[glabel, left=0pt] {$/\mathbb{Z}_4$} (C2);

    \draw[garrow] (P0) -- node[glabel, above left=0pt]  {$T$} (P1);
    \draw[garrow] (P0) -- node[glabel, below left=0pt]  {$T$} (P2);
    \draw[garrow] (P1) -- node[glabel, above right=0pt]       {$T$} (P3);
    \draw[garrow] (P2) -- node[glabel, below right=0pt]       {$T$} (P3);
  \end{tikzpicture}
  \caption{Global variants of the global variants of $\mathfrak{su}(4)$ and the operations relating them.}
  \label{fig:global-variants-su4}
\end{figure}
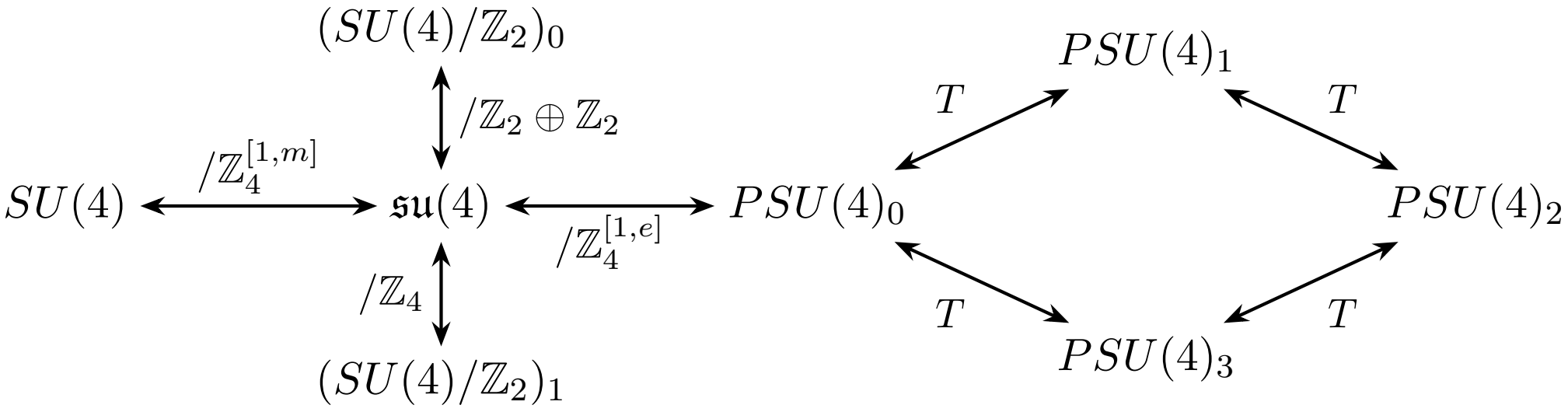

\paragraph{}
In this Section, we test our framework to describe the global variants and defect data of higher rank theories using elliptic loci on the pure $\mathfrak{su}(4)$ theory. The defect group of pure $\mathfrak{su}(4)$ is:
\begin{align}
   \mathbb{D}= \frac{\Lambda_{\rm w.}^{\mathfrak{su}(4)}\times \Lambda_{\rm co-w.}^{\mathfrak{su}(4)}}{\Lambda_{\rm r.}^{\mathfrak{su}(4)}\times \Lambda_{\rm co-r.}^{\mathfrak{su}(4)}} = \mathbb{Z}_4^{[1,e]} \oplus \mathbb{Z}_4^{[1,m]}\,,
\end{align}
which admits $7$ Lagrangian subgroups: $\mathbb{Z}_4^{[1,e]}$ the group of electric $1$-form symmetries associated with $SU(4)$, $\mathbb{Z}_4^{[1,m]}$ the group of magnetic $1$-form symmetries of the $PSU(4)_0$, $\mathbb{Z}_2 \oplus \mathbb{Z}_2$ the dyonic $1$-form symmetry of $(SU(4)/\mathbb{Z}_2)_0$ and four distinct dyonic $\mathbb{Z}_4$ group of $1$-form symmetries associated with $(SU(4)/\mathbb{Z}_2)_1$ and $PSU(4)_{1,2,3}$. Our goal is therefore to identify an elliptic curve whose chain of isogenies allows us to relate the different variants and $1$-form symmetry group is given by the torsion part of the Mordell-Weil group of such elliptic curve. The global variants of pure $\mathfrak{su}(4)$ and their relations are represented Figure~\ref{fig:global-variants-su4}.

\subsection{Pure \texorpdfstring{$\mathfrak{su}(4)$}{su(4)} Seiberg-Witten theory}\label{subsec:4dsu4}

\subsubsection{The genus \texorpdfstring{$3$}{3} curve of pure \texorpdfstring{$SU(4)$}{SU(4)}}

\begin{figure}
    \centering
    \begin{tikzpicture}[scale=1.1]
        \node at (1,2) {\large $\times$};
        \node at (1.1,2.35) {$e_4^-$};
        \node at (-1,2.35) {$e_1^+$};
        \node at (1.1,-2.3) {$e_3^+$};
        \node at (-1,-2.3) {$e_2^-$};
        \node at (-2.3,1.1) {$e_1^-$};
        \node at (-2.3,-1.1) {$e_2^+$};
        \node at (2.3,1.1) {$e_4^+$};
        \node at (2.3,-1.1) {$e_3^-$};
        \node at (-1,2) {\large $\times$};
        \node at (1,-2) {\large $\times$};
        \node at (-1,-2) {\large $\times$};
        \node at (-2,1) {\large $\times$};
        \node at (-2,-1) {\large $\times$};
        \node at (2,1) {\large $\times$};
        \node at (2,-1) {\large $\times$};
        \draw[ultra thick,decorate, decoration=zigzag] (1,2) -- (2,1);
        \draw[ultra thick,decorate, decoration=zigzag] (1,-2) -- (2,-1);
        \draw[ultra thick,decorate, decoration=zigzag] (-1,2) -- (-2,1);
        \draw[ultra thick,decorate, decoration=zigzag] (-1,-2) -- (-2,-1);
        \draw[ultra thick,dashed,red] (-1,2) -- (1,-2);
        \draw[ultra thick,dashed,red] (-2,1) -- (2,-1);
        \draw[ultra thick,dashed,red] (-1,-2) -- (1,2);
        \draw[ultra thick,dashed,red] (-2,-1) -- (2,1);
        \draw[ultra thick,dashed,blue] (-1,2) -- (-2,-1) -- (1,-2) -- (2,1) -- (-1,2);
        \draw[ultra thick,dashed,green] (-2,1) -- (-1,-2) -- (2,-1) -- (1,2) -- (-2,1);
        \node at (4,0.4) {$\xrightarrow{\,\begin{matrix} e_1^\pm \leftrightarrow e_3^\pm\\ e_2^\pm \leftrightarrow e_4^\pm\end{matrix}\,}$};
        \begin{scope}[shift={(7,0)}]
            \draw[ultra thick,decorate, decoration=zigzag] (-1,1) -- (1,1);
            \draw[ultra thick,decorate, decoration=zigzag] (-1,-1) -- (1,-1);
            \node at (-1,1) {\large $\times$};
            \node at (1,-1) {\large $\times$};
            \node at (-1,-1) {\large $\times$};
            \node at (1,1) {\large $\times$};
            \node at (-1,1.3) {$e_1^-$};
            \node at (1,-1.25) {$e_2^-$};
            \node at (-1,-1.25) {$e_2^+$};
            \node at (1,1.3) {$e_1^+$};
            \draw[ultra thick,dashed,blue] (-1,-1) -- (1,1);
            \node[blue] at (0.5,0.3) {\small $2$};
            \node[green] at (-0.5,0.3) {\small $2$};
            \draw[ultra thick,dashed,green] (-1,1) -- (1,-1);
        \end{scope}
    \end{tikzpicture}
    \caption{On the l.h.s., the $x$-plane of the Seiberg-Witten curve of $SU(4)$ with the $12$ vanishing cycles associated the $12$ BPS states becoming massless at specific loci of the Coulomb branch. On the r.h.s, the $x$-plane of $\mathcal{E}$ the elliptic curve obtained at the elliptic locus $v=0$.}
    \label{fig:xplaneSU4}
\end{figure}
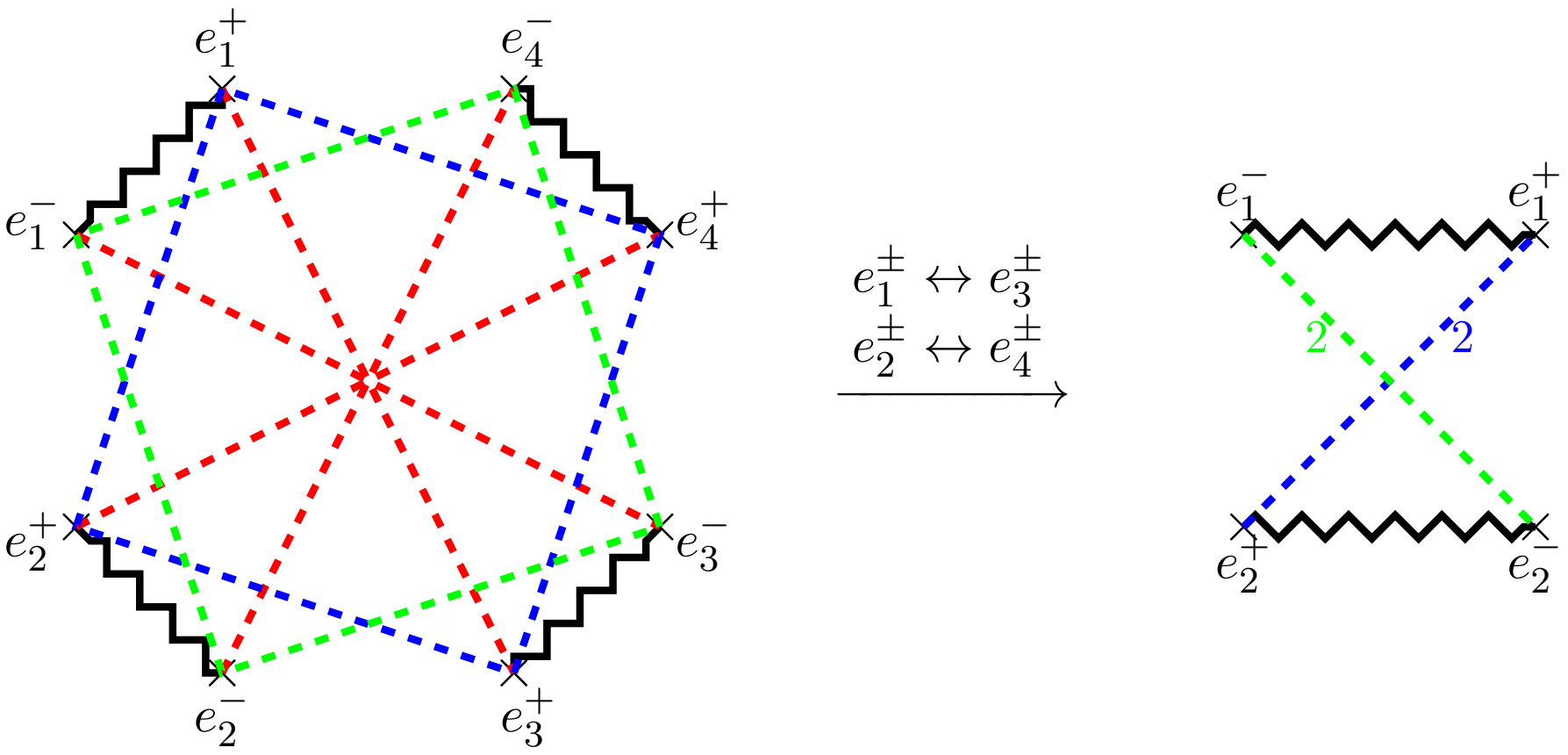

\paragraph{}
The genus $3$ curve of $SU(4)$ theory can be described by the following hyper-elliptic model~\cite{Klemm:1994qs,Argyres:1994xh}:
\begin{align}\label{eq:SWCSU4}
    (\Sigma_{SU(4)}) \ :\ y^2 = (x^4-ux^2-vx-w)^2 -\Lambda^8\,,
\end{align}
with a complex three-dimensional Coulomb branch parametrized by the triplet $(u,v,w)$. The quantum discriminant is given by:
\begin{align}
    \Delta_{SU(4)}= (27v^4 - 4uv^2(u^2+36(w\pm\Lambda^4))+16(w\pm\Lambda^4)(u^2+4(w\pm\Lambda^4))^2)\,,
\end{align}
leading to $12$ distinct massless BPS states~\cite{Alim:2011kw}. In order to make this counting, it is instructive to draw the $x$-plane with branch points $e_{1,2,3,4}^\pm$ given by the roots of the octic polynomial on the r.h.s. of~\eqref{eq:SWCSU4}, the vanishing cycles are then all cycles encircling pairs in $\{e_{1,2,3,4}^+\}$ and pairs in $\{e_{1,2,3,4}^-\}$. The $x$-plane of~\eqref{eq:SWCSU4} is depicted on the l.h.s. of Figure~\ref{fig:xplaneSU4} together with a basis of vanishing cycles for the singularities.
Similarly to the $SU(3)$ case, we can distinguish some specific loci where several BPS states are simultaneously massless. It was pointed out in~\cite{DHoker:2020qlp} that when $x^4-ux^2-vx-w$ coincides with a Chebyshev polynomial, then arises a multi-monopole point at which we observe mutually local (vanishing pairwise Dirac pairings) massless BPS states. An example of such phenomenon is two planes $u\neq0$, $v=0$ and $w=\pm \Lambda^4$, where we observe four such points at which three BPS states are massless and mutually local. These loci is the $SU(4)$ analogue of the $v=0$ plane of the $SU(3)$ theory. Other distinguishable points are the Argyres-Douglas points of type $(A_1,A_3)$ appearing on the complex line $u=v=0$ at $w=\pm \Lambda^4$~\cite{Argyres:1995jj}. At each of these points six BPS states become massless but are not all mutually local.

\subsubsection{The elliptic locus of the \texorpdfstring{$SU(4)$}{SU(4)} curve}\label{sec:elliptic-of-su40}

\paragraph{}
In order to reproduce the analysis of $SU(3)$ theories we are interested in finding the analogous elliptic loci. It is useful to consider the plane containing the multi-monopole points.
We start by imposing $v=0$ which leads to the curve:
\begin{align}\label{eq:u0simgasu4}
    (\Sigma_{SU(4)}\big|_{v=0})\ : \ y^2=\left(x^4-ux^2-w\right)^2 -\Lambda^8\,,
\end{align}
which admits a very simple elliptic locus under $(x^2,y)\to (x,y)$ and further $x\to x+u/2$ leading to:
\begin{align}\label{eq:curlyEv0}
    (\mathcal{E}) \ : \ y^2=\left(x^2-(\frac{u^2}{4}+w)\right)^2-\Lambda^8\,,
\end{align}
which closely resembles the pure $SU(2)$ curve. Indeed, the $x$-plane given on the r.h.s. of Figure~\ref{fig:xplaneSU4} which can be obtained by identifying the branch points $(e_1^\pm \leftrightarrow e_3^\pm)$ and $(e_2^\pm \leftrightarrow e_4^\pm)$ corresponds to the $x$-plane of pure $SU(2)$. The key difference being that the Coulomb branch of this curves is complex two dimensional and there exists therefore two regimes at which the a pair of branch points can collide. The $j$-invariant and quantum discriminant are therefore given by:
\begin{align}
    \Delta_{\mathcal{E}}=\Lambda^{16}\left(\left(\frac{u^2}{4}+w\right)^2-\Lambda^8\right)\,, && j_{\mathcal{E}}(u,w,\Lambda) = \frac{64(4(\frac{u^2}{4}+w)^2-3\Lambda^8)^{3}}{\Lambda^{16}((\frac{u^2}{4}+w)^2-\Lambda^8)}\,.
\end{align}
While the Coulomb branch of $SU(2)$ corresponds to the three punctured sphere $\mathbb{P}^1\setminus(\infty,\pm \Lambda^2)$, the Coulomb branch of $\mathcal{E}$ corresponds to the weighted projective space $\mathbb{WP}^2[1,1,2]$ with $5$ critical loci. In order to analyse the singularities, we consider complex $1$-dimensional slices.
If we fix $w=0$, the Coulomb branch reduces to $\mathbb{P}^1$ with $5$ critical points corresponding to $u=2\Lambda^2,2i\Lambda^2,-2\Lambda^2,-2i\Lambda^2$ and $\infty$. The associated Kodaira fibers are all classified and are of respective type $[4I_1;I_8]$. Let's denote $e_{1,2}^-=\pm\sqrt{\frac{u^2}{4}-\Lambda^4},
e_{1,2}^+=\pm\sqrt{\frac{u^2}{4}+\Lambda^4}$. These singularities correspond to massless BPS states of respective charges:
\begin{align}
    \gamma_1=(1,0)\,, && \gamma_2=(1,0)\,, && \gamma_3=(-1,2)\,, && \gamma_4=(-1,2)\,, && \gamma_5=(0,1)\,.
\end{align}
Here the $\gamma_1$ and $\gamma_2$ correspond to $u=\pm 2\Lambda^2$, where $e_{1}^{-}$ and $e_{2}^{-}$ collide. The $\gamma_3$ and $\gamma_4$ correspond to $u=\pm 2i\Lambda^2$, where $e_{1}^{+}$ and $e_{2}^{+}$ collide.
The torsion part of the Mordell-Weil group cannot be determined from the singularity structure but is fixed by the curve itself and is given by
\begin{align}
    {\rm MW}_{\rm tors.}(\mathcal{E}|_{w=0}) = \mathbb{Z}_2\,.
\end{align}
The defect group of the $SU(4)$ theory is $\mathbb{D}_{SU(4)}=\mathbb{Z}_4^{[1,e]}$ and acts on Wilson lines. The slice $w=0$ does not seem to fully capture this group, it is therefore instructive to consider other slices.
For instance, we can consider the slice $w=\Lambda^4$ at which we observe only $4$ critical points corresponding to $u=0, i\sqrt{8}\Lambda^2, -i\sqrt{8}\Lambda^2$ and $\infty$. On this slice the Kodaira singularities are not all classified, we denote their of respective type as $[{\color{red} 2} ,I_1,I_1;I_8]$. Indeed as we go from $w=0$ to $w=\Lambda^4$ the two $I_1$ singularities at $\pm 2\Lambda^2$ fuse into the ${\color{red} 2}$ singularity at $0$ this singularity is not Kodaira classified because the BPS states with charge $\gamma_2$ and $\gamma_3$ are mutually non-local with Dirac pairing $2$. We speculate that the appearance of non-classified singularity could be the sign a of missing degrees of freedom not captured by the current framework.

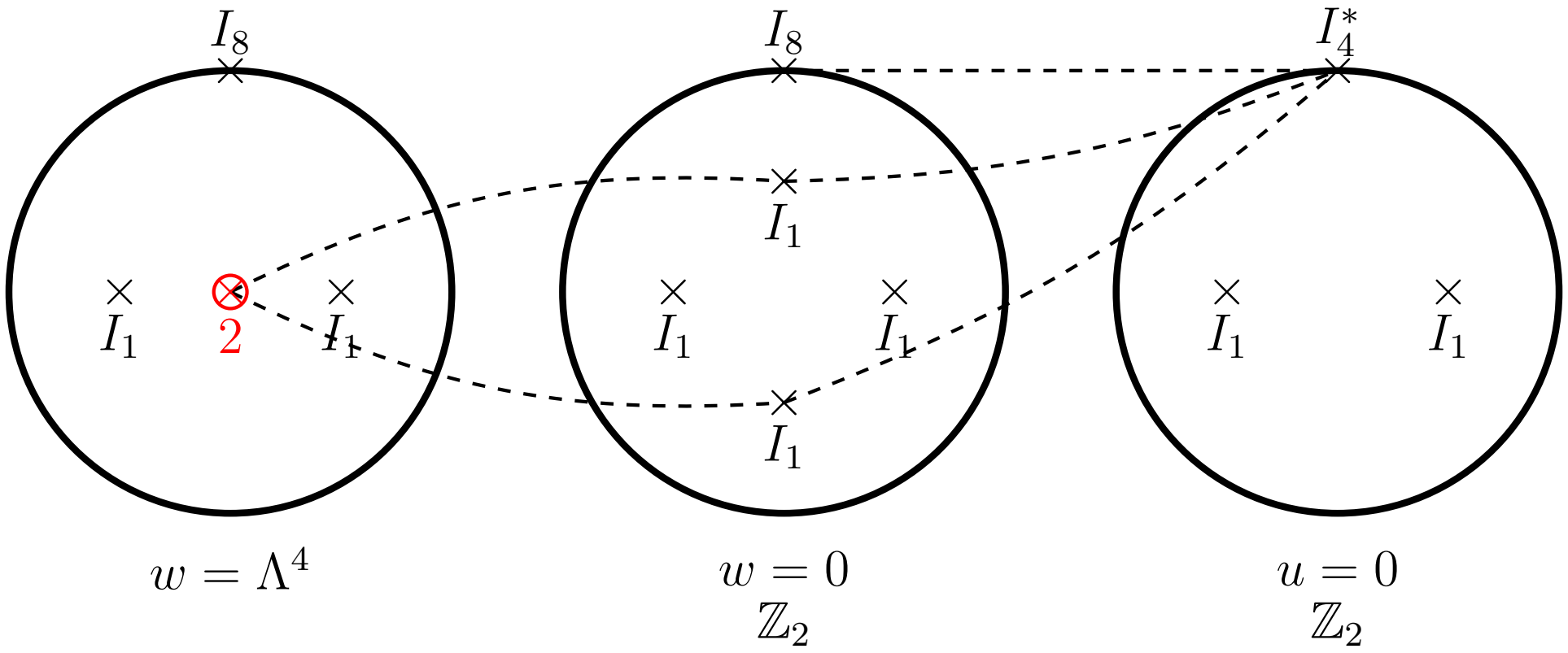
\begin{figure}
    \centering
    \begin{tikzpicture}[scale=.9]
    \begin{scope}[shift={(5,0)}]
        \node at (0,2.35) {\large $I_8$};
        \draw[ultra thick] (0,0) circle (2);
        \node at (0,2) {\large $\times$};
        \node at (-1,0) {\large $\times$};
        \node at (-1,-0.4) {\large $I_1$};
        \node at (1,-0.4) {\large $I_1$};
        \node at (0,-1.4) {\large $I_1$};
        \node at (0,0.6) {\large $I_1$};
        \node at (1,0) {\large $\times$};
        \node at (0,1) {\large $\times$};
        \node at (0,-1) {\large $\times$};
        \node at (0,-2.5) {\large $w=0$};
        \node at (0,-3) {\large $\mathbb{Z}_2$};
    \end{scope}
    \draw[thick,dashed] (0,0) to[bend left=15] (5,1);
    \draw[thick,dashed] (0,0) to[bend right=15] (5,-1);
    \begin{scope}[shift={(0,0)}]
        \node at (0,2.35) {\large $I_8$};
        \draw[ultra thick] (0,0) circle (2);
        \node at (0,2) {\large $\times$};
        \node at (-1,-0.4) {\large $I_1$};
        \node[red,thick] at (0,0) {\large $\times$};
        \draw[red,thick]  (0,0) circle (0.15);
        \node[red] at (0,-0.4) {\large $2$};
        \node at (1,-0.4) {\large $I_1$};
        \node at (1,0) {\large $\times$};
        \node at (-1,0) {\large $\times$};
        \node at (0,-2.5) {\large $w=\Lambda^4$};
    \end{scope}
    \draw[thick,dashed] (5,2) -- (10,2);
    \draw[thick,dashed] (5,1) to[bend right=10] (10,2);
    \draw[thick,dashed] (5,-1) to[bend right=10] (10,2);
    \begin{scope}[shift={(10,0)}]
        \node at (0,2.35) {\large $I_4^\ast$};
        \draw[ultra thick] (0,0) circle (2);
        \node at (0,2) {\large $\times$};
        \node at (-1,-0.4) {\large $I_1$};
        \node at (1,-0.4) {\large $I_1$};
        \node at (1,0) {\large $\times$};
        \node at (-1,0) {\large $\times$};
        \node at (0,-2.5) {\large $u=0$};
        \node at (0,-3) {\large $\mathbb{Z}_2$};
    \end{scope}
    \end{tikzpicture}
    \caption{On the left the $u$-plane of $\mathcal{E}\big|_{w=\Lambda^4}$, in the middle the $u$-plane of $\mathcal{E}\big|_{w=0}$ and on the right the $w$-plane of $\mathcal{E}\big|_{u=0}$, each plane is annotated with the associated torsion part of the Mordell-Weil group. All these planes happen at $v=0$.}
    \label{fig:uwplaneE}
\end{figure}

\paragraph{}
Finally we can consider the slice $u=0$ at which the Coulomb branch reduces to the one of pure $SU(2)$. We therefore obtain critical points at $w=\pm \Lambda^4$ and $\infty$ with Kodaira type $[I_1,I_1;I_4^\ast]$. The consistency of this picture is guaranteed by the fact that as we move from the slice $w=0$ to the slice $u=0$ two $I_1$ singularities in the bulk collide with the $I_8$ singularity at $\infty$ to form the $I_4^\ast$ singularity at the infinity of the $w$-plane following from $I_1+I_1+I_8 \longrightarrow I_4^\ast$. In physical terms, the BPS states with charge $\gamma_2$, $\gamma_3$ and $\gamma_5$ collide at $\infty$ and the resulting singularity is not $I_{10}$ because the colliding BPS states are mutually non-local. It is important to notice that at this locus the torsion part of the Mordell-Weil group is again:
\begin{align}
    {\rm MW}_{\rm tors.}(\mathcal{E}|_{u=0})=\mathbb{Z}_2\,.
\end{align}
In that case, we observe that the Mordell-Weil group captures only a subgroup of the group of $1$-form symmetries. As it will become manifest in the next Subsection, this elliptic curve can be interpreted as the elliptic locus of both $SU(4)$ and $(SU(4)/\mathbb{Z}_2)_1$.
Figure~\ref{fig:uwplaneE} sums up the data corresponding to each slice and the process of colliding singularities as we go from one slice to another.

\begin{figure}
    \centering
    \begin{tikzpicture}[scale=.9]
        \begin{scope}[shift={(-7,1.4)}]
        \draw[ultra thick] (0,0) ellipse [x radius=2cm, y radius=1cm];
            \node at (0,1) {\large $\times$};
            \node at (0,1.4) {\large $I_2$};
            \node at (2.5,0) {\large $\mathcal{E}_w$};
            \node at (-1,0) {\large $\times$};
            \node at (-1.1,0.4) {$-\Lambda^4$};
            \node at (1.1,0.4) {$\Lambda^4$};
            \node at (-1.1,-3.3) {$-\Lambda^4$};
            \node at (1.1,-3.3) {$\Lambda^4$};
            \node at (1,0) {\large $\times$};
            \node at (-1,-3) {\large $\times$};
            \node at (1,-3) {\large $\times$};
            \draw[thick,decorate, decoration=zigzag] (-1,0) -- (1,0);
            \draw[thick,decorate, decoration=zigzag] (1,-3) -- (-1,-3);
            \draw[thick,dashed] (-1,0) -- (-1,-3);
            \draw[thick,dashed] (1,0) -- (1,-3);
            \draw[ultra thick] (0,-3) ellipse [x radius=2cm, y radius=1cm];
            \node at (0,-2) {\large $\times$};
            \node at (0,-1.6) {\large $I_2$};
            \node at (2.5,-3) {\large $\mathcal{E}_w^\vee$};
        \end{scope}
        \node at (0,-2.4) {\large $I_2$};
        \node at (0,2.35) {\large $I_4$};
        \draw[ultra thick] (0,0) circle (2);
        \node at (0,-2) {\large $\times$};
        \node at (0,2) {\large $\times$};
        \node at (-1,0) {\large $\times$};
        \node at (-1,-0.4) {\large $III$};
        \node at (1,-0.4) {\large $III$};
        \node at (1,0) {\large $\times$};
    \end{tikzpicture}
    \caption{On the left the $w$-plane of $\mathcal{E}_w$ and $\mathcal{E}_w^\vee$ the curve on the other side of the branch cut, on the right the double-covered $w$-plane of $\widetilde{\mathcal{E}}_w$-curve.}
    \label{fig:Ewresol}
\end{figure}
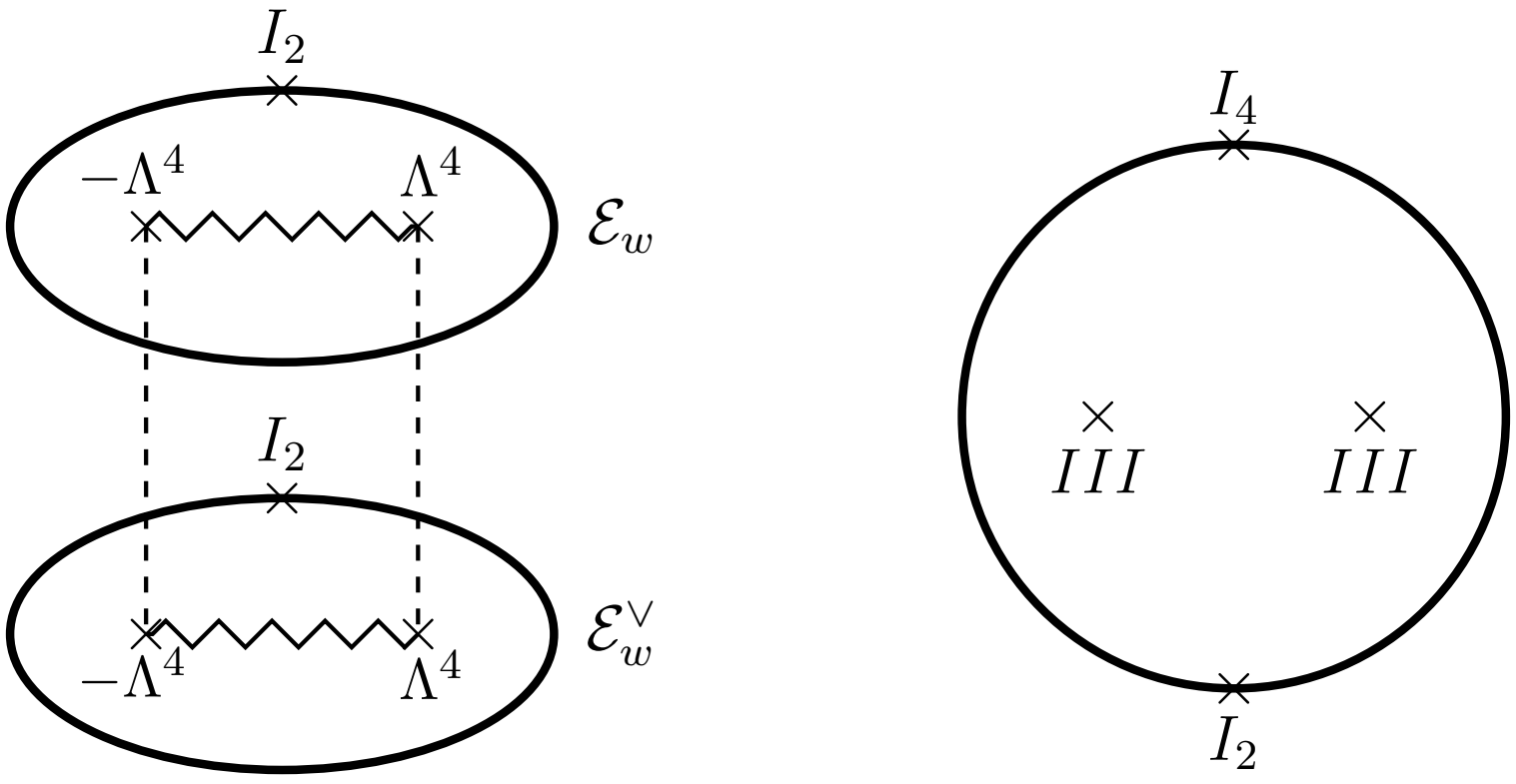

\paragraph{}
Before discussing the global variants of $\mathcal{E}$ we shall make a small detour to discuss the Argyres-Douglas points. Indeed, for $SU(3)$ we observed that at the elliptic locus $v=0$ the genus $2$ curve can be described by a pair of elliptic curve, one capturing the global data and the other the Argyres-Douglas point. A similar observation can be made about the locus $v=0$ of the locus $u=0$ of the $SU(4)$ curve. The main difference being that the second curve is genus $2$ hyper-elliptic given by:
\begin{align}
    (\Sigma_2) \ : \ y^2 = x ((x^2-ux-w)^2 -\Lambda^8)\,,
\end{align}
which can be obtained from~\eqref{eq:u0simgasu4} through the change of variables $(x,y)=(X^2,XY)$. The curve $\Sigma_2$ also admits an elliptic locus corresponding to $u=0$ at which we have $\Sigma_2 \overset{\varphi_1,\varphi_2}{\longrightarrow} \mathcal{E}_w \times \mathcal{E}_w$, the two maps leading to the same elliptic curve $\mathcal{E}_w$ given by:
\begin{align}\label{eq:ellEw}
    (\mathcal{E}_w) \ : \ y^2= \left(x \pm 2(w^2-\Lambda^8)^{1/4}\right)\left(x^2-2w-2\sqrt{w^2-\Lambda^8}\right)\,,
\end{align}
to be more precise $\varphi_1$ leads to $\mathcal{E}_w$ with the choice $+$ in~\eqref{eq:ellEw} and $\varphi_2$ leads to $\mathcal{E}_w$ with the choice $-$. This curve admits the $j$-invariant and quantum discriminant:
\begin{align}
    \Delta_{\mathcal{E}_w} \propto \Lambda^8\left(w-\sqrt{w^{2}-\Lambda^8}\right) \,, && j_{\mathcal{E}_w}(w,\Lambda)=\frac{64(3w+5\sqrt{w^2-\Lambda^8})^3}{\Lambda^8(w-\sqrt{w^2-\Lambda^8})}\,.
\end{align}
Similarly to the $u=0$ locus of $SU(3)$, the $w$-plane at the elliptic locus $u=v=0$ is branched and one should consider the two fold cover of the $w$-plane which is given by Figure~\ref{fig:Ewresol}. The resulting curve admits two type $III$ Kodaira singularities in the bulk and two singularities at infinity of type $I_2$ and type $I_4$. The torsion part of the Mordell-Weil group is given at a generic point on the $w$-plane and at the Argyres-Douglas points by:
\begin{align}
    {\rm MW}_{\rm tors.}(\mathcal{E}_w) =\mathbb{Z}_2\,, && {\rm MW}_{\rm tors.}(\mathcal{E}_w|_{w=\pm \Lambda^4})=0\,.
\end{align}

\paragraph{}
As a brief summary, the genus $3$ hyper-elliptic curve of pure $SU(4)$ admits elliptic loci. The discussion is slightly different from the $SU(3)$ curve since the curve decomposes in two steps:
\begin{align}
    \Sigma_{SU(4)} \xrightarrow{\, v=0 \,} \mathcal{E} \times \Sigma_2 \xrightarrow{\, u=0 \,} \mathcal{E}|_{u=0}\times \mathcal{E}_w \times \mathcal{E}_w\,,
\end{align}
as it will become apparent $\mathcal{E}$ the network of curve isogenous to $\mathcal{E}$ captures some of the informations about the global variants of $SU(4)$. In particular, we notice that $\mathcal{E}$ and its isogeny is not able to distinguish between $SU(4)$ and $(SU(4)/\mathbb{Z}_2)_1$. On the other hand, $\mathcal{E}_w$ (more precisely its resolved version $\widetilde{\cal E}_w$) encompasses the Argyres-Douglas points of type $(A_1,A_3)$.

\subsubsection{Navigating between global variants}\label{sec:navglobalvariant}

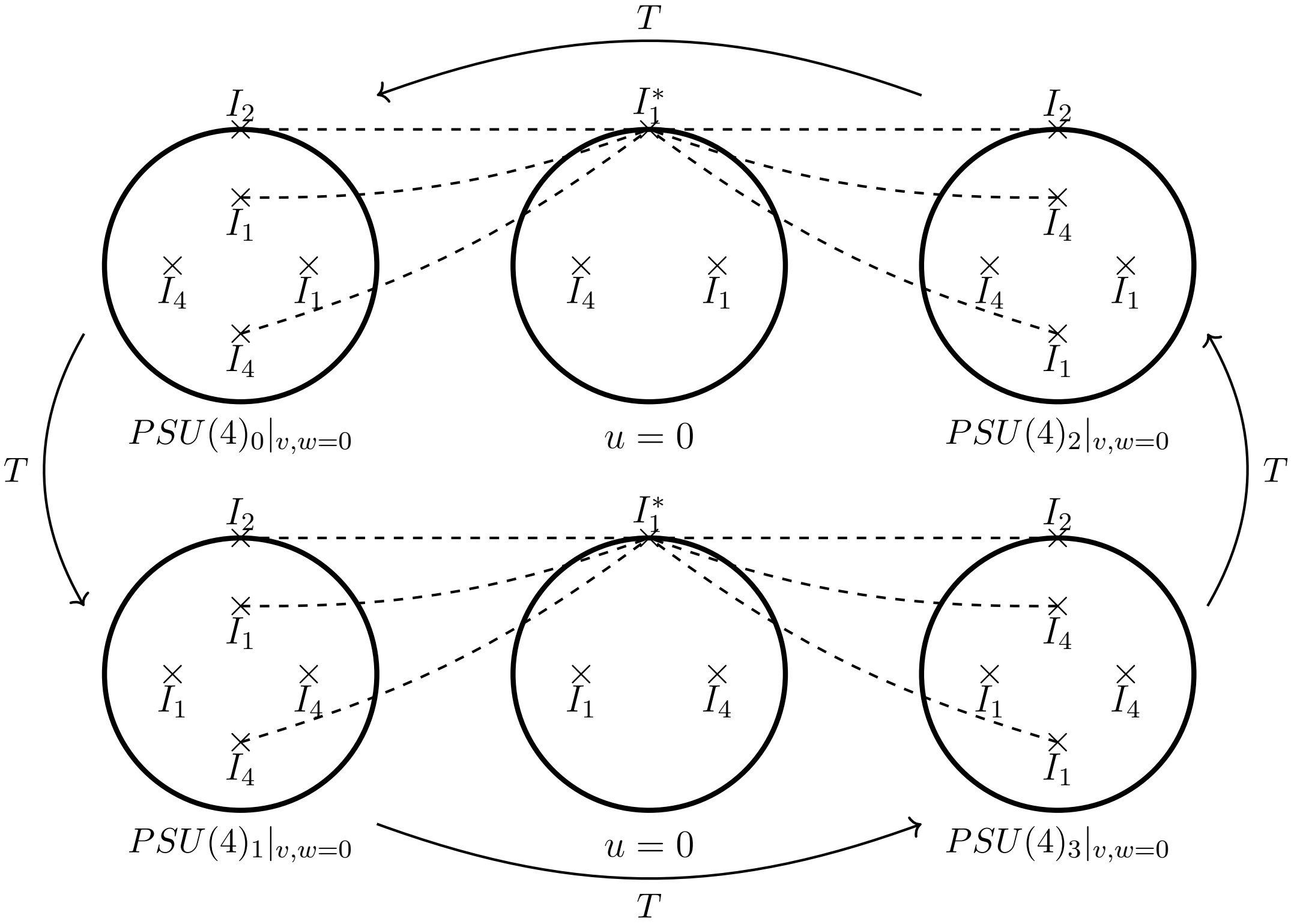
\begin{figure}
    \centering
    \begin{tikzpicture}[scale=0.75]
    \draw[thick,->] (-2.3,-1) to[bend right=30] (-2.3,-5);
    \node at (-3.3,-3) {$T$};
    \draw[thick,<-] (-2.3+16.5,-1) to[bend left=30] (-2.3+16.5,-5);
    \node at (-3.3+18.5,-3) {$T$};
    \draw[thick,<-] (2,2.5) to[bend left=20] (10,2.5);
    \node at (6,3.65) {$T$};
    \draw[thick,->] (2,2.5-10.7) to[bend right=20] (10,2.5-10.7);
    \node at (6,-9.4) {$T$};
    \begin{scope}
        \node at (0,2.35) {\large $I_2$};
        \draw[ultra thick] (0,0) circle (2);
        \node at (0,2) {\large $\times$};
        \node at (-1,0) {\large $\times$};
        \node at (-1,-0.4) {\large $I_4$};
        \node at (1,-0.4) {\large $I_1$};
        \node at (0,-1.4) {\large $I_4$};
        \node at (0,0.6) {\large $I_1$};
        \node at (1,0) {\large $\times$};
        \node at (0,1) {\large $\times$};
        \node at (0,-1) {\large $\times$};
        \node at (0,-2.5) {$PSU(4)_0|_{v,w=0}$};
    \end{scope}
    \draw[ thick, dashed] (0,2) to (6,2);
    \draw[ thick, dashed] (0,1) to[bend right=10] (6,2);
    \draw[ thick, dashed] (0,-1) to[bend right=10] (6,2);
    \begin{scope}[shift={(6,0)}]
        \node at (0,2.35) {\large $I_1^\ast$};
        \draw[ultra thick] (0,0) circle (2);
        \node at (0,2) {\large $\times$};
        \node at (-1,-0.4) {\large $I_4$};
        \node at (1,-0.4) {\large $I_1$};
        \node at (1,0) {\large $\times$};
        \node at (-1,0) {\large $\times$};
        \node at (0,-2.5) {\large $u=0$};
    \end{scope}
    \draw[ thick, dashed] (12,2) to (6,2);
    \draw[ thick, dashed] (12,1) to[bend left=10] (6,2);
    \draw[ thick, dashed] (12,-1) to[bend left=10] (6,2);
    \begin{scope}[shift={(12,0)}]
        \node at (0,2.35) {\large $I_2$};
        \draw[ultra thick] (0,0) circle (2);
        \node at (0,2) {\large $\times$};
        \node at (-1,0) {\large $\times$};
        \node at (-1,-0.4) {\large $I_4$};
        \node at (1,-0.4) {\large $I_1$};
        \node at (0,-1.4) {\large $I_1$};
        \node at (0,0.6) {\large $I_4$};
        \node at (1,0) {\large $\times$};
        \node at (0,1) {\large $\times$};
        \node at (0,-1) {\large $\times$};
        \node at (0,-2.5) {$PSU(4)_2|_{v,w=0}$};
    \end{scope}
    \begin{scope}[shift={(0,-6)}]
        \begin{scope}
        \node at (0,2.35) {\large $I_2$};
        \draw[ultra thick] (0,0) circle (2);
        \node at (0,2) {\large $\times$};
        \node at (-1,0) {\large $\times$};
        \node at (-1,-0.4) {\large $I_1$};
        \node at (1,-0.4) {\large $I_4$};
        \node at (0,-1.4) {\large $I_4$};
        \node at (0,0.6) {\large $I_1$};
        \node at (1,0) {\large $\times$};
        \node at (0,1) {\large $\times$};
        \node at (0,-1) {\large $\times$};
        \node at (0,-2.5) {$PSU(4)_1|_{v,w=0}$};
    \end{scope}
    \draw[ thick, dashed] (0,2) to (6,2);
    \draw[ thick, dashed] (0,1) to[bend right=10] (6,2);
    \draw[ thick, dashed] (0,-1) to[bend right=10] (6,2);
    \begin{scope}[shift={(6,0)}]
        \node at (0,2.35) {\large $I_1^\ast$};
        \draw[ultra thick] (0,0) circle (2);
        \node at (0,2) {\large $\times$};
        \node at (-1,-0.4) {\large $I_1$};
        \node at (1,-0.4) {\large $I_4$};
        \node at (1,0) {\large $\times$};
        \node at (-1,0) {\large $\times$};
        \node at (0,-2.5) {\large $u=0$};
    \end{scope}
    \draw[ thick, dashed] (12,2) to (6,2);
    \draw[ thick, dashed] (12,1) to[bend left=10] (6,2);
    \draw[ thick, dashed] (12,-1) to[bend left=10] (6,2);
    \begin{scope}[shift={(12,0)}]
        \node at (0,2.35) {\large $I_2$};
        \draw[ultra thick] (0,0) circle (2);
        \node at (0,2) {\large $\times$};
        \node at (-1,0) {\large $\times$};
        \node at (-1,-0.4) {\large $I_1$};
        \node at (1,-0.4) {\large $I_4$};
        \node at (0,-1.4) {\large $I_1$};
        \node at (0,0.6) {\large $I_4$};
        \node at (1,0) {\large $\times$};
        \node at (0,1) {\large $\times$};
        \node at (0,-1) {\large $\times$};
        \node at (0,-2.5) {$PSU(4)_3|_{v,w=0}$};
    \end{scope}
    \end{scope}
    \end{tikzpicture}
    \caption{The singularities of ${\mathcal E}^{PSU(4)_{0,1,2,3}}$ at $w=0$ and their collision into the singularities of $\mathcal{E}_{SO(3)_\pm}$ at $u=0$.}
    \label{fig:uwplanePSU}
\end{figure}

\paragraph{}
Now that we have identified the relevant elliptic curves we can use the chain of isogenies to find their associated global variants. We start by considering $\mathcal{E}$, at $u=0$ we recognized the pure $SU(2)$ curve. This curve is $2$-isogenous to the relative $\mathfrak{su}(2)$ curve with $w$-plane $\mathbb{P}^1$ with three punctures labelled by Kodaira type $[I_2,I_2;I_2^\ast]$ singularities. We are interested in constructing the slice at $u\neq 0$ and $w=0$. Such slice must satisfy some properties: 
\begin{enumerate}
    \item it must admit four singularities in the bulk and one at infinity,
    \item the sum of the Euler numbers of the singularities must be $12$,
    \item there must be a parametric limit at which two singularities in the bulk collide with the singularity at infinity to reproduce the original $w$-plane.
\end{enumerate}
In a more mathematical language we are looking for a quadratic lift~\cite{Shutt2010} of the elliptic fiber over the $w$-plane. The only consistent solution to this problem is a $u$-plane with Kodaira singularities of type $[4I_2;I_4]$. With respective massless BPS states of charge:
\begin{align}
    \gamma_1=(1,0)\,, && \gamma_2=(1,0)\,, && \gamma_3=(-1,1)\,, && \gamma_4 = (-1,1)\,, && \gamma_5=(0,1)\,,
\end{align}
and non-principal Dirac pairing inherited from the relative $\mathfrak{su}(2)$ theory~\cite{Closset:2023pmc}:
\begin{align}
    \langle (m,e) ,(m^\prime,e^\prime)\rangle = 2(m e^\prime - em^\prime)\,.
\end{align}
In that case, under the colliding limit we have:
\begin{align}
    I_2+I_2+I_4 \longrightarrow I_2^\ast\,.
\end{align}
In that framework the two $I_2$ singularities correspond to charge $\gamma_2$ and $\gamma_3$ BPS states and are therefore mutually non-local, this induces the resulting $I_2^\ast$ singularity.
We denote $\mathcal{E}^\prime$ the elliptic curve which such properties. In that case we observe that the torsion part of the Mordell-Weil group is fully fixed by the singularity structure~\cite{Shutt2010} for both slice and correspond to:
\begin{align}
    {\rm MW}_{\rm tors.}(\mathcal{E}^\prime|_{w=0})={\rm MW}_{\rm tors.}(\mathcal{E^\prime}|_{u=0})=\mathbb{Z}_2 \oplus \mathbb{Z}_2 \subset \mathbb{Z}_4\oplus \mathbb{Z}_4\,,
\end{align}
we interpret this group as the mixed electric-magnetic $\mathbb{Z}_2\oplus \mathbb{Z}_2$ $1$-form symmetry inside the maximal defect group $\mathbb{D}=\mathbb{Z}_4\oplus \mathbb{Z}_4$. This curve should therefore be associated with the global variant $(SU(4)/\mathbb{Z}_2)_0$.
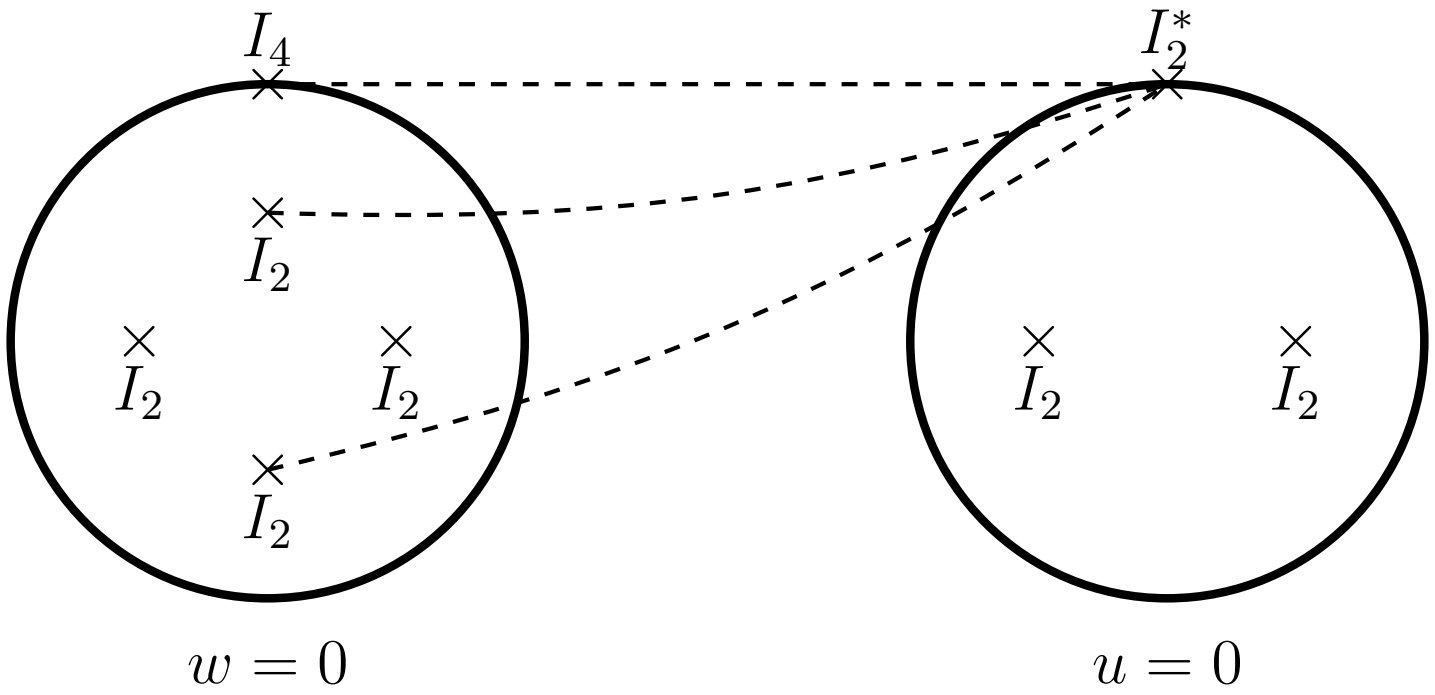
\begin{figure}
    \centering
    \begin{tikzpicture}[scale=.85]
    \begin{scope}
        \node at (0,2.35) {\large $I_4$};
        \draw[ultra thick] (0,0) circle (2);
        \node at (0,2) {\large $\times$};
        \node at (-1,0) {\large $\times$};
        \node at (-1,-0.4) {\large $I_2$};
        \node at (1,-0.4) {\large $I_2$};
        \node at (0,-1.4) {\large $I_2$};
        \node at (0,0.6) {\large $I_2$};
        \node at (1,0) {\large $\times$};
        \node at (0,1) {\large $\times$};
        \node at (0,-1) {\large $\times$};
        \node at (0,-2.5) {\large $w=0$};
    \end{scope}
    \draw[ thick, dashed] (0,2) to (7,2);
    \draw[ thick, dashed] (0,1) to[bend right=10] (7,2);
    \draw[ thick, dashed] (0,-1) to[bend right=10] (7,2);
    \begin{scope}[shift={(7,0)}]
        \node at (0,2.35) {\large $I_2^\ast$};
        \draw[ultra thick] (0,0) circle (2);
        \node at (0,2) {\large $\times$};
        \node at (-1,-0.4) {\large $I_2$};
        \node at (1,-0.4) {\large $I_2$};
        \node at (1,0) {\large $\times$};
        \node at (-1,0) {\large $\times$};
        \node at (0,-2.5) {\large $u=0$};
    \end{scope}
    \end{tikzpicture}
    \caption{On the left the $u$-plane of $\mathcal{E}^\prime\big|_{w=0}$ and on the right the $w$-plane of $\mathcal{E}^\prime\big|_{u=0}$ at $v=0$.}
    \label{fig:uwplaneSO}
\end{figure}
\paragraph{}
We can then consider the two other $w$-plane with fiber isogenous to the relative $\mathfrak{su}(2)$ theories which correspond to the global variants $SO(3)_\pm$ which admit a Coulomb branch with type $[I_1,I_4;I_1^\ast]$ and type $[I_4,I_1;I_1^\ast]$ singularities. The constraint of the collision limit imposes:
\begin{align}
    I_1 + I_4 + I_2 \longrightarrow I_1^\ast\,,
\end{align}
as the only collision which satisfy all criteria and is compatible with mutually non-local BPS states of $SO(3)_\pm$. There are therefore only four possible Kodaira singularities on the $u$-plane which correspond to $[I_1,I_1,I_4,I_4;I_2]$, $[I_4,I_1,I_1,I_4;I_2]$, $[I_4,I_4,I_1,I_1;I_2]$ and $[I_1,I_4,I_4,I_1;I_2]$. These singularities with their collisions into the Coulomb branch $SO(3)_\pm$ theories are given by Figure~\ref{fig:uwplanePSU}. These four variants are the singularities of the $\mathcal{E}$-type curve of the elliptic locus of $PSU(4)_{0,1,2,3}$, we denote such elliptic curves as $\mathcal{E}^{PSU(4)_{0,1,2,3}}$. They are related by the cyclic permutation of the singularities in the bulk, this cyclic permutation is generated by $\Lambda^2 \to \zeta_4 \Lambda^2$ on the Coulomb branch and corresponds to the Witten effect. Similarly to the previous cases the torsion part of the Mordell-Weil group is fixed purely by the singularity structure~\cite{Shutt2010} and is:
\begin{align}
    {\rm MW}_{\rm tors.}(\mathcal{E}^{PSU(4)_{0,1,2,3}}|_{u=0})=\mathbb{Z}_4\,.
\end{align}
For the $PSU(4)_0$ such group is the group of magnetic $1$-form symmetries $\mathbb{Z}_4^{[1,m]}$ while for $PSU(4)_{1,2,3}$ this group is a group of dyonic $1$-form symmetries which are subgroups of the maximal defect $\mathbb{D}_{\rm max.}=\mathbb{Z}_4\oplus \mathbb{Z}_4$ group.

\paragraph{}
Finally, one should comment about the relative theory. Following the previous construction, there is no arrangement of singularities on the $u$-plane satisfying the criteria which can be naturally associated with the relative theory. In particular in the classification of~\cite{Shutt2010}, there is no quadratic lift with singularities Euler numbers summing to $12$ and torsion part of the Mordell-Weil group $\mathbb{Z}_4 \oplus \mathbb{Z}_4$. This is probably a shortcoming of an approach based on elliptic loci which as the rank increases capture less and less informations about the full Abelian fibers and is not able to distinguish between all variants.

\subsubsection{The \texorpdfstring{$SO(6)_0\cong (SU(4)/\mathbb{Z}_2)_0$}{SO(6)0=SU(4)/Z20} theory}

\paragraph{}
The pure $\mathfrak{su}(4)$ theory comes with an interesting consistency check, indeed, we have $\mathfrak{so}(6)\cong \mathfrak{s}u(4)$ and it is possible to write the $SO(6)$ Seiberg-Witten curve as another genus $3$ hyper-elliptic curve~\cite{Brandhuber:1995zp}:
\begin{align}
    (\Sigma_{SO(6)_0}) \ : \ y^2=x\left[\left(x^3-2ux^2+(u^2+4w)x-v^2\right)^2  - \Lambda^8 x^2\right].
\end{align}
At $v=0$, similarly to the $SU(4)$, we have $\Sigma_{SO(6)_0}|_{v=0} \to \mathcal{E}_{SO(6)_0} \times \Sigma_2^{SO(6)_0}$ with:
\begin{align}
    (\mathcal{E}_{SO(6)_0}) \ : \ y^2 = x\left[\left(x-w-\frac{u^2}{4}\right)^2-\Lambda^8 \right],
\end{align}
which admit quantum discriminant and $j$-invariants given by:
\begin{align}
    \Delta_{\mathcal{E}_{SO(6)_0}}\!\propto\Lambda^8\!\left(\!\left(\frac{u^2}{4}+w\right)^2-\Lambda^8\! \right)^2\!, &&j_{\mathcal{E}_{SO(6)_0}}(u,w,\Lambda)=\frac{64((\frac{u^2}{4}+w)^2+3\Lambda^8)^3}{\Lambda^8((\frac{u^2}{4}+w)^2-\Lambda^8)^2}\,.
\end{align}
In that case, the Coulomb branch exhibits $5$ loci at which BPS states become massless. These loci admit Kodaira classification of type $[I_2,I_2,I_2,I_2;I_4]$ in agreement with the discussion of Section~\ref{sec:navglobalvariant}.


\subsection{The 5d \texorpdfstring{$SU(4)_{0}$}{SU(4)0} on \texorpdfstring{$\mathbb{S}^{1}$}{S1} from M-theory}\label{subsec:5dsu4}

In this subsection, we follow the same strategy developed in \ref{subsec:5dsu3} in determining the $U$-slice at which the elliptic decomposition occurs. We further extract the relevant physical information from these elliptic curves. In the limit of $\mathbb{S}^{1}\to 0 $, one can perform the same algorithm discussed in the previous subsection.

\subsubsection{Automorphism and toric folding}

The curve associated with the $SU(4)_{0}$ toric geometry is given the canonical form from \eqref{eq:Sigma-SUN-kappa}
\begin{equation}\label{eq:curve-su40-5d}
 \left(\Sigma_{SU(4)_{0}}\right) \ : \   y^{2} = ( x^{4} - U_{1}x^{3} + U_{2}x^{2} - U_{3} x + 1 )^{2}  -  4q x^{4}\,.
\end{equation}
The CB parameters are given in terms of the $X_{i}$ operators as
\begin{equation}
    U_{1} =  \sum_{i} X_{i}   \,,\qquad U_{2} =  \sum_{i < j} X_{i} X_{j} \,,\qquad U_{3} =  \sum_{i} X^{-1}_{i}  \,.
\end{equation}
In the limit of small radius $R$, the $U_{j}$ CB parameters are related to the 4d CB parameters according to
\begin{equation}
   \begin{aligned}
       &U_1=4+R^2u+\frac{R^3}{2}v
+\frac{R^4}{12}(u^2+2w)+O(R^5)\,.
        \\
         &U_2=6+2R^2u
+\frac{R^4}{6}(u^2-4w)
+O(R^6)\,.
         \\
&U_3=4+R^2u-\frac{R^3}{2}v
+\frac{R^4}{12}(u^2+2w)+O(R^5)\,.
   \end{aligned}
\end{equation}
In this limit, we notice that, the elliptic loci at $v=0$ discussed in section \ref{sec:elliptic-of-su40} is equivalent to the $U$-slice at which
\begin{equation}
  U :=   U_{1} = U_{3}\,, \quad \text{and}\quad U_{2} \quad \text{is free}\,.
\end{equation}
This slice can be obtained via the $\Z_{2}^{\mathrm{out}}$ outer automorphism as discussed in section \ref{sec:SU3-automorphism}. In particular, we define the $\Z_{2}^{\mathrm{out}}$ outer automorphism, generated by $\sigma$, as
\begin{equation}
    \sigma \ :\   (U_{1},U_{2},U_{3})  \mapsto  (U_{3},U_{2},U_{1})\,.
\end{equation}
The fixed point set is the $U$-slice above.

The action on the CB parameters can be obtained via an action on the $\{X_{1},\cdots, X_{4}\}$ parameters as given in \eqref{eq:Z2-out-action-onXi-paramters}. Hence, we deal with $\{X_{1},X_{2},X_{1}^{-1}, X_{2}^{-1}\}$. This induces an action on the $x$ coordinate as $\sigma:x\to x^{-1}$ and invariance of the hyper-elliptic curve equation implies that the outer automorphism action on the $(x,y)$ coordinate is given as
\begin{equation}
   \sigma_{\pm} \ : \  (x,y)\ \to \ (x^{-1}, \pm x^{-4} y)\,.
\end{equation}
We will perform the decomposition on the hyper-elliptic curve in the next subsection. We can show for general $SU(N)_{0}$, $(x,y) \to (x^{-1}, \pm x^{-N}y)$.

\paragraph{U-slice and K\"ahler moduli space.} 

The $U$-slice can be captured at a specific a line in the K\"ahler moduli space associated with the $SU(4)_{0}$ toric geometry. As we have done for the $SU(3)_{0}$ example, we start from the relation between the K\"ahler parameters and the roots of the $\mk{su}(4)$ Lie algebra, i.e., 
\begin{equation}
    t_{f,a} = \alpha_{a} \cdot \phi = \phi_{a}-\phi_{a+1}\, ,\qquad \phi = \mathrm{diag}(\phi_{1},\cdots,\phi_{4})\,,\qquad \sum_{j=1}^{4}\phi_{j} = 0.
\end{equation}
When we invert these relation and write the  4d CB parameters $(u,v,w)$ in terms of the fibers $t_{f,a}$, then we conclude that
the $v=0$ loci, or equivalently, the $U$-slice, is give at the following slice in the K\"ahler moduli space
\begin{equation}
  v = 0 \quad \Longleftrightarrow \quad U_{1} = U_{3} \quad \Longleftrightarrow \quad   t_{f,1} = t_{f,3}\,.
\end{equation}

\paragraph{$A$ and $B$ cycle folding at the K\"ahler slice.}

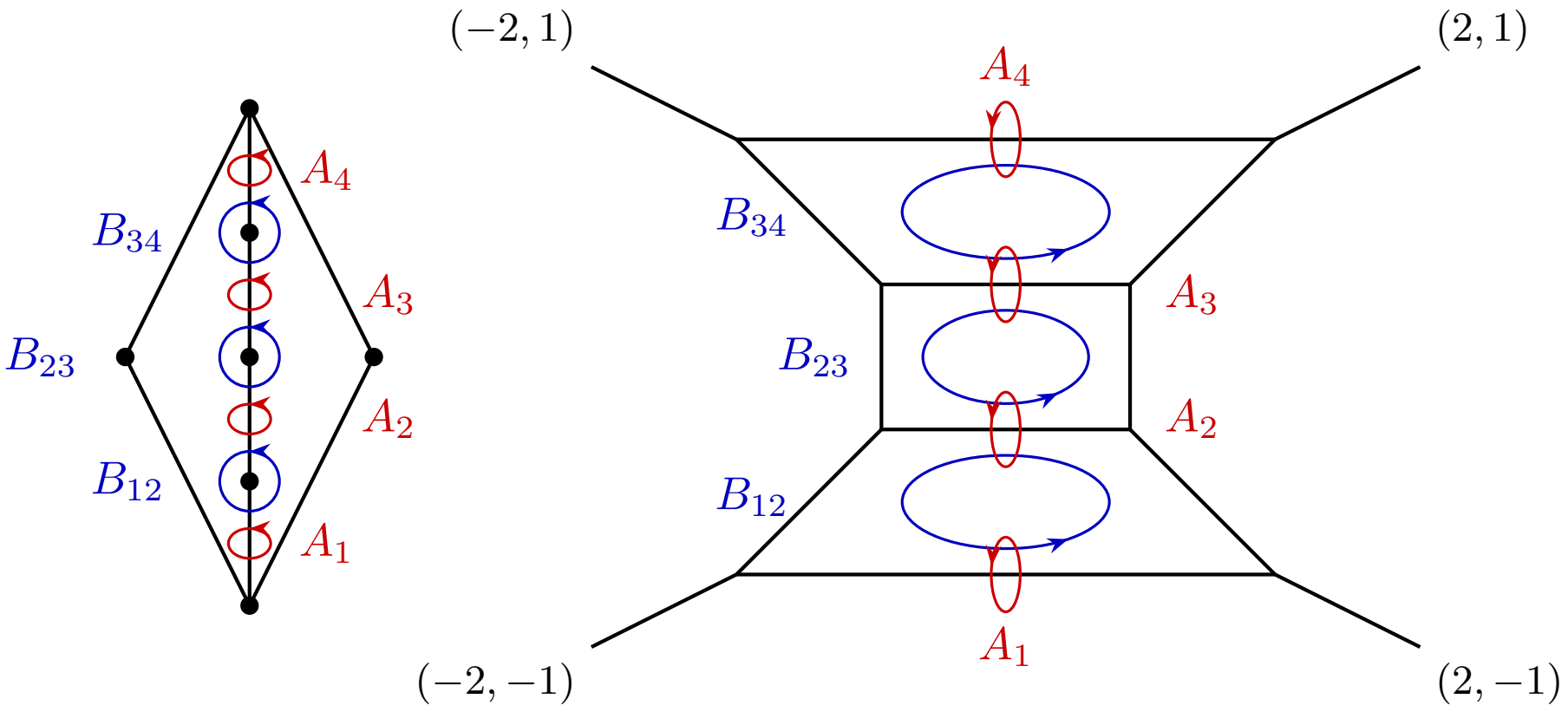
\begin{figure}[t]
  \centering
  \begin{tikzpicture}[scale=0.79,
      sdot/.style    = {circle, fill=black, inner sep=0pt, minimum size=4pt},
      sedge/.style   = {thick, black},
      scharge/.style = {font=\footnotesize},
      scyc/.style    = {semithick, postaction={decorate},
                        decoration={markings,
                          mark=at position #1 with {\arrow{Stealth[length=4.5pt]}}}},
      sA/.style      = {scyc=#1, red!80!black},
      sB/.style      = {scyc=#1, blue!75!black},
      sAlab/.style   = {red!80!black, font=\small},
      sBlab/.style   = {blue!75!black, font=\small}]

    \begin{scope}[shift={(-7.3,-0.3)}, scale=1.2]
      \foreach \j in {0,...,4} \coordinate (C\j) at (0,\j);
      \coordinate (L) at (-1,2);
      \coordinate (R) at ( 1,2);

      \draw[sedge] (C0) -- (R) -- (C4) -- (L) -- cycle;   
      \draw[sedge] (C0) -- (C4);                          

      \foreach \j/\n in {0/1, 1/2, 2/3, 3/4}
        \draw[sA=0.25] (0,\j+0.5) ellipse [x radius=0.17, y radius=0.12];
      \foreach \j in {1,2,3}
        \draw[sB=0.25] (C\j) circle [radius=0.24];

      \foreach \p in {C0,C1,C2,C3,C4,L,R}
        \node[sdot] at (\p) {};

      \node[sAlab] at (0.62,0.5) {$A_1$};
      \node[sAlab] at (1.12,1.5) {$A_2$};
      \node[sAlab] at (1.12,2.5) {$A_3$};
      \node[sAlab] at (0.62,3.5) {$A_4$};
      \node[sBlab] at (-0.98,1.0) {$B_{12}$};
      \node[sBlab] at (-1.68,2.0) {$B_{23}$};
      \node[sBlab] at (-0.98,3.0) {$B_{34}$};
    \end{scope}

    \coordinate (a1) at (-2.6,0.0); \coordinate (b1) at (2.6,0.0);
    \coordinate (a2) at (-1.2,1.4); \coordinate (b2) at (1.2,1.4);
    \coordinate (a3) at (-1.2,2.8); \coordinate (b3) at (1.2,2.8);
    \coordinate (a4) at (-2.6,4.2); \coordinate (b4) at (2.6,4.2);

    \foreach \j in {1,...,4} \draw[sedge] (a\j) -- (b\j);
    \draw[sedge] (a1) -- (a2) -- (a3) -- (a4);
    \draw[sedge] (b1) -- (b2) -- (b3) -- (b4);

    \draw[sedge] (a1) -- ++(-1.4,-0.7) node[scharge, below left=-1pt]  {$(-2,-1)$};
    \draw[sedge] (b1) -- ++( 1.4,-0.7) node[scharge, below right=-1pt] {$(2,-1)$};
    \draw[sedge] (a4) -- ++(-1.4, 0.7) node[scharge, above left=-1pt]  {$(-2,1)$};
    \draw[sedge] (b4) -- ++( 1.4, 0.7) node[scharge, above right=-1pt] {$(2,1)$};

    \draw[sB=0.88] (0,0.7) ellipse [x radius=1.0, y radius=0.45];
    \draw[sB=0.88] (0,2.1) ellipse [x radius=0.8, y radius=0.45];
    \draw[sB=0.88] (0,3.5) ellipse [x radius=1.0, y radius=0.45];
    \node[sBlab] at (-2.45,0.75) {$B_{12}$};
    \node[sBlab] at (-1.85,2.1)  {$B_{23}$};
    \node[sBlab] at (-2.45,3.45) {$B_{34}$};

    \foreach \y in {0,1.4,2.8,4.2}
      \draw[sA=0.45] (0,\y) ellipse [x radius=0.14, y radius=0.36];
    \node[sAlab] at (0,-0.7)   {$A_1$};
    \node[sAlab] at (1.8,1.5)  {$A_2$};
    \node[sAlab] at (1.8,2.7)  {$A_3$};
    \node[sAlab] at (0,4.9)    {$A_4$};
  \end{tikzpicture}
  \caption{The toric diagram and the brane web of the 5d $SU(4)_{0}$ theory along with the $A$ and $B$ cycles assignment.}
  \label{fig:su4-0-brane-with-cycles}
\end{figure}

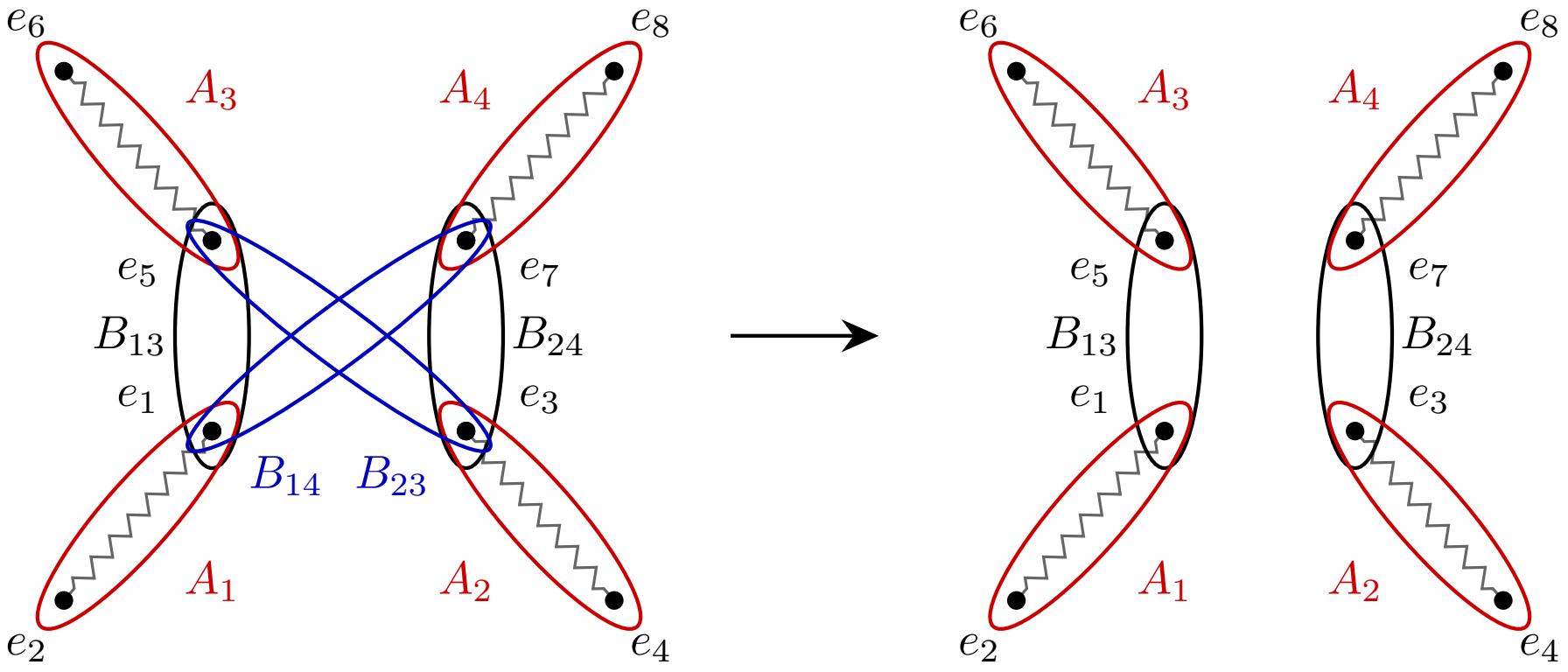
\begin{figure}[t]
  \centering
  \begin{tikzpicture}[scale=0.8,
      fdot/.style   = {circle, fill=black, inner sep=0pt, minimum size=4pt},
      floopB/.style = {thick, black},
      floopA/.style = {thick, red!80!black},
      floopX/.style = {thick, blue!75!black},
      fcut/.style   = {decorate, semithick, black!60,
                       decoration={zigzag, amplitude=1.8pt, segment length=6pt,
                                   pre length=3pt, post length=3pt}},
      felab/.style  = {font=\small},
      fAlab/.style  = {red!80!black, font=\small},
      fXlab/.style  = {blue!75!black, font=\small},
      farrow/.style = {-{Stealth[length=8pt,width=7pt]}, thick}]

    \newcommand{\lefthalf}{%
      \coordinate (e1) at (-1.2, 0.0);  \coordinate (e5) at (-1.2, 1.8);
      \coordinate (e2) at (-2.6,-1.6);  \coordinate (e6) at (-2.6, 3.4);
      \draw[fcut] (e1) -- (e2);
      \draw[fcut] (e5) -- (e6);
      \foldloop[floopB]{e1}{e5}{0.35}
      \foldloop[floopA]{e2}{e1}{0.33}
      \foldloop[floopA]{e5}{e6}{0.33}
      \foreach \p in {e1,e2,e5,e6} \node[fdot] at (\p) {};
      \node[felab] at (-1.90, 0.30) {$e_1$};
      \node[felab] at (-1.98, 0.90) {$B_{13}$};
      \node[felab] at (-1.90, 1.50) {$e_5$};
      \node[felab] at (-2.95,-2.05) {$e_2$};
      \node[felab] at (-2.95, 3.85) {$e_6$};
      \node[fAlab] at (-1.20,-1.42) {$A_1$};
      \node[fAlab] at (-1.20, 3.22) {$A_3$};}

    \newcommand{\righthalf}{%
      \coordinate (e3) at ( 1.2, 0.0);  \coordinate (e7) at ( 1.2, 1.8);
      \coordinate (e4) at ( 2.6,-1.6);  \coordinate (e8) at ( 2.6, 3.4);
      \draw[fcut] (e3) -- (e4);
      \draw[fcut] (e7) -- (e8);
      \foldloop[floopB]{e3}{e7}{0.35}
      \foldloop[floopA]{e4}{e3}{0.33}
      \foldloop[floopA]{e7}{e8}{0.33}
      \foreach \p in {e3,e4,e7,e8} \node[fdot] at (\p) {};
      \node[felab] at ( 1.90, 0.30) {$e_3$};
      \node[felab] at ( 1.98, 0.90) {$B_{24}$};
      \node[felab] at ( 1.90, 1.50) {$e_7$};
      \node[felab] at ( 2.95,-2.05) {$e_4$};
      \node[felab] at ( 2.95, 3.85) {$e_8$};
      \node[fAlab] at ( 1.20,-1.42) {$A_2$};
      \node[fAlab] at ( 1.20, 3.22) {$A_4$};}

    \lefthalf
    \righthalf
    \foldloop[floopX]{e1}{e7}{0.28}
    \foldloop[floopX]{e5}{e3}{0.28}
    \node[fXlab] at (-0.50,-0.42) {$B_{14}$};
    \node[fXlab] at ( 0.50,-0.42) {$B_{23}$};
    \foreach \p in {e1,e3,e5,e7} {\node[fdot] at (\p) {};}

    \draw[farrow] (3.7,0.9) -- (5.1,0.9);

    \begin{scope}[shift={(9.0,0)}]  \lefthalf  \end{scope}
    \begin{scope}[shift={(8.4,0)}]  \righthalf \end{scope}
  \end{tikzpicture}
  \caption{Cycle folding for the 5d $SU(4)_{0}$ theory. The folding turns the branch point system of the $SU(4)_{0}$ theory into two copies of that of the $SU(2)$ theory. With this folding, sadly, the butterfly is now cut in half.}
  \label{fig:su4-0-cycle-folding}
\end{figure}

The $A$ and $B$ cycles assignment to the $SU(4)_{0}$ toric diagram and the dual brane web is presented in Figure \ref{fig:su4-0-brane-with-cycles}. The above K\"ahler line condition can be translated to conditions on the $A$ and $B$ cycles and folding these cycles means that we mod out by these relations, i.e., we take a quotient. The specific quotient we expect to have at the  K\"ahler line is given as 
\begin{equation}
 A_{1} \sim - A_{4} \,, \qquad A_{2} \sim  - A_{3}\,,\qquad   B_{12} \sim B_{34} ,\qquad B_{23} \sim  -  B_{23}
\end{equation}
Since each $A_{j}$ cycle encircling two branch points, those which are connected by branch cuts, then the above quotient induces a quotient on the branch points $\{e_{1},\cdots,e_{8}\}$ as the following
\begin{equation}
    e_{1} \sim  e_{7}\,,\qquad e_{2} \sim e_{8}\,,\qquad e_{3} \sim e_{5}\,,\qquad e_{4} \sim  e_{6}\,.
\end{equation}
Quotienting the $A$ and $B$ cycles, and the branch point system, associated with the $SU(4)_{0}$ theory gives two copies of that associated with the $SU(2)$ theory. This folding is depicted in Figure \ref{fig:su4-0-cycle-folding}.

\paragraph{Folding on the toric diagram.}

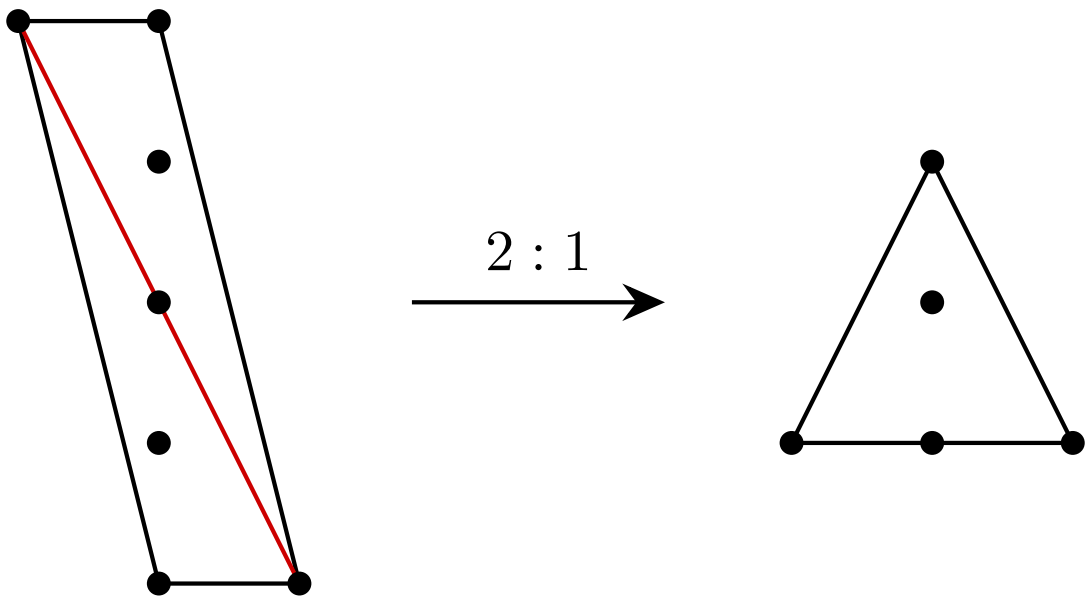
\begin{figure}[t]
  \centering
  \begin{tikzpicture}[scale=0.93,
      tdot/.style  = {circle, fill=black, inner sep=0pt, minimum size=4.5pt},
      tedge/.style = {thick, black},
      tdiag/.style = {thick, red!80!black},
      tarrow/.style= {-{Stealth[length=8pt,width=7pt]}, thick}]

    \foreach \j in {0,...,4} \coordinate (C\j) at (0,\j);
    \coordinate (TL) at (-1,4);
    \coordinate (BR) at ( 1,0);

    \draw[tedge] (TL) -- (C4) -- (BR) -- (C0) -- cycle;
    \draw[tdiag] (TL) -- (BR);              

    \foreach \p in {C0,C1,C2,C3,C4,TL,BR}
      \node[tdot] at (\p) {};

    \draw[tarrow] (1.8,2) -- node[above=2pt] {$2:1$} (3.6,2);

    \begin{scope}[shift={(5.5,1)}]
      \foreach \i in {-1,0,1} \coordinate (B\i) at (\i,0);
      \foreach \j in {1,2}    \coordinate (V\j) at (0,\j);

      \draw[tedge] (B-1) -- (B1) -- (V2) -- cycle;

      \foreach \p in {B-1,B0,B1,V1,V2}
        \node[tdot] at (\p) {};
    \end{scope}
  \end{tikzpicture}
  \caption{The toric diagram of the $SU(2)_{\kappa=2}$ theory, corresponding to the Hirzebruch surface $\mathbb{F}_{2}$, is obtained by folding the toric diagram of the $SU(4)_{0}$ theory along the red line.}
  \label{fig:toric-to-triangle}
\end{figure}

Following a similar argument as that of the $SU(3)_{0}$ theory, here, we propose that the folding on the toric diagram is given in Figure \ref{fig:toric-to-triangle}. In particular, we suggest that folding the $B_{23}$ cycle by the action $B_{23}\sim- B_{23}$ amount to remove the associated  middle compact toric divisor, or the compact face in the brane web, from the spectrum of compact divisors. This implies that we can perform a cut along this divisor, specifically, along the red line connecting two external divisors along with the middle one, to have two copies of this system, as shown in the figure. Once we have done that, an $SL(2,\mathbb{Z})$ transformation of the toric points, can be performed to arrive at two copies of the local $\mathbb{F}_{2}$ Hirzebruch
surfaces associated with the $SU(2)_{\kappa=2}$ theory. We note that no branch points or cuts are lifted via this action.

\subsubsection{Decomposition of the \texorpdfstring{$SU(4)_{0}$}{SU(4)0} curve}

At the $U$-slice, the $SU(4)_{0}$ hyper-elliptic curve is determined by the following polynomial
\begin{equation}
   x^{-2}   P_{4}(x) =  x^{2} +   x^{-2} - U_{1} ( x + x^{-1})  +   U_{2}\,.
\end{equation}
Here, the CB parameters are given as
\begin{equation}
    U_{1} = \sum_{j=1}^{2}\left(X_{j}+X^{-1}_{j}\right)\,,\qquad U_{2}  =  2+ \prod_{j=1}^{2}\left(X_{j}+X_{j}^{-1}\right)\,.
\end{equation}
The polynomial $x^{-2}P_{4}(x)$ is invariant under the $\Z_{2}^{\mathrm{out}}$ automorphism action. In terms of the invariant coordinate in \eqref{eq:mathrm-x-coordinate}, this polynomial is simply given as
\begin{equation}
 \begin{split}
      Q_{4}(\mathrm{x}) :=   x^{-2}   P_{4}(x) &=  (\mathrm{x}^{2} - 2) - U_{1} \mathrm{x}  +   U_{2}
        \\
         &:= \mathrm{x}^{2} - \mathrm{u}_{1} \mathrm{x} +  \mathrm{u}_{2} \,.
 \end{split}
\end{equation}
The linear term in $\mathrm{x}$ can be absorbed by the following coordinate shift
\begin{equation}\label{eq:shift}
    \mathrm{x}\ \to \ \mathrm{x}  +  \frac{\mathrm{u}_{1}}{2} ,
\end{equation}
and $Q_{4}(\mathrm{x})$ is given by a quadratic polynomial as
\begin{equation}
    Q_{4}(\mathrm{x}) = \mathrm{x}^{2} +  \mathrm{u}_{2}  + \frac{\mathrm{u}_{1}^{2}}{4}\,.
\end{equation}
In this case, the invariant and rational $y$ coordinates are given as 
\begin{equation}
 \mathrm{y}_{+}  =  x^{-2} y\, ,\qquad  \mathrm{y}_{-} = \frac{y}{x^{3}} (x^{2} - 1)\,.
\end{equation}
The decomposition is then given in terms of genus 1 and genus 2 curves. The genus 1 elliptic curve is given as
\begin{equation}\label{eq:the-5d-E+-curve-su40}
(E_{+})\ : \   \mathrm{y}_{+}^{2} =  Q^{2}_{4}(\mathrm{x}) - 4q =  \left(\mathrm{x}^{2} +  \mathrm{u}_{2}  + \frac{\mathrm{u}_{1}^{2}}{4}\right)^{2} - 4q\,,
\end{equation}
which is that of the 5d $\N=1$ $SU(2)_{\kappa=2}$ theory.
This result is expected from the toric diagram in Figure \ref{fig:toric-to-triangle}. This curve corresponds to~\eqref{eq:curlyEv0} obtained from the 4d construction, as such it admits the same singularity structure $[I_{1}, I_{1};I_{4}^{\ast}]$ and the same torsion Mordell-Weil group $\mathrm{MW}_{\mathrm{tors.}}(E_{+})=\Z_{2}$. As expected, the five-dimensional $U$-slices reproduces, upon dimensional reduction, the four-dimensional $v=0$ elliptic locus.

\paragraph{}

On the other hand, the genus 2 curve can be written as
\begin{equation}\label{eq:the-5d-E--curve-E0-su40}
\begin{split}
     (C^{(g=2)}_{-})\ : \     \mathrm{y}_{-}^{2} & = \frac{(x^{2} - 1)^{2}}{x^{2}} \left(Q^{2}_{4}(\mathrm{x}) - 4q\right) =  ((\mathrm{x}-\frac{\mathrm{u}_1}{2})^2-4) \left( \left(\mathrm{x}^{2} +  \mathrm{u}\right)^{2} - 4q \right) 
     \\
      & 
\end{split}
\end{equation}
Fortunately, this curve have outer automorphism at the $\mathrm{u}_{1}=0$ slice. To obtain this value, we recall that $\mathrm{u}_{1}=\sum_{j=1}^{2}(X_{j}+X_{j}^{-1})$, and for the following special choice of the $X_{j=1,2}$ parameters,
\begin{equation}
  X_{1}\,=\,-\,X_{2}\,  \qquad \Leftrightarrow \qquad  A_{5}^{(1)}\,=\, A_{5}^{(2)}\,+\, \frac{\pi}{R} \,,
\end{equation}
$\mathrm{u}_{1}$ vanishes. Thus, at this loci the curve can be written as
\begin{equation}
\restr{(C^{(g=2)}_{-})}{\mathrm{u}_{1}=0}\, = \, \mathrm{x}^{6} +  (2\mathrm{u}-4)  \mathrm{x}^{4} + (\mathrm{u}^{2}-4q-8u) \mathrm{x}^{2} - 4(\mathrm{u}^{2}-4q)\,.
\end{equation}
The curve admits a $\Z_{2}$ outer automorphism and involution given as 
\begin{equation}
    \Z_{2}^{\mathrm{out.}} \times \Z_{2}^{\mathrm{inv.}} :  (\mathrm{y}_{-},\mathrm{x}) \ \to\  (- \mathrm{y}_{-}, - \mathrm{x})\,.
\end{equation}
Quotienting the genus 2 curve by this automorphism leads to a decomposition into two elliptic curves:
\begin{equation}
    \begin{aligned}
        (E_{1}) \ &: \ \mathrm{y}_{1}^{2} =  (\mathrm{x}-4)\left((\mathrm{x} + \mathrm{u})^{2} - 4q\right)\,,
        \\
         (E_{2}) \ &: \ \mathrm{y}_{2}^{2} = \mathrm{x} (\mathrm{x}-4)\left((\mathrm{x} + \mathrm{u})^{2} - 4q\right)\,.
    \end{aligned}
\end{equation}
Their discriminants‌ can be written as 
\begin{equation}
    \begin{aligned}
        \Delta(E_{1}) &= 16 q \left( (\mathrm{u}+4)^{2} - 4q   \right)^{2}\, ,
        \\
        \Delta(E_{2}) &= \Delta(E_{1}) (\mathrm{u}^{2} - 4q)^{2}\,,
    \end{aligned}
\end{equation}
leading to Kodaira singularities of type $[I_{2},I_{2};I_{2}^{\ast}]$ and $[I_{2},I_{2},I_{2},I_{2};I_{4}]$. These elliptic curves match those found in Figure \ref{fig:uwplaneSO}. Following the discussion in Appendix \ref{app:MW-tor-group}, the torsion part of the Mordell-Weil group of these curves are
\begin{equation}
    \mathrm{MW}_{\mathrm{tors.}}(E_{1})= \Z_{2}\times\Z_{2} \,,\qquad\qquad\mathrm{MW}_{\mathrm{tors.}}(E_{2})= \Z_{2}\times\Z_{2}\,.
\end{equation}
Note that the torsional groups of $E_{1}$ and $E_{2}$ arise from the same singularity structure and are associated with the $SO(6)_0$ or relative $\mathfrak{su}(4)$ variants indiscernibly.


\section{Conclusion and Outlook}\label{sec:conclusion}

\paragraph{}
In this work, we have explored the global variants of $\mathcal{N}=2$ four dimensional pure super-Yang-Mills theories with rank greater than one. While the study of such model at rank-one is well-known due to the geometric properties of the vacuum geometry, in particular leveraging the properties of the elliptic fibers~\cite{Closset:2021lhd,Closset:2023pmc}; the higher-rank cases are much harder to approach. Our strategy to study such higher-rank theories is to consider loci on the Coulomb branch where the fiber becomes isogenous to a direct product of elliptic curves~\cite{Aspman:2020lmf}. These loci can be easily identified by seeing the four dimensional theory as a KK reduction of a five dimensional theory where the elliptic loci are slices in the K\"ahler moduli space where the toric diagram can be folded. Using this approach on models with enough elliptic loci, we can identify the defect group of a given global variant, the shape and type of singularities on the Coulomb branch and the maps between the different variants.

\paragraph{}
We have in particular considered two theories, pure $\mathfrak{su}(3)$ and pure $\mathfrak{su}(4)$ which allow us to clearly see the benefits and drawbacks of the elliptic locus framework. The example of pure $\mathfrak{su}(3)$ is particularly well-suited and for this theory we can identify a family of elliptic curves related by isogenies which torsion Mordell-Weil group identify the defect group of the parent $\mathfrak{su}(3)$ global variant and the isogenies allow us to navigate between different global variant. In particular, using this elliptic curve we have been able to construct the Seiberg-Witten curve of the $PSU(3)$ variants, while the form of the curve do not provide critical information about the physical theory, we can use this formulation to characterise loci on the Coulomb branch where BPS state become massless. We can show the following, the critical loci are unchanged compared to the $SU(3)$ variant with the addition of a split codimension $1$ locus where the fiber becomes a product of elliptic curve which can be thought as the source of torsion in the bulk of the Coulomb branch. Using the five dimensional point of view, we identify the elliptic loci as slices in the K\"ahler moduli space where the toric diagram can be folded, effectively reducing the rank of the associated theory. In this language, we have identified the elliptic curve encoding the variants of $\mathfrak{su}(3)$ as the curve of the folded theory in five dimensions.

\paragraph{}
The analysis of pure $\mathfrak{su}(4)$ allow us to see some drawbacks of our strategy, while it is still possible to identify elliptic loci in the Coulomb branch the data about the parent theory which can be reconstructed from the study of such loci in more restricted. More precisely, in this approach we are not able to differentiate between some of the variants $(SU(4)/\mathbb{Z}_2)_0$ and relative $\mathfrak{su}(4)$. Again, these results can be obtained from the folding of the toric diagram in the five dimensional counterpart, which allows to identify lower rank theories with such elliptic fibers.

\paragraph{}
While our approach is not ubiquitous in the study of the global variants of theories with $8$ supercharges, we still expect that elliptic loci can be a useful tool to analyse low rank theories, in particular it could interesting to extend our analysis to other rank $2$ pure theories such as $\mathfrak{g}_2$, $\mathfrak{so}(4)$ and $\mathfrak{so}(5)$. A natural extension is the addition of matter in the adjoint representation to $\mathcal{N}=2^*$ theories, this would be particularly interesting as intermediate theories between the $\mathcal{N}=2$ theories and the more under-control $\mathcal{N}=4$ picture developed in~\cite{Moscrop:2025mtl,Cecotti:2025lns,Argyres:2025mrt}. In particular, it could be interesting to extend the analysis of the Coulomb branch of magnetic theories sketched by the study of the $PSU(3)$ curve. It would be also interesting to investigate the uplift to six dimensional $\mathcal{N}=(1,0)$~\cite{Haghighat:2017vch,Haghighat:2018dwe} and little string theories~\cite{Filoche:2024knd,Filoche:2024vne}. From a different perspective, it would be useful to explore the relation between global variants and integrable systems of the Toda and Calogero-Moser type. The notion of global variant of many-body integrable systems was introduced in~\cite{Damia:2025bla}. It would be interesting to understand what is the role of the isogenies and Mordell-Weil groups in this integrable models. More concretely, it would be interesting to understand how the choice of global variants modifies the co-dimension $2$ defect partition function and by extension the integrable system wavefunction, a particularly useful perspective is to consider the blow-up of the space-time which renders the partition function manifestly dependant on the choice of global variant~\cite{Filoche:2026xix,Harding:2026gzj,Harding:2026fsp}. We leave the exploration of these directions for future work.

\section*{Acknowledgements}
We are very grateful to Sergio Cecotti for his time and useful comments. The work of MW is supported by Beijing Natural Science Foundation International (International Scientist Project) Grant No. 26IS0028. KL and XS are supported in part by the Beijing Natural Science Foundation International Scientist Project No. IS25024. XS is supported in part by the NSFC General Program No. 82574871.


\appendix

\section{Torsion Mordell–Weil groups}\label{app:MW-tor-group}

In this appendix, we review fundamental aspects of finite torsion Mordell–Weil groups. The key references to this section are \cite{shioda1990mordell,Shutt2010} and \cite{Cassels1949ANO,Kodaira1963OnCA,Neron1964,cornell1986arithmetic,Silverman1994Advanced,silverman2009arithmetic,SchuttShioda2019} and the references therein. 

\paragraph{Elliptic curves over $\C(U)$.}

In the following, we consider an elliptic curve $E$ over a complex one-dimensional base $B$, i.e., 
\begin{equation}
    E\ \to \ \mathcal{S} \ \to \ B\,.
\end{equation}
We refer to the total space $\mathcal{S}$ as the elliptic surface. Physically, this can be taken to correspond to 4d $\N=2$ rank-1 theories \cite{Seiberg:1994aj,Seiberg:1994rs,Argyres:2015ffa,Argyres:2015gha} or to the construction of F-theory \cite{Vafa:1996xn}. 

This geometry can be described by the Weierstrass cubic equations
\begin{equation}\label{eq:Weiestrass-model}
    y^{2} = x^{3} + f(U) x +g(U)\,,
\end{equation}
where $(x,y)$ are the coordinates of the elliptic fiber, and $f(U)$ and $g(U)$ are, usually polynomial, functions defined over the base $B$, parameterized by $U\in\mathbb{C}$. Since $f(U)$ and $g(U)$ are non-constant, the elliptic fiber varies over $B$. At special points of the base, the elliptic fiber may degenerate, with the degeneration captured by the vanishing of the discriminant $\Delta$, given by
\begin{equation}
    \Delta = 4 f(U)^{3} + 27 g(U)^{2}\,.
\end{equation}

Before examining the degeneration and its resolution, we would like to consider addition of points on the elliptic curve and torsional points.

\paragraph{The addition law and torsion points.} 

We can think of the coordinates $(x,y)\in\C^{2}$ as of local patches in $\P^{2}$ parameterised by $[X:Y:Z]$. In the patch $Z\neq0$, we have $x=X/Z$ and $y=Y/Z$. In terms of the coordinates $[X:Y:Z]$, the Weierstrass model become
\begin{equation}
    Y^{2}Z  =  X^{3}  +  f(U)  X Z^{2}  +  g(U)  Z^{3}\,.
\end{equation}
The patch with $\mathcal{O}=[0,1,0]$ solves the equation identically and $\mathcal{O}$ is refered to as the point at infinity, or the origin. In particular, points with $Y\gg X$ and $Z\to 0$ are very close to $\mathcal{O}$. On the elliptic curve, this implies that $y \gg x$. Hence, the elliptic curve approaches $\mathcal{O}$ asymptotically.

\begin{figure}[H]
  \centering
  \begin{tikzpicture}[scale=0.8,
      disc/.style  = {thick, black},
      curve/.style = {thick, black},
      chord/.style = {semithick, black},
      epoint/.style= {circle, fill=black, inner sep=0pt, minimum size=3.2pt},
      elab/.style  = {font=\small}]
 
    \draw[disc] (0,0) circle [radius=4];
 
    \draw[curve] (0,4) -- (0,-4);
 
    \draw[curve] (0,4)
      .. controls (0.75,3.1) and (0.70,2.9) .. (0,2.22)
      .. controls (-0.95,1.3) and (-0.95,-0.6) .. (0,-1.65)
      .. controls (0.80,-2.5) and (0.80,-3.2) .. (0,-4);
 
    \draw[curve, rotate around={-10:(-2.4,0.05)}]
      (-2.4,0.05) ellipse [x radius=0.95, y radius=0.45];
 
    \draw[chord] (-3.45,-0.92) -- (0.62,2.79);
 
    \node[epoint] (P)  at (-2.784,-0.313) {};
    \node[epoint] (Q)  at (-1.994, 0.405) {};
    \node[epoint] (R)  at ( 0.00 , 2.22 ) {};
    \node[epoint] (S)  at ( 0.00 ,-1.65 ) {};
    \node[epoint] (Ot) at ( 0.00 , 4.00 ) {};
    \node[epoint] (Ob) at ( 0.00 ,-4.00 ) {};
 
    \node[elab, above=3pt]            at (Ot) {$\mathcal{O}$};
    \node[elab, below=3pt]            at (Ob) {$\mathcal{O}$};
    \node[elab, right=4pt]            at (R)  {$P_{3}$};
    \node[elab, right=5pt]            at (S)  {$P_{1}+P_{2}$};
    \node[elab, above left=-1pt]      at (Q)  {$P_{2}$};
    \node[elab, below right=-2pt]     at (P)  {$P_{1}$};
    \node[elab] at (1.05,-2.95) {$E$};
  \end{tikzpicture}
  \caption{An illustration for the elliptic curve $E$ along with its embedding in $\P^{2}$. The figure illustrate the addition group law and it is adopted from \cite{cornell1986arithmetic}.}
  \label{fig:elliptic-group-law}
\end{figure}
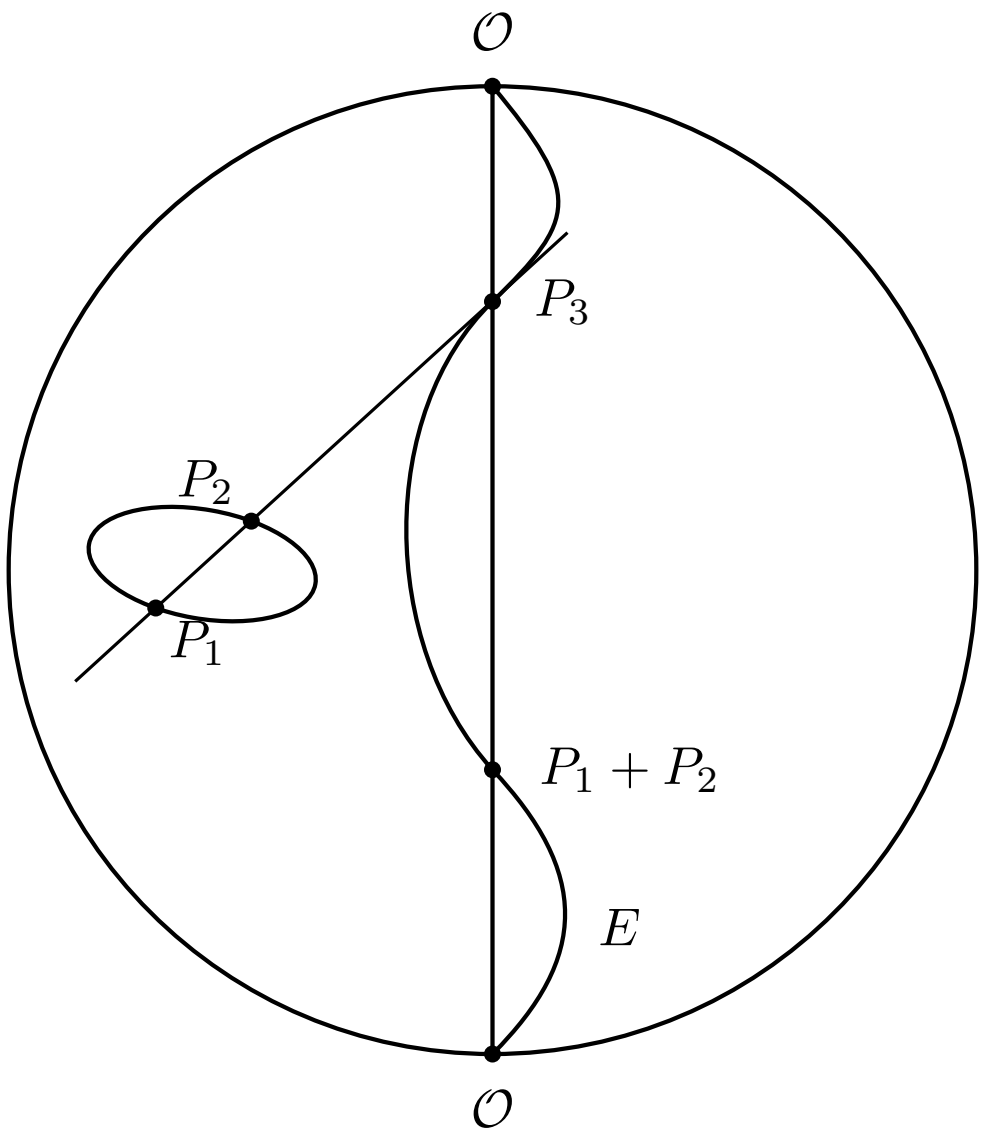

A line intersects the elliptic curve at most at three points, $P_{i=1,2,3}$, which satisfy
\begin{equation}
    P_{1}+P_{2}+P_{3}=\mathcal{O}\,.
\end{equation}
Figure \ref{fig:elliptic-group-law} gives an illustration to the addition law and the embedding in the projective $\P^{2}$ space. Points that satisfy $P_{1}+P_{2}=\mathcal{O}$ are joint with lines that are parallel to the $y$-axis. These points are given by $P_{1}=(x_{1},y_{1})$ and $P_{2}=(x_{1},-y_{1})$. The special case where $y_{1}=0$ implies that $P_{1}=P_{2}$ and $2P_{1}=0$, which is a 2-torsion point. 

In general, $N$-torsion points are defined by points $P$ satisfying $NP=\mathcal{O}$. Given that the elliptic curve have a quotient description as
\begin{align}
    E=\C/\Lambda,&&\Lambda=\Z\omega_{1} \oplus\Z\omega_{2}\,,
\end{align}
with $\tau:=\omega_{2}/\omega_{1}$ defines the complex structure moduli. The $N$-torsion point $P$ corresponds to a point $z\in\C$ such that $Nz\in\Lambda$. In other words, we define $N$-torsion points as 
\begin{equation}
    E[N] := \left\{ P \in E   \;\middle\vert{}\;   NP = \mathcal{O}   \right\} =  \frac{1}{N} \Lambda/\Lambda  \cong \Z_{N} \times \Z_{N}\,.
\end{equation}
On the lattice $\Lambda$, the torsion points correspond the $N^{2}$ points that take the form
\begin{equation}
    \frac{ a \omega_{1} + b \omega_{2} }{N}\,,
\end{equation}
with $0\leq a, b \leq N$.

The $2$-torsion points can be determined directly from the elliptic curve in \eqref{eq:Weiestrass-model}. For higher $N$-torsion points, one determines the $x$-coordinates for these points as roots of the division polynomials $\psi_{N}$ given in \cite{Cassels1949ANO}, and \cite{silverman2009arithmetic}, where one can find the precise formulas. The corresponding $y$ coordinates then can be find via the Weierstrass model.

\paragraph{Interlude: $N$-torsion groups for hyper-elliptic curves.}
\paragraph{}
The $N$-torsion points for higher genus hyper-elliptic curves can be found through the associated Jacobians given as
\begin{equation}
    \mathrm{Jac} = \C^{g}/\Lambda, \qquad \Lambda = \Z^{g} \oplus\tau \Z^{g}\,.
\end{equation}
The $N$-torsion points are given by $Nz\in\Lambda$, as before, and one finds that the $N$-torsion points for the group
\begin{equation}
    \mathrm{Jac}[N]  := \frac{1}{N} \Lambda/\Lambda \, .
\end{equation}
In general, this quotient is presented by cyclic $\Z_{N}$ groups and their number depend on the structure of the lattice $\Lambda$.

\paragraph{Kodaira--N\'eron classification of resolutions.}

As mentioned earlier, the elliptic fibration degenerate over special points $v\in B$ that correspond to vanishing discriminant, i.e., $\Delta(v)=0$. Therefore, the elliptic surface $\mathcal{S}$ develop complex co-dimension $1$ singularities at these points. Resolution of these singularities are classified by Kodaira \cite{Kodaira1963OnCA} and N\'eron \cite{Neron1964}. In particular, the main results of the classification, which are presented in Table 
\ref{tab:kodaira}, can be described as the following:
\begin{itemize}
    \item The type of singularities, denoted by $\{I_{n}, II, III, IV\}$ and $\{I_{n}^{\ast}, II^{\ast}, III^{\ast}, IV^{\ast}\}$ are classified by the order of vanishing of the functions $f(U)$ and $g(U)$ and the discriminant $\Delta(U)$. These functions are usually polynomials in $U$, and the vanishing order at $U=0$ is defined as the lowest power of $U$ present in the polynomial.
    
    \item Each of these singularities have a corresponding monodromy matrix given in terms of the $-\mathds{1}$, $T$ and $S$ matrices. The two latter are the generators of the $SL(2,\Z)$ group and the former is its center. Monodromy matrices $M\in SL(2,\Z)$ acts on the complex structure moduli of the torus as
    \begin{equation}
        M \cdot \tau = \frac{a \tau + b}{c \tau + d}\,,\qquad M = \begin{pmatrix}
            a&b\\
            c&d
        \end{pmatrix}\,.
    \end{equation}
    These matrices can be classified by requiring $M\cdot\tau=\tau$. This leads to a quadratic equation in $\tau$ given as
    \begin{equation}
        c\tau^{2} + (d - a) \tau  - b = 0\,.
    \end{equation}
    The discriminant is $\Delta_{M}:=(a+d)^{2}-4(ad-bc)=\text{Tr}(M)^{2}-4$. The monodromies are then classified by the behaviour of $\Delta_{M}$. In particular, for $\Delta_{M} = 0$, then $|\Tr(M)|=2$ and $M$ is of infinite order. These are given in terms of $T^{n}$ and $-T^{n}$ and are associated with $I_{n}$ and $I_{n}^{\ast}$ singularities, respectively. For  $\Delta_{M} < 0$, then $|\Tr(M)|<2$ and the monodromy matrices are of finite order and they are associated with the rest of the singularities. The case with $\Delta_{M}>0$ does not occur in the classification. 
    
    \item The co-dimension $1$ singularities are resolved by introducing complex co-dimension $1$ divisors, i.e. complex curves that are topologically given as $\P^{1}$'s, which we denote by $\Theta_{v,i}$,
    \begin{equation}
    \widetilde{F}_{v} =  \sum_{i=0}^{r} m_{v,i}  \Theta_{v,i}\,.
\end{equation}
Here, $\widetilde{F}_{v}$ is resolution of the $F_{v}$ singular fiber in the total space $\mathcal{S}$. The bouquet of $\P^{1}$ intersect according to the Cartan matrix of the affine $ADE$ Lie algebra, and $r$ represent the rank of the $ADE$ algebra, i.e.,
\begin{equation}
    \Theta_{v,i} \cdot \Theta_{v,j} =  - \widehat{C}_{ij}\, ,\quad\text{and}\quad  \Theta_{v,i} \cdot \Theta_{v,j}  =  - C_{i,j} \quad  \text{for} \quad i , j \geq 1\,.
\end{equation}
The integers $m_{v,i}$ are the Coxeter, or marks, labels for the $ADE$ algebra. To be specific, each $\P^{1}$ correspond to a node in the affine $ADE$ Dynkin diagram such that $\Theta_{0,i}$ represent the affine node. The classification assign a particular $\mk{g}_{v}$ $ADE$ Lie algebra to each type of the singularities as given in the table below. In the singular limit, the singularity $F_{v}$ carries the corresponding $ADE$ algebra and a finite group $H_{v}$ given by the center of the associated simply connected $ADE$ group. 
\end{itemize}
The affine node, i.e., the affine $\Theta_{v,0}\cong\P^{1}$, which intersect neighbour fibers $\Theta_{v,i>0}$ introduces an extra group structure, apart from the finite group $H_{v}$. These groups are a multiplicative group $\C^{\ast}$ in the case of $I_{n}$ singularity and additive $\C$ in the other types of singularities. One way to realize this is as the following. For the $I_{n}$ case, the affine node intersect two neighbouring fibers and in the singular limit, as we shrink the $\Theta_{v,i>0}$ fibers, the affine node look like $\P^{1}\setminus\{0,\infty\}\cong \C^{\ast}$. Here, the points $\{0,\infty\}$ are taken to be the points where the non-affine fiber meet the affine node. For the other singularity, the $\Theta_{v,i>0}$ fibers meat the affine node only once, and in the singular limit we get $\P^{1}\setminus\{0\}\cong\C$. These extra groups plays a role in the embedding of \eqref{eq:embbed-MW0-in-all-Hv}.

\begin{table}[H]
\centering\small
\renewcommand{\arraystretch}{1.25}
\begin{tabular}{|cccccccc|}
\hline
Type & $\ord(f(U))$ & $\ord(g(U))$ & $\ord(\Delta)$ & $\mk{g}_v$ & $r+1$ & $H_{v}$ & Monodromy\\
\hline
\hline
$I_0$ & $\ge0$ & $\ge0$ & $0$ & --- & $1$ & $\mathds{1}$ & $\mathds{1}$\\
$I_{n}$ $(n\ge1)$ & $0$ & $0$ & $n$ & $A_{n-1}$ & $n$ & $\Z_n$ & $T^n$\\
$II$ & $\ge1$ & $1$ & $2$ & --- & $1$ & $\mathds{1}$ & $(ST)^{-1}$\\
$III$ & $1$ & $\ge2$ & $3$ & $A_1$ & $2$ & $\Z_2$ & $S^{-1}$\\
$IV$ & $\ge2$ & $2$ & $4$ & $A_2$ & $3$ & $\Z_3$ & $(ST)^{-2}$\\
$I_0^\ast$ & $\ge2$ & $\ge3$ & $6$ & $D_4$ & $5$ & $\Z_2\times\Z_2$ & $-\mathds{1}$\\
$I_n^\ast$ $(n\ge1)$ & $2$ & $3$ & $n+6$ & $D_{n+4}$ & $n+5$ & $\Z_{4}$ or $\Z_{2}^2$ & $-T^{n}$\\
$IV^\ast$ & $\ge3$ & $4$ & $8$ & $E_6$ & $7$ & $\Z_3$ & $(ST)^{2}$\\
$III^{\ast}$ & $3$ & $\ge5$ & $9$ & $E_7$ & $8$ & $\Z_2$ & $S$\\
$II^\ast$ & $\ge4$ & $5$ & $10$ & $E_8$ & $9$ & $\mathds{1}$ & $ST$\\
\hline
\end{tabular}
\caption{Kodaira-N\'eron classification. The order of the discriminant $\mathrm{ord}(\Delta)$ is related to the Euler number of the rational elliptic surface $\mathcal{S}$ which is $12$. Following theorem 6.10 of \cite{Shutt2010}, $12=e(\mathcal{S})=\sum_{v}\mathrm{ord}(F_{v})$. }
\label{tab:kodaira}
\end{table}

\paragraph{The torsion Mordell–Weil group.}

\begin{figure}[H]
\centering
\begin{tikzpicture}[scale=1.0]
 \draw[thick] (0,0)--(11,0) node[right]{$\P^{1}_{U}$};
 \foreach \x in {1.2,3.2,7.6,10}{
   \draw[gray!70] (\x,2.6) ellipse (0.33 and 1.5);}
 \draw[thick,red!70!black] (5.2,1.1) .. controls (5.9,2.2) and (5.9,3.6) .. (5.4,3.7)
      .. controls (4.9,3.6) and (4.9,2.2) .. (5.6,1.1);
 \node[red!70!black] at (5.4,0.75) {\small $I_1$};
 \draw[thick,red!70!black] (8.5,1.2)--(9.1,3.0);
 \draw[thick,red!70!black] (9.1,2.4)--(8.5,4.0);
 \draw[thick,red!70!black] (8.65,1.5)--(8.65,3.8);
 \node[red!70!black] at (8.8,0.75) {\small $I_3$};
 \draw[very thick,blue!70!black] (0.3,1.5)--(10.7,1.5) node[right]{$(\mathcal{O})$};
 \draw[very thick,green!45!black] (0.3,3.3) .. controls (2.5,3.6) and (3.5,1.3) .. (4.3,1.5)
    .. controls (5.2,1.8) and (6.5,3.3) .. (8.2,3.3) .. controls (9.3,3.3) and (10,2.9) .. (10.7,2.9)
    node[right]{$(P)$};
 \fill (4.3,1.5) circle(1.6pt);
 \draw[->,thick] (11.6,2.4)--(11.6,0.4) node[midway,right]{$\pi$};
 \foreach \x in {5.4,8.8}{\fill[red!70!black] (\x,0) circle(1.6pt);}
\end{tikzpicture}
\caption{An elliptic surface $\mathcal{S}$. The elliptic curve $E$ is represented by gray circles for smooth fibers and red ones for singular fibers. Sections, which seen as divisors of the total geometry are also depicted. The blue line represent the zero section $(\mathcal{O})$ and the green one for arbitrary section $(P)$.}
\label{fig:elliptic-surface}
\end{figure}
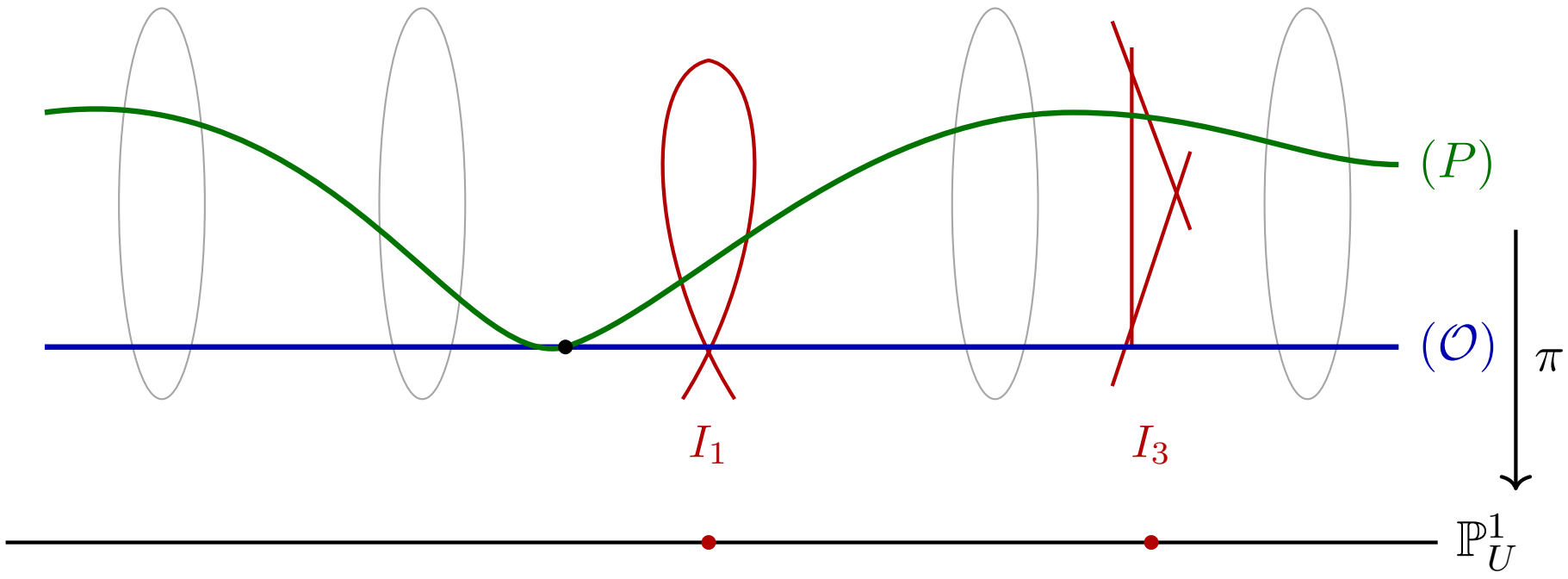

Given the total real $4$ dimensional geometry $\mathcal{S}$, we can build a lattice of all possible real codimension $2$ divisors and examine its structure. Consider points $P=(x(U),y(U))$ over $E$, these points can be seen as sections of the fibers over $U\in B$. These sections can be interpreted as divisors, denoted by $(P)$, of $\mathcal{S}$. As there are one such point $P$ on $E$, then the divisor $(P)$ intersect the fibers $F_{U}$ over $U$ only once. There is a distinguished divisors, called the zero-divisor or section, which intersection with the elliptic fibers at the point at infinity $\mathcal{O}$. This divisors gives a copy of the base $B\cong\P^{1}_{U}$. For resolved singular fibers, the zero-section intersect only the $\P^{1}$ correspond to $\Theta_{v,0}$, i.e., the one correspond to the affine node. As an illustration, we refer the reader to Figure \ref{fig:elliptic-surface}. The lattice is known as the N\'eron--Severi lattice and it is denoted by $\mathrm{NS}(\mathcal{S})$.

These divisors should include the zero divisors $\mathcal{O}$, the typical fiber $F$, given as a torus $E\cong T^{2}$, and the $\P^{1}_{v}$s introduced as resolution to singularities at $v\in B$. The sublattice that include only these componants is refered to as the trivial lattice and denoted by $T$,
\begin{equation}
    \mathrm{Triv}(\mathcal{S}) =  (\mathcal{O}) +  (F) +  \bigoplus_{v} \Lambda_{\mathrm{root}, v}\,.
\end{equation}
The latter components correspond to the $\P^{1}$s in $F_{v}$ that resolves the $ADE$ singularity. Note that the affine node, or affine $\P^{1}$, is already given by $(\mathcal{O})$. The self-intersection of any of these divisors is given by $(2g-2)$. The rank of this trivial lattice is given by $(2+r)$.

The Mordell--Weil group of the elliptic surface is defined as the quotient space
\begin{equation}
    \mathrm{MW}(\mathcal{S}) =  \mathrm{NS}(\mathcal{S})/\mathrm{Triv}(\mathcal{S})\,.
\end{equation}
Our main focus is on the torsional part of this group, denoted by $\mathrm{MW}_{\mathrm{tors.}}(\mathcal{S})$, and it is defined as \cite{Shutt2010}
\begin{equation}\label{eq:embbed-MW0-in-all-Hv}
    \mathrm{MW}_{\mathrm{tors.}}(\mathcal{S}) \  \hookrightarrow \  \Lambda_{\mathrm{w.}}/\Lambda_{\mathrm{r.}} = \bigoplus_{v} H_{v}\,.
\end{equation}
Sections, or divisors, passing through different $\P^{1}$'s of $F_{v}$ fibers can be organized as weights of the $ADE$ Lie algebra and generate the weight lattice. The group $H_{v}$ is the finite group associated with each $ADE$ fiber $F_{v}$ in the total space $\mathcal{S}$ and they are completely determined by the type of the singularity as given in Table \ref{tab:kodaira}.

The torsional MW group is a global information about the elliptic surface $\mathcal{S}$. This means that for $n$-torsion MW group there should exist a global section defined over the elliptic surface. Assume that the smooth elliptic fiber $E$ over a point has an $n$-torsion points, as a section, it would be global if $E$ doesn't degenerate over any point in $\P^{1}$. However, once we have degenerate points, we need to be careful. In particular, one needs to check the intersection between the $n$-torsion section, denoted by $P_{n}$, with the 2-sphere correspond to $\Theta_{v,0}$ in the resolved fiber $\widetilde{F}_{v}$. Recall that the zero-section $\mathcal{O}$ precisely intersect this 2-sphere $\Theta_{v,0}$ at every degenerate point $v\in\P^{1}_{U}$. Therefore, $P_{n}$ would be a global section only if it intersect $\Theta_{v,0}$ away from $\mathcal{O}$ and this can occur only in the case of multiplicative fibers where $\Theta_{v,0}$ gives $\C^{\ast}$ in the singular limit. For the additive fibers, the section $P_{n}$ can not be defined in the additive group $\C$ and it should intersect $\mathcal{O}$. Hence, as a global section it should be identical to $\mathcal{O}$ everywhere; thus, we do not have $n$-torsion MW group.

The discussion in the previous paragraph gives the intuition behind lemma 7.8 of \cite{Shutt2010}. In practice, whenever we have multiple different singularities, one needs to check the embedding of \eqref{eq:embbed-MW0-in-all-Hv} within the additive fibers. In the case, where we have only multiplicative fibers, then the allowed $n$-torsion MW groups are only constrained by those where their action preserve the Euler number $e(\mathcal{S})=12$. Note that quotienting by the action of $n$-torsion MW groups gives an isogenous elliptic surface.

\paragraph{Interpretation in physics.}

The torsional part of the Mordell–Weil group plays interesting rules as it determines the global structure of the gauge group, i.e., simply connected vs non-simply connected gauge groups. In F-theory constructions, this was observed in \cite{Aspinwall:1998xj} (see also \cite{Morrison:2012ei,Mayrhofer:2014opa}) and then derived from 7-branes and string junctions in  \cite{Fukae:1999zs}. In 4d $\N=2$ rank-1 Seiberg-Witten theories, it was shown that $\mathrm{MW}_{\mathrm{tors.}}(\mathcal{S})$ plays a similar role in appendix A of \cite{Caorsi:2019vex} and later discussed in more details from the elliptic curves point of view in \cite{Closset:2023pmc}. In Table \ref{tab:4dtheories-MW-tor}, we collect some rank-1 theories along with their singularity structures, torsion part of the MW group, and the root lattice. 

\begin{table}[H]
\centering
\renewcommand{\arraystretch}{1.1}
\setlength{\tabcolsep}{3.5pt}
\begin{tabular}{|ccccc|}
\hline
Singular fibers & $\mathrm{MW}$ & Root lattice & 4d $\N=2$ & 5d $\N=1$ on $\bbS^1$ \\
\hline
\hline
$II^\ast,\,II$            & $0$       & $E_8$             & $E_8$ MN;\ $H_0$ & -- \\
$III^\ast,\,III$          & $\Z_2$    & $E_7\oplus A_1$   & $E_7$ MN;\ $H_1$ & -- \\
$IV^\ast,\,IV$            & $\Z_3$    & $E_6\oplus A_2$   & $E_6$ MN;\ $H_2$ & -- \\
$I_0^\ast,\,I_0^\ast$     & $\Z_2^2$  & $D_4\oplus D_4$   & $SU(2)$, $N_f=4$;\ $\N=2^\ast$ & -- \\
$I_1^\ast,\,I_4,\,I_1$    & $\Z_4$    & $D_5\oplus A_3$   & $SU(2)$, $N_f=3$;\ pure $SO(3)_\pm$ & $E_5$ \\
$I_2^\ast,\,2I_2$         & $\Z_2^2$  & $D_6\oplus 2A_1$  & $SU(2)$, $N_f=2$;\ pure $\mk{su}(2)$ & -- \\
$I_4^\ast,\,2I_1$         & $\Z_2$    & $D_8$             & pure $SU(2)$ & -- \\
$II^\ast,\,2I_1$          & $0$       & $E_8$             & -- & $E_8$ \\
$III^\ast,\,I_2,\,I_1$    & $\Z_2$    & $E_7\oplus A_1$   & -- & $E_7$ \\
$IV^\ast,\,I_3,\,I_1$     & $\Z_3$    & $E_6\oplus A_2$   & -- & $E_6$ \\
$2I_5,\,2I_1$             & $\Z_5$    & $2A_4$            & -- & $E_4$ \\
$I_6,\,I_3,\,I_2,\,I_1$   & $\Z_6$    & $A_5\oplus A_2\oplus A_1$ & -- & $E_3$ \\
$I_8,\,I_2,\,2I_1$        & $\Z_4$    & $A_7\oplus A_1$   & -- & $E_1$ \\
$I_9,\,3I_1$              & $\Z_3$    & $A_8$             & -- & $E_0$ \\
$2I_4,\,2I_2$             & $\Z_4\times\Z_2$ & $2A_3\oplus 2A_1$ & -- & $E_1^{\rm rel}$;\ $E_5^{\,\dagger}$ \\
$4I_3$                    & $\Z_3^2$  & $4A_2$            & -- & $E_0^{\rm rel}$;\ $E_6^{\,\dagger}$ \\
$I_4,\,4I_2$              & $\Z\oplus\Z_2^2$ & $A_3\oplus 4A_1$ & -- & $E_1^{\rm rel}$ ($\lambda\neq1$);\ $E_5^{\,\dagger}$ \\
\hline
\end{tabular}
\caption{Various 4d $\N=2$ and 5d $\N=1$ (on $\bbS^{1}$) theories along with their singularity structure, torsion part of the MW group, and the root lattice. These are theories considered in \cite{Closset:2023pmc}.}
\label{tab:4dtheories-MW-tor}
\end{table}


\bibliographystyle{JHEP}
\bibliography{M-ref.bib}

\end{document}